\pdfoutput=1
\documentclass[twocolumn,
english,
aps,
pra,
10pt,
longbibliography,
amsmath,
amssymb,
floatfix,
superscriptaddress
]{revtex4-2}

\usepackage{amsthm}
\usepackage{graphicx}
\usepackage{booktabs}
\usepackage[table]{xcolor}
\usepackage{array}
\usepackage{enumitem}
\usepackage{microtype}
\usepackage{lmodern}
\usepackage[OT1,T1]{fontenc}
\usepackage[type1,light]{plex-sans}
\newcommand{\plexfig}{\fontencoding{T1}\sffamily\mdseries}
\usepackage{tikz}
\usetikzlibrary{shapes.symbols,arrows.meta,positioning,fit,calc,backgrounds}
\definecolor{ibmblue10}{HTML}{EDF5FF}
\definecolor{ibmblue30}{HTML}{A6C8FF}
\definecolor{ibmblue60}{HTML}{0F62FE}
\definecolor{ibmblue80}{HTML}{002D9C}
\definecolor{ibmpurple60}{HTML}{8A3FFC}
\definecolor{ibmgray40}{HTML}{A8A8A8}
\usepackage{pgfplots}
\pgfplotsset{compat=1.18}
\definecolor{ibmmagenta70}{HTML}{9F1853}
\newcommand{\grouprow}[2]{\multicolumn{#1}{@{}l}{\textsc{#2}}\\[1pt]}
\usepackage[colorlinks=true,urlcolor=blue,citecolor=blue,linkcolor=blue]{hyperref}
\hypersetup{pdftitle={Quadratic quantum speedups for static AND/OR search in polynomial space}, pdfauthor={Mathurin Verclytte, Johannes Jakubik}}

\makeatletter
\def\set@listcomma@list#1{\expandafter\@reset@ac\expandafter#1#1{0}\@reset@ac
  {\let\@listcomma\@listcomma@comma}{\let\@listcomma\@listcomma@comma}}
\let\@listand\@empty
\makeatother

\newtheorem{theorem}{Theorem}
\newtheorem{lemma}{Lemma}
\newtheorem{corollary}{Corollary}
\newtheorem{proposition}{Proposition}
\theoremstyle{definition}
\newtheorem{definition}{Definition}
\newtheorem{algo}{Algorithm}

\newcommand{\drd}{\mathrm{drd}}
\newcommand{\poly}{\mathrm{poly}}
\newcommand{\OPT}{\mathrm{OPT}}
\newcommand{\leanrule}{\arrayrulecolor{black!18}\specialrule{0.3pt}{2pt}{2pt}\arrayrulecolor{black}}

\begin{document}

\title{Quadratic quantum speedups for static \textmd{\textsc{and}/\textsc{or}} search\texorpdfstring{\\}{ } in polynomial space}

\author{Mathurin Verclytte}
\affiliation{IBM Research -- Europe}
\affiliation{\'Ecole Polytechnique F\'ed\'erale de Lausanne (EPFL)}

\author{Johannes Jakubik}
\email{johannes.jakubik1@ibm.com}
\affiliation{IBM Research -- Europe}

\begin{abstract}
Many polynomial-space exact algorithms for constraint optimisation search an \textsc{and}/\textsc{or} tree. They fix variables until the instance splits into independent sub-problems, solve these recursively and add their optima.
Examples are \textsc{and}/\textsc{or} search over pseudo-trees and the fastest such algorithms for Max-Cut on sparse graphs.
Quantum backtracking searches a single tree in the square root of its size, but it cannot add the optima of independent sub-problems.
We show that when the branching depends only on the constraint graph and the tree is searched in full, a quantum algorithm takes the square root of the classical time up to a polynomial factor, with bounded error and in polynomial space, for every height and bit length.
The key ingredient is an exact maximum-finding transducer whose cost is independent of the bit length, composed with a constant factor only where the sub-problem size at least halves, at most $\log_2n$ times along a path.
Given a pseudo-tree of depth $t$ and fixed $k$, weighted Max $k$-CSP thus takes quantum time $r^{t/2}\poly(n,b,r)$ for $n$ variables with $r$ values and $b$-bit integer scores.
With independent black-box sub-problems, depth $d$ needs $\Omega(r^{d/2})$ queries.
As an application, Edwards' separator trees with Gaspers' bisections give weighted Max-Cut on cubic graphs in time $1.0642^n\poly(b)$, the square root of the best known polynomial-space bound among classical algorithms polynomial in the bit length.
\end{abstract}

\maketitle

\section{Introduction}\label{sec:intro}

Quantum algorithms offer quadratic speedups for search.
For example, Grover's algorithm~\cite{grover1996} gives the square root of brute force, and quantum backtracking and branch-and-bound~\cite{montanaro2018,montanaro2020} give the square root of the size of a single search tree.
Many classical exact algorithms for constraint optimisation in polynomial space, however, divide and conquer, and for these no polynomial-space quadratic speedup with polynomial overhead is known.
They fix the values of a few variables so that the constraint graph falls apart into independent pieces, solve each piece recursively, and add the optima of the pieces.
Their search space is an \textsc{and}/\textsc{or} tree~\cite{dechter2007}, in which an \textsc{or} node takes the maximum over the values of the variables it fixes and an \textsc{and} node adds the optima of its independent children.
By \textsc{and}/\textsc{or} search we mean evaluating this tree in full, guided by a separator tree (Definition~\ref{def:plan}), without the caching of search graphs or the pruning of branch-and-bound~\cite{dechter2007}.
Neither Grover's algorithm nor quantum backtracking reaches the square root of this search, since the recursion is not one search space and an \textsc{and} node needs the exact optima of its children.

In this paper we show that, for static branching, quantum computers can reach the square root of this classical search with polynomial overhead, for every height of the recursion.
Classically, with $r$ values per variable, a recursion of depth $d$, the largest number of variables fixed along a root-to-leaf path, takes time $r^d$ up to a polynomial factor, in polynomial space.
Classical \textsc{and}/\textsc{or} search over a pseudo-tree~\cite{dechter2007} and branching over a tree-depth decomposition~\cite{nesetril2006,pilipczuk2018} fix one variable per level, so $d$ is the depth of the decomposition.
The fastest classical polynomial-space algorithms for Max-Cut and the maximum 2-constraint satisfaction problem (Max 2-CSP) on sparse graphs instead fix small balanced separators~\cite{edwards2016,gaspers2017,gaspers2026}, so $d$ is smaller the better the graph can be bisected.
Max 2-CSP generalises Max-Cut to $n$ variables with $r$ values and scores on single variables and pairs (Section~\ref{sec:plans}).
Making the base $c>1$ of its exact time $c^n$ small on sparse instances is a well-studied objective~\cite{scott2007,gaspers2017,edwards2016,fomin2006}, and classical evaluation of a separator tree gives $c=r^{d/n}$.

To evaluate this recursion in quantum time about $r^{d/2}$, a natural approach is to nest quantum maximum finding~\cite{durr1996}, with Dürr and Høyer's algorithm at every \textsc{or} node calling the nodes below it as subroutines.
Its calls err with constant probability, and since there are exponentially many, each must be repeated order $n\log r$ times at every level and decided by majority vote.
For a recursion of height $h$, the largest number of \textsc{or} nodes on a root-to-leaf path, the overhead is $n^{O(h)}$ for fixed $r$, so $n^{O(\log n)}$ for the separator-based recursions of height $O(\log n)$.
Nesting exact transducers (Section~\ref{sec:transducers}) makes no errors and runs in polynomial space, but finding a maximum bit by bit costs a factor of order $b+\log n$ per level for $b$-bit scores, and $n^{O(\log(b+\log n))}$ in total.
For pseudo-trees and tree-depth decompositions the height is about the depth $d$, which can be much larger than $\log n$, so even a constant factor $\gamma$ per level costs $\gamma^d$, and merging nodes reduces this only to a superpolynomial factor (Section~\ref{sec:tdres}).
This raises two questions: (i)~can one prove that the levels compose with polynomial overhead, for every height and uniformly in the bit length of the scores, and (ii)~is the square root the limit of this approach?
\begin{figure*}[t]
\centering
\begin{tikzpicture}[
  font=\plexfig\scriptsize,
  >={Stealth[length=3.5pt]},
  hdr/.style={signal, signal to=east, signal pointer angle=130, fill=#1,
    text=white, minimum height=6.5mm, text width=4.6cm, align=left, minimum width=5.2cm, inner xsep=5pt,
    font=\plexfig\small, anchor=west},
  panel/.style={draw=ibmblue60, dashed, line width=0.45pt},
  key/.style={font=\plexfig\footnotesize},
  piece/.style={draw=ibmblue60, fill=ibmblue10, rounded corners=2pt,
    minimum width=11mm, minimum height=5.5mm, inner sep=0pt},
]
\def\W{5.2}\def\G{0.25}\def\H{4.5}
\pgfmathsetmacro\xb{\W+\G}
\pgfmathsetmacro\xc{2*\W+2*\G}

\node[hdr=ibmblue30] at (0,0) {\color{black}1\enspace Separator tree};
\node[hdr=ibmblue60] at (\xb,0) {2\enspace Quantum composition};
\node[hdr=ibmblue80] at (\xc,0) {3\enspace Result};
\foreach \x in {0,\xb,\xc} \draw[panel] (\x,-0.48) rectangle ++(\W,-\H);

\begin{scope}[shift={(0,-0.48)}]
  \newcommand{\piece}[5]{%
    \node[piece] (#1) at (#2,#3) {};
    \node[anchor=west, inner sep=2pt] at (#1.west) {$#4$};
    \foreach \i in {1,...,#5}
      \fill[ibmpurple60] ([xshift={-\i*1.5mm-0.3mm}]#1.east) circle (0.55mm);}
  \piece{r}{2.35}{-0.55}{G}{3}
  \piece{a}{1.20}{-1.85}{P_1}{2}
  \piece{b}{3.50}{-1.85}{P_2}{2}
  \piece{a1}{0.62}{-3.15}{P_{11}}{1}
  \piece{a2}{1.85}{-3.15}{P_{12}}{1}
  \piece{b1}{3.50}{-3.15}{P_{21}}{1}
  \foreach \u/\v in {r/a,r/b,a/a1,a/a2,b/b1} \draw[->, ibmblue60] (\u) -- (\v);
  \draw[ibmpurple60, line width=0.5pt, |-|] (4.55,-0.3) -- (4.55,-3.42)
    node[midway, rotate=90, anchor=north, yshift=-1pt, text=black] {depth $d=\max\sum|B_t|$};
  \node[key] at (\W/2,-3.95) {classical time $r^{d}$};
\end{scope}

\begin{scope}[shift={(\xb,-0.48)}]
  \def\bx{1.55}\def\unit{0.43}
  \node[anchor=north west, inner sep=0pt] at (0.15,-0.3) {deepest path of tree 1};
  \node[anchor=north east, inner sep=0pt, align=left] at (\W-0.15,-0.725)
    {\tikz\fill[ibmgray40] (0,0) rectangle (0.16,0.16);\enspace classical\\[2pt]
     \tikz\fill[ibmblue60] (0,0) rectangle (0.16,0.16);\enspace this work};
  \foreach \n/\k/\y/\c/\q in {G/3/-1.0/r^3/r^{3/2}, P_1/2/-1.65/r^2/r, P_{11}/1/-2.3/r/r^{1/2}}{
    \node[piece] (c) at (0.85,\y) {};
    \node[anchor=west, inner sep=2pt] at (c.west) {$\n$};
    \foreach \i in {1,...,\k} \fill[ibmpurple60] ([xshift={-\i*1.5mm-0.3mm}]c.east) circle (0.55mm);
    \fill[ibmgray40] (\bx,\y+0.02) rectangle ++(\k*\unit,0.22);
    \node[anchor=west, inner sep=2pt] at (\bx+\k*\unit,\y+0.13) {$\c$};
    \fill[ibmblue60] (\bx,\y-0.24) rectangle ++(\k*\unit/2,0.22);
    \node[anchor=west, inner sep=2pt] at (\bx+\k*\unit/2,\y-0.13) {$\q$};}
  \draw[black!45] (0.3,-2.68) -- (\W-0.3,-2.68);
  \node[anchor=east] at (\bx-0.1,-3.08) {whole path};
  \fill[ibmgray40] (\bx,-3.06) rectangle ++(6*\unit,0.22);
  \node[anchor=west, inner sep=2pt] at (\bx+6*\unit,-2.95) {$r^{6}$};
  \fill[ibmblue60] (\bx,-3.32) rectangle ++(3*\unit,0.22);
  \node[anchor=west, inner sep=2pt] at (\bx+3*\unit,-3.21) {$\boldsymbol{r^{3}}$};
  \draw[black!45] (\bx,-0.7) -- (\bx,-3.42);
  \node[key] at (\W/2,-3.95) {quantum time $r^{d/2}\,\mathrm{poly}(n,b,r)$};
\end{scope}

\begin{scope}[shift={(\xc,-0.48)}]
  \def\bx{1.55}
  \newcommand{\bars}[4]{%
    \foreach \y/\c/\lab/\col/\txt in {#4}{
      \node[anchor=east, inner sep=2pt] at (\bx,\y) {\lab};
      \fill[\col] (\bx,\y-0.12) rectangle ++(\c*#3,0.24);
      \node[anchor=west, inner sep=2pt] at (\bx+\c*#3,\y) {$\txt$};}
    \draw[black!45] (\bx,#1) -- (\bx,#2);}
  \node[anchor=north west, inner sep=0pt, text=black] at (0.15,-0.3) {Max $k$-CSP, pseudo-tree of depth $t$};
  \bars{-0.66}{-1.46}{2.3}{
      -0.85/1/{classical}/ibmgray40/{r^{t}},
      -1.27/0.5/{\bfseries this work}/ibmblue60/{\boldsymbol{r^{t/2}}}}
  \node[anchor=north west, inner sep=0pt, text=black] at (0.15,-1.7) {Max-Cut, cubic graphs};
  \bars{-2.04}{-3.48}{12}{
      -2.2/0.1794/{poly space}/ibmgray40/{1.133^n},
      -2.58/0.1399/{exp.\ space}/ibmgray40/{1.102^n},
      -2.96/0.1000/{Senge}/ibmblue30/{1.072^n},
      -3.34/0.0897/{\bfseries this work}/ibmblue60/{\boldsymbol{1.0642^n}}}
  \node[key] at (\W/2,-3.95) {square root of classical search};
\end{scope}
\end{tikzpicture}
\caption{Overview.
\textbf{(1)} A separator tree branches on vertex sets $B_t$ (purple, \textsc{or} nodes) until the graph splits into independent pieces (arrows, \textsc{and} nodes), and classical evaluation takes time $r^d$.
\textbf{(2)} Each node becomes an exact maximum-finding transducer calling its children as oracles.
The bars give the classical branching $r^{|B_t|}$ and quantum cost $r^{|B_t|/2}$ along the deepest path of (1), and their products $r^{d}$ and $r^{d/2}$.
Figures~\ref{fig:plan} and~\ref{fig:composition} detail (1) and (2).
\textbf{(3)} Top: time for Max $k$-CSP with a pseudo-tree of depth $t$, by classical \textsc{and}/\textsc{or} search~\cite{dechter2007} and by Corollary~\ref{cor:td}.
Bottom: time $2^{cn}$ for weighted Max-Cut on cubic graphs by algorithms polynomial in the bit length: Gaspers' classical ones in polynomial and exponential space~\cite{gaspers2026}, Senge's concurrent one with earlier bisections~\cite{senge2026} and ours (Section~\ref{sec:cubic}).
If every sub-problem on every branch is an independent oracle, $r^{d/2}$ is also a lower bound (Theorem~\ref{thm:lower}).}
\label{fig:overview}
\end{figure*}
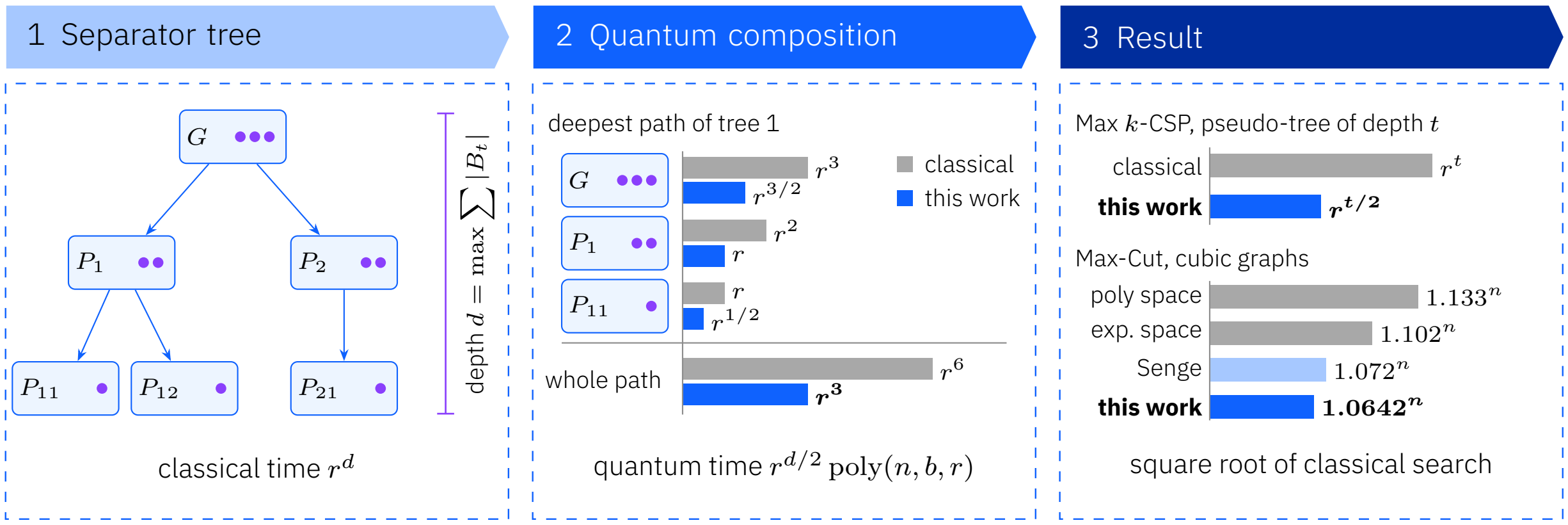
We answer the first question for recursions whose branching depends only on the graph and not on the scores, whatever their height, and the second within a black-box model.
We describe such a recursion by a \emph{separator tree} (Figure~\ref{fig:overview}).
We replace the maximum at every \textsc{or} node by an exact transducer in the sense of Belovs, Jeffery and Yolcu~\cite{bjy2024}, so that no error reduction is needed between levels.

Our contributions are as follows:
(i)~We introduce {seeded maximum finding}, an exact maximum-finding transducer whose cost is $O(\sqrt N)$ independently of the bit length $b$ of the values, and whose time is $\poly(\log N,b)$.
(ii)~We show that separator trees of any height compose exactly, in polynomial space, so a separator tree of depth $d$ is evaluated with bounded error in quantum time $r^{d/2}\poly(n,b,r)$ (Theorem~\ref{thm:main}).
(iii)~Given an elimination forest or pseudo-tree of depth $t$ and fixed $k$, weighted Max $k$-CSP and most probable explanation (MPE) inference with integer log-weights are solved in quantum time $r^{t/2}\poly(n,b,r)$ and polynomial space, the square root of classical \textsc{and}/\textsc{or} search (Corollary~\ref{cor:td}).
We know of no earlier quantum optimisation algorithm parameterised by tree-depth.
(iv)~As applications, with Gaspers' bisections we obtain time $1.0642^n\poly(b)$ in polynomial space for Max-Cut on cubic graphs with $b$-bit weights, the square root of the best known bound among classical polynomial-space algorithms whose time is polynomial in $b$.
Section~\ref{sec:scope} explains why this restriction is needed if recent 3-SAT preprints are correct.
Nested maximum finding reaches this exponent too, with quasi-polynomial overhead, so here our contribution is a proof that the overhead is polynomial, uniformly in $b$.
We obtain corresponding bounds for Max 2-CSP, general graphs, random cubic graphs, one cardinality constraint and Max $k$-CSP.
(v)~The square root is tight in a black-box model of separator-tree evaluation (Theorem~\ref{thm:lower}).

Section~\ref{sec:related} reviews related work, Section~\ref{sec:plans} introduces separator trees and their construction from elimination forests and from bisections, and Section~\ref{sec:transducers} the exact transducers that we build on.
Section~\ref{sec:method} presents our quantum algorithm, Section~\ref{sec:results} its applications and the black-box lower bound, and Section~\ref{sec:scope} limitations, with the proofs of the main results in Appendices~\ref{app:proofs} and~\ref{sec:random}.
\section{Related work}\label{sec:related}

\paragraph{\textsc{and}/\textsc{or} search and tree-depth.}
\textsc{and}/\textsc{or} search over pseudo-trees~\cite{dechter2007} underlies exact polynomial-space solvers for weighted CSPs and MPE inference, in time exponential in the depth of the pseudo-tree, whereas dynamic programming over a tree decomposition takes time exponential in its width but exponential space.
Recursive conditioning~\cite{darwiche2001}, guided by a decomposition tree whose nodes carry cutsets, evaluates the same kind of recursion for probabilistic inference and, without caching, runs in linear space.
Branching over an elimination forest solves many problems parameterised by tree-depth in polynomial space, and polynomial-space dynamic programming over tree-depth decompositions reaches richer problems~\cite{pilipczuk2018}.
We found no quantum optimisation algorithm parameterised by tree-depth, pseudo-tree depth or an elimination forest.
Quantum algorithms that \emph{compute} treewidth exist~\cite{klevickis2022}.

\paragraph{Quantum search over trees.}
Quantum backtracking, tree size estimation and branch-and-bound~\cite{montanaro2018,ambainis2017,montanaro2020}, and their variable-time generalisation~\cite{vihrovs2025}, give the square root of the size of one search tree.
However, none of those approaches can add the optima of components.
The closest precedent to our setting is the quantisation of a bounded-degree exact branching algorithm for the travelling salesman problem~\cite{moylett2017}.
Min-max trees with real leaves are evaluated with $N^{1/2+o(1)}$ queries~\cite{cleve2008}, \textsc{and}-\textsc{or} formulas of any depth with $O(\sqrt N\log N)$ queries~\cite{reichardt2011}, and expectiminimax trees approximately~\cite{raat2026}.
A threshold at the root reduces a min-max tree to an \textsc{and}-\textsc{or} formula, whereas an \textsc{and} node of our recursion adds the optima of its children, and a threshold on the sum does not split into thresholds on the children.

\paragraph{Composition and divide and conquer.}
Quantum subroutine composition~\cite{jeffery2022} and quantum divide and conquer~\cite{childs2022,jeffery2024,allcock2023} combine sub-problems by Boolean functions, or by a minimum over branches of one sub-problem each.
Generalised graph composition recovers minimum finding only up to a logarithmic factor and asks whether that factor can be removed~\cite{cornelissen2025}.
In the transducer framework, Lemma~\ref{lem:seeded} reaches the complexity $O(\sqrt N)$ exactly and in time $\poly(\log N,b)$.
Nested composition in the circuit model needs from Lemma~\ref{lem:seeded} a transduction complexity of $O(\sqrt N)$ for every input and every bit length, because that constant multiplies at every level, and a time polylogarithmic in $N$, because the times of all nodes add up and their sum multiplies the final cost once.

\paragraph{Exact maximum finding.}
We found no earlier exact maximum-finding transducer whose complexity is independent of the bit length and whose time in the circuit model is $\poly(\log N,b)$.
The adversary-bound transducer~\cite[Thm.~3.4]{bjy2024} is exact with complexity $\mathrm{Adv}^\pm=O(\sqrt N)$, but comes with no bound on its time.
Dürr and Høyer's maximum finding, with its inputs and its output purified as discussed next, has a complexity independent of the bit length, but its generic transducer in the circuit model has iteration time of order $\sqrt N$~\cite[Thm.~10.3]{bjy2024}.
Written as a loop of identical steps, it plausibly has iteration time $\poly(\log N,b)$.
The nearest constructions are a maximum-finding algorithm built on exact search, which succeeds with probability close to one when the fraction of marked items is known~\cite{chen2019}, search transducers with optimal query constants, whose time is not studied~\cite{dubus2026}, and zero-error transducers for electric flow sampling and for reflections about the intersection of two subspaces~\cite{apers2026}.

\paragraph{Bounded-error composition.}
The standard alternative to exact composition is to compose bounded-error algorithms without the logarithmic factors of error reduction.
Quantum search with bounded-error inputs~\cite{hoyer2003} does this for compositions of \textsc{or} and \textsc{and}, with a constant overhead per level.
Minimum finding with bounded-error inputs also needs only $O(\sqrt N)$ queries~\cite[Lemma~3.4]{wang2024}, and Allcock et al.\ bound its time with quantum random access memory (QRAM) and nest it in divide and conquer recursions, with a constant factor per level when the sub-problems shrink by a constant factor~\cite[Cor.~10 and Thm.~7]{allcock2023}.
At recursion depth $O(\log n)$ this leaves a polynomial overhead~\cite[Sec.~2.3]{caroppo2026}.
Its calls succeed only with bounded probability and keep their work registers, so, as far as we can see, nesting it along a separator tree multiplies the space by a factor of order $\log N$ per level.
Purifiers turn a bounded-error subroutine into a transducer with constant transduction and query complexities in the circuit model, independently of the output length~\cite[Thms.~3.14 and~13.3]{bjy2024}, and Belovs and Jeffery give a simpler purifier of query complexity at most $1/(2\delta)$ for inputs correct with probability $1/2+\delta$~\cite[Cor.~7.3]{belovs2026}.
Written as the loop of identical steps above, Dürr and Høyer's maximum finding with purified inputs would plausibly evaluate a separator tree with bounded error in time $r^{d/2}c^h\poly(n,b,r)$ and polynomial space, with $c$ independent of $b$.
We know of no source that works this out, and Belovs, Jeffery and Yolcu name efficient circuit-model transducers for specific programs as a research direction~\cite[Sec.~10.3]{bjy2024}.

\paragraph{Decomposition in other quantum algorithms.}
Quantum search over a fixed set partition, without nesting and with QRAM, has been used for the travelling salesman problem~\cite{bai2026}, and quantum algorithms over partitions for colouring and set partitioning~\cite{shimizu2019,gaspers2023}.
For approximate counting, a classical square root after decomposition, with quantum variants, is given in~\cite{clinch2026}.
Without structure, Dalzell et al.~\cite{dalzell2023} outperform Grover by $2^{cn}$ for QUBO, Ising and $k$-CSP unless there are many near-optimal solutions.
Beyond these and Senge's report below, we found no other quantum treewidth-, pathwidth- or separator-parameterised algorithm for CSP or optimisation.

\begin{table*}[htb]
\centering
\small
\renewcommand{\arraystretch}{1.12}
\setlength{\tabcolsep}{5pt}
\begin{tabular}{@{}lllll@{}}
\toprule
 & & & Circuit-model & Polynomial\\
Approach & Per level & Overhead & time & space\\
\midrule
Maximum finding with majority votes~\cite{durr1996} & $O(n\log r)$ & $n^{O(\log n)}$ & $\checkmark$ & $\times$\\
Minimum finding with bounded-error inputs~\cite{wang2024,allcock2023} & $O(1+\log(|P|/|Q|))$ & $n^{O(1)}$~\cite{caroppo2026} & conjectured & ?\\
Exact bitwise maximum (Section~\ref{sec:why}) & $O(b+\log n)$ & $n^{O(\log(b+\log n))}$ & $\checkmark$ & $\checkmark$\\
Adversary-bound transducer~\cite[Thm.~3.4]{bjy2024} & $O(1)$ & $n^{O(1)}$ & $\times$ & $\times$\\
Maximum finding with purified inputs~\cite{durr1996,bjy2024,belovs2026} & $O(1)$ & $n^{O(1)}$ & conjectured & conjectured\\
Senge's halving theorem, unrefereed~\cite{senge2026} & $(nb)^{O(1)}$ per halving & $(nb)^{O(\log n)}$ & claimed & claimed\\
This work (Theorem~\ref{thm:main}(a)) & $O(1)$ & $n^{O(1)}$ & $\checkmark$ & $\checkmark$\\
This work (Theorem~\ref{thm:main}(b)) & $O(1)$ per light edge & $n^{O(1)}$, any $h$ & $\checkmark$ & $\checkmark$\\
\bottomrule
\end{tabular}
\caption{Ways to evaluate a separator tree with $b$-bit scores and fixed $r$, of height $O(\log n)$ unless marked \emph{any $h$}.
Factors per level are relative to the $O(\sqrt N)$ queries of maximum finding at a node, and the overhead is their product along a root-to-leaf path, beyond $r^{d/2}\poly(n,b,r)$, in query complexity.
Here $P$ is a node, $Q$ its child on the path, and a light edge leads to a child with at most half its parent's vertices (Section~\ref{sec:anyheight}).
Entries: $\checkmark$ proven, \textit{conjectured} expected but not worked out to our knowledge, \textit{claimed} a claim of an unrefereed preprint, ? unknown to us, $\times$ no such bound from the construction.}
\label{tab:compare}
\end{table*}

\paragraph{Concurrent work.}
In a report that has not been refereed, Senge~\cite{senge2026} states a halving theorem with overhead $n^{O(\log n)}$ for scores of polynomial bit length.
It covers recursions in which every value call acts on an instance of at most half the size, adaptive ones included, whereas our separator trees are static.
Combined with the Gaspers--Sorkin bounds, the report states quantum time $r^{(9/100+o(1))m}$ for Max 2-CSP and $1.0718^n$ on cubic graphs in polynomial space, and $2^{0.0791m}$ for Max 2-SAT by quantum backtracking on the search tree of~\cite{gaspers2012}.
It also claims graph edit distance in time $(2+\varepsilon)^n$ and polynomial space when one graph has sublinear balanced separators~\cite[Sec.~10.10.15]{senge2026}.
A second claimed theorem gives polynomial overhead at every depth if every value call $y$ at a node $v$ has a measure with $\log B(y)\le\frac34\log B(v)+O(\log n)$~\cite[Sec.~10.10.3]{senge2026}.
Balanced splits and the removal of a single variable violate this condition, and we have not fully checked the measure conditions.
Both final algorithms have bounded error.
Ours composes exactly, with polynomial overhead for every height and bit length and in polynomial space in the circuit model, and its tree-depth results have no counterpart that we found in the report.

\paragraph{Positioning.}
Like quantum tree search, our algorithm quantises a classical branching algorithm, but one that decomposes into independent sub-problems rather than searching a single tree.
Like quantum composition, it combines the results of sub-problems, here by addition and maximisation.
Unconditional lower bounds in stronger models than ours are harder to obtain.
A lower bound for Max-Cut based on the quantum strong exponential time hypothesis (QSETH) would need adaptive reductions unless $\mathrm{NP}\subseteq\mathrm{pr\text{-}QSZK}$~\cite{huang2026}.
If the subexponential 3-SAT algorithm of~\cite{claude2026eth} is correct, the strong exponential time hypothesis fails~\cite[Cor.~5]{claude2026eth}, and with it the form of QSETH for $k$-SAT.
This is why Theorem~\ref{thm:lower} is stated for a restricted model.
Table~\ref{tab:compare} compares ways to evaluate a separator tree.
\section{Separator trees and \textsc{and}/\textsc{or} search}\label{sec:plans}

This section introduces the problem, the classical recursion whose running time our quantum algorithm takes the square root of, and two sources of separator trees, elimination forests and bisections.
Appendix~\ref{app:notation} collects the notation used throughout the paper.
Max 2-CSP asks to maximise $s_\emptyset+\sum_v s_v(x_v)+\sum_{uv\in E}s_{uv}(x_u,x_v)$ over $x\in[r]^V$, $r\ge2$, with integer scores of $b$ bits.
The constraint graph $G=(V,E)$ has $n$ vertices and $m$ edges.
Max-Cut is the case $r=2$ with $s_{uv}(a,a')=[a\neq a']$, and the Ising ground state with fields is the case with arbitrary unary and binary scores.
In Max $k$-CSP the constraints act on at most $k$ variables each, and its primal graph joins two variables that share a constraint.

\paragraph{Reductions.}
A vertex of degree $0$, $1$ or $2$ is eliminated exactly by max-plus elimination: $s_u(y)\mathrel{+}=\max_a[s_v(a)+s_{uv}(a,y)]$ for degree one, and $s_{uw}(y,z)\mathrel{+}=\max_a[s_v(a)+s_{uv}(a,y)+s_{vw}(a,z)]$ for degree two.
Parallel edges merge into one table.
Write $\rho(G)$ for $G$ reduced to minimum degree three; the result does not depend on the order~\cite{kneis2009}.

\paragraph{Separator trees.}
Fixing the value of a vertex $v$ removes $v$ from the graph and changes only the scores of its neighbours.
A separator tree chooses a set $B$ of vertices to fix such that, after the reductions, the rest of the graph splits into components.
Each component is a smaller instance, and the separator tree recurses on it.

\begin{definition}\label{def:plan}
A \emph{separator tree} is a rooted tree.
Node $t$ holds a connected reduced graph $P_t$ and a nonempty set $B_t\subseteq V(P_t)$, and its children are the components of $\rho(P_t-B_t)$.
Despite the name, $B_t$ need not be a balanced separator, and $\rho(P_t-B_t)$ may have a single component.
The sets $B_t$ are pairwise disjoint, so a separator tree has at most $n$ nodes.
Its \emph{depth} is the largest $\sum|B_t|$ along a root-to-leaf path, and its \emph{height} the largest number of nodes on one.
For a disconnected or unreduced $G$, a separator tree is a forest of separator trees for the components of $\rho(G)$.
A separator tree is \emph{static}: it is determined by the graph alone, not by the scores; for a randomised tree builder this means that its output is independent of the scores.
The graphs $P_t$ are the separator tree's \emph{pieces}, and we identify a node with its piece, writing $B_P$ for $B_t$ when $P=P_t$.
The deletion-reduction depth $\drd(G)$ is the least depth of a separator tree~\cite{edwards2016}.
\end{definition}

\begin{lemma}\label{lem:eval}
Fix a separator tree of $G$.
For a piece $P$ and any score tables $S$ on it,
\[ F_P(S)=\max_{x\in[r]^{B_P}}\Big[c_P(x;S)+\sum_{Q\text{ child}}F_Q(S_Q(x))\Big], \]
where $c_P$ and the child tables $S_Q(x)$ are computed from $S$ and $x$ in polynomial time, and $F_{\mathrm{root}}=\OPT$.
\end{lemma}

Since no score involves two components, Lemma~\ref{lem:eval} expresses the optimum of a piece, for each assignment of its branched vertices, as a constant plus the sum of the optima of its children, and Appendix~\ref{app:eval} proves it.
Its evaluation tree is an \textsc{and}/\textsc{or} search tree~\cite{dechter2007}, whose \textsc{or} nodes take the maximum over the branches $x$ of a node and whose \textsc{and} nodes add the optima of its children.
Classically, one enumerates all $r^{|B_t|}$ branches at every node.
This gives at most $n\,r^d$ leaves, and Lemma~\ref{lem:eval} is evaluated in time $r^d\poly(n)$ and polynomial space~\cite{scott2007}.
The quality of a separator tree is therefore its depth.

\paragraph{Elimination forests.}
Separator trees of large height arise from elimination forests, whose separator trees branch on one vertex at a time.

\begin{definition}\label{def:forest}
An \emph{elimination forest} of $G$ is a rooted forest on $V$ in which every edge of $G$ joins a vertex and one of its ancestors.
Its depth $t$ is the largest number of vertices on a root-to-leaf path, and the least depth of an elimination forest of $G$ is the tree-depth $\mathrm{td}(G)$~\cite{nesetril2006}.
For a constraint satisfaction problem, a pseudo-tree~\cite{dechter2007} is an elimination forest of the primal graph.
\end{definition}

Branching on the root of each tree, then on the roots of its subtrees, and so on, is \textsc{and}/\textsc{or} search over the forest, in time $r^t\poly(n)$ and polynomial space~\cite{dechter2007}.

\begin{proposition}\label{prop:td}
Let $G$ have an elimination forest of depth $t$.
Then $G$ has a separator tree of depth and height at most $t$, with at most $n$ nodes, each of which branches on one vertex.
It is computed from the forest in polynomial time, by branching on the top vertex of each piece and updating the forest after each reduction.
\end{proposition}

Appendix~\ref{app:td} proves it, using that tree-depth does not increase when a vertex is deleted or an edge is contracted, and that suppressing a vertex of degree two contracts one of its edges.
In particular $\drd(G)\le\mathrm{td}(G)$, and these separator trees have height up to $t$, which Theorem~\ref{thm:main}(b) below handles.

\paragraph{Separator trees from bisections.}
Edwards~\cite{edwards2016} builds separator trees of small depth and logarithmic height from bisections.
A bisection of a graph is a balanced partition of its vertices, into two halves whose sizes differ by at most one, and its width is the number of edges between the two halves.
The least width is the bisection width $\mathrm{bw}(G)$.

\begin{lemma}[adapted from Edwards~\cite{edwards2016}, Lemmas 3.3 and 3.4]\label{lem:edwards}
Let $P$ be cubic with a balanced bisection of $C$ crossing edges.
There is a set $D$ of vertices, chosen from the graph and the bisection, whose deletion with reductions leaves no component with more than $c_{\max}$ vertices, with $\lambda|D|+c_{\max}\le |P|/2+(\lambda-2)C+1$ for every real $\lambda\ge3$.
Consequently $\drd(G)\le(1/5+o(1))n$ for cubic $G$, by Monien--Preis bisections~\cite{monien2006}.
If every piece of the recursion has a bisection of at most $(\alpha+o(1))|P|$ edges, then $\drd(G)\le(\beta(\alpha)+o(1))n$ with $\beta(\alpha)=2\alpha/(1+4\alpha)$.
In both cases the separator tree has height $O(\log n)$ and is computed in polynomial time from the bisections.
\end{lemma}

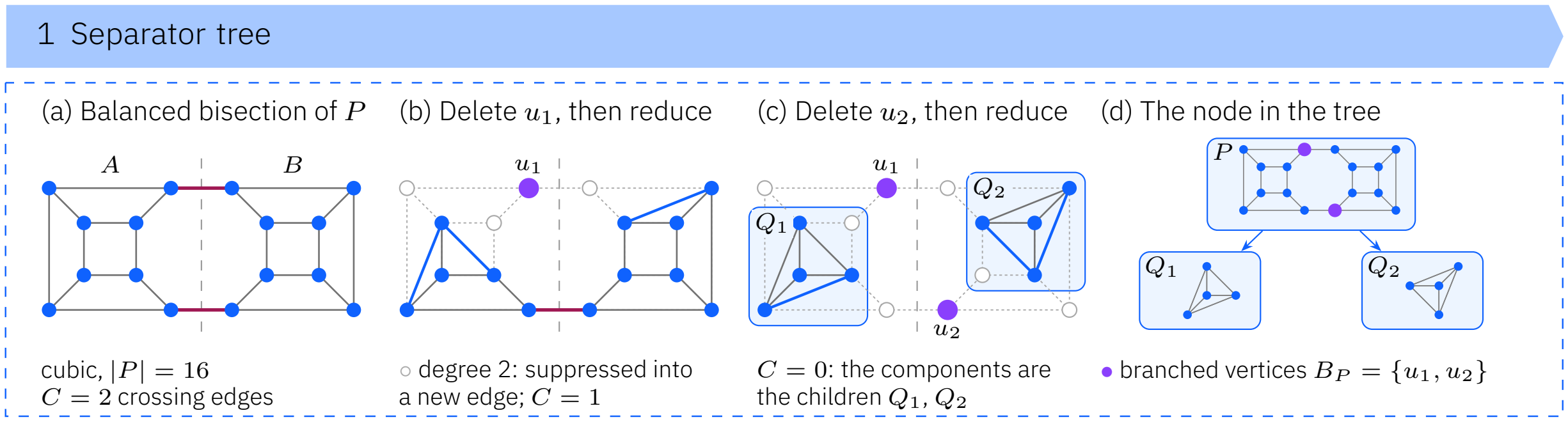
\begin{figure*}[htb]
\centering
\begin{tikzpicture}[
  font=\plexfig\scriptsize,
  >={Stealth[length=3.5pt]},
  hdr/.style={signal, signal to=east, signal pointer angle=130, fill=#1,
    text=white, minimum height=6.5mm, text width=15.3cm, align=left, minimum width=16.1cm, inner xsep=5pt,
    font=\plexfig\small, anchor=west},
  panel/.style={draw=ibmblue60, dashed, line width=0.45pt},
  ttl/.style={anchor=west, font=\plexfig\footnotesize},
  sub/.style={text=black},
  v/.style={circle, fill=ibmblue60, inner sep=0pt, minimum size=1.5mm},
  del/.style={circle, fill=ibmpurple60, inner sep=0pt, minimum size=2.1mm},
  ghost/.style={circle, draw=ibmgray40, fill=white, inner sep=0pt, minimum size=1.5mm, line width=0.4pt},
  e/.style={black!55, line width=0.5pt},
  ge/.style={ibmgray40, line width=0.35pt, dash pattern=on 0.8pt off 0.8pt},
  ne/.style={ibmblue60, line width=0.8pt},
  cut/.style={ibmmagenta70, line width=1pt},
  sep/.style={black!40, dashed, line width=0.4pt},
  piece/.style={draw=ibmblue60, fill=ibmblue10, rounded corners=3pt, line width=0.4pt},
]
\def\W{16.1}\def\H{3.45}
\node[hdr=ibmblue30] at (0,0) {\color{black}1\enspace Separator tree};
\draw[panel] (0,-0.48) rectangle ++(\W,-\H);

\newcommand{\cubes}[1]{%
  \foreach \n/\x/\y in {ATL/0/1.4, ATR/1.4/1.4, ABR/1.4/0, ABL/0/0, Atl/.4/1, Atr/1/1, Abr/1/.4, Abl/.4/.4,
      BTL/2.1/1.4, BTR/3.5/1.4, BBR/3.5/0, BBL/2.1/0, Btl/2.5/1, Btr/3.1/1, Bbr/3.1/.4, Bbl/2.5/.4}
    \coordinate (#1\n) at (\x,\y);}
\def\allA{ATL/ATR,ABR/ABL,ABL/ATL,Atl/Atr,Atr/Abr,Abr/Abl,Abl/Atl,ATL/Atl,ATR/Atr,ABR/Abr,ABL/Abl}
\def\allB{BTL/BTR,BTR/BBR,BBR/BBL,Btl/Btr,Btr/Bbr,Bbr/Bbl,Bbl/Btl,BTL/Btl,BTR/Btr,BBR/Bbr,BBL/Bbl}

\begin{scope}[shift={(0.25,-0.48)}]
  \node[ttl] at (0,-0.3) {(a) Balanced bisection of $P$};
  \begin{scope}[shift={(0.2,-2.35)}, scale=0.9]
    \cubes{a}
    \draw[sep] (1.75,-0.25) -- (1.75,1.75);
    \foreach \u/\w in \allA \draw[e] (a\u) -- (a\w);
    \foreach \u/\w in \allB \draw[e] (a\u) -- (a\w);
    \draw[cut] (aATR) -- (aBTL); \draw[cut] (aABR) -- (aBBL);
    \foreach \n in {ATL,ATR,ABR,ABL,Atl,Atr,Abr,Abl,BTL,BTR,BBR,BBL,Btl,Btr,Bbr,Bbl} \node[v] at (a\n) {};
    \node[anchor=south] at (0.7,1.45) {$A$};
    \node[anchor=south] at (2.8,1.45) {$B$};
  \end{scope}
  \node[sub, anchor=north west, align=left] at (0,-2.75) {cubic, $|P|=16$\\$C=2$ crossing edges};
\end{scope}

\begin{scope}[shift={(3.95,-0.48)}]
  \node[ttl] at (0,-0.3) {(b) Delete $u_1$, then reduce};
  \begin{scope}[shift={(0.2,-2.35)}, scale=0.9]
    \cubes{b}
    \draw[sep] (1.75,-0.25) -- (1.75,1.75);
    \foreach \u/\w in \allA \draw[ge] (b\u) -- (b\w);
    \foreach \u/\w in \allB \draw[ge] (b\u) -- (b\w);
    \draw[ge] (bATR) -- (bBTL);
    \foreach \u/\w in {ABR/ABL,Abr/Abl,Abl/Atl,ABR/Abr,ABL/Abl,BTR/BBR,BBR/BBL,Btl/Btr,Btr/Bbr,Bbr/Bbl,Bbl/Btl,BTR/Btr,BBR/Bbr,BBL/Bbl}
      \draw[e] (b\u) -- (b\w);
    \foreach \u/\w in {ABL/Atl,Abr/Atl,BTR/Btl} \draw[ne] (b\u) -- (b\w);
    \draw[cut] (bABR) -- (bBBL);
    \foreach \n in {ABR,ABL,Atl,Abr,Abl,BTR,BBR,BBL,Btl,Btr,Bbr,Bbl} \node[v] at (b\n) {};
    \foreach \n in {ATL,Atr,BTL} \node[ghost] at (b\n) {};
    \node[del, label={[inner sep=1pt]above:$u_1$}] at (bATR) {};
  \end{scope}
  \node[sub, anchor=north west, align=left] at (0,-2.75)
    {\textcolor{ibmgray40}{$\circ$} degree 2: suppressed into\\a new edge; $C=1$};
\end{scope}

\begin{scope}[shift={(7.65,-0.48)}]
  \node[ttl] at (0,-0.3) {(c) Delete $u_2$, then reduce};
  \begin{scope}[shift={(0.2,-2.35)}, scale=0.9]
    \cubes{c}
    \begin{scope}[on background layer]
      \draw[piece] (-0.18,-0.18) rectangle (1.18,1.18);
      \draw[piece] (2.32,0.22) rectangle (3.68,1.58);
    \end{scope}
    \draw[sep] (1.75,-0.25) -- (1.75,1.75);
    \foreach \u/\w in \allA \draw[ge] (c\u) -- (c\w);
    \foreach \u/\w in \allB \draw[ge] (c\u) -- (c\w);
    \draw[ge] (cATR) -- (cBTL); \draw[ge] (cABR) -- (cBBL);
    \foreach \u/\w in {Abr/Abl,Abl/Atl,ABL/Abl,ABL/Atl,Abr/Atl,Btl/Btr,Btr/Bbr,BTR/Btr,BTR/Btl}
      \draw[e] (c\u) -- (c\w);
    \foreach \u/\w in {Abr/ABL,Bbr/BTR,Bbr/Btl} \draw[ne] (c\u) -- (c\w);
    \foreach \n in {ABL,Atl,Abr,Abl,BTR,Btl,Btr,Bbr} \node[v] at (c\n) {};
    \foreach \n in {ATL,Atr,BTL,ABR,BBR,Bbl} \node[ghost] at (c\n) {};
    \node[del, label={[inner sep=1pt]above:$u_1$}] at (cATR) {};
    \node[del, label={[inner sep=1pt]below:$u_2$}] at (cBBL) {};
    \node[anchor=north west, text=black, inner sep=1pt, fill=ibmblue10, xshift=0.5pt, yshift=-0.5pt] at (-0.18,1.18) {$Q_1$};
    \node[anchor=north west, text=black, inner sep=1pt, fill=ibmblue10, xshift=0.5pt, yshift=-0.5pt] at (2.32,1.58) {$Q_2$};
  \end{scope}
  \node[sub, anchor=north west, align=left] at (0,-2.75) {$C=0$: the components are\\the children $Q_1$, $Q_2$};
\end{scope}

\begin{scope}[shift={(11.2,-0.48)}, mv/.style={circle, fill=ibmblue60, inner sep=0pt, minimum size=0.9mm},
    me/.style={black!50, line width=0.3pt}]
  \node[ttl] at (0,-0.3) {(d) The node in the tree};
  \node[piece, minimum width=2.15cm, minimum height=0.95cm] (P) at (2.3,-1.05) {};
  \node[anchor=north west, inner sep=1.5pt] at (P.north west) {$P$};
  \begin{scope}[shift={(1.6,-1.32)}, scale=0.45]
    \cubes{d}
    \foreach \u/\w in \allA \draw[me] (d\u) -- (d\w);
    \foreach \u/\w in \allB \draw[me] (d\u) -- (d\w);
    \draw[me] (dATR) -- (dBTL); \draw[me] (dABR) -- (dBBL);
    \foreach \n in {ATL,ABR,ABL,Atl,Atr,Abr,Abl,BTL,BTR,BBR,Btl,Btr,Bbr,Bbl} \node[mv] at (d\n) {};
    \foreach \n in {ATR,BBL} \node[circle, fill=ibmpurple60, inner sep=0pt, minimum size=1.4mm] at (d\n) {};
  \end{scope}
  \foreach \q/\cx/\ox/\oy/\vs in {1/1.15/0.5/0.5/{ABL,Abl,Abr,Atl}, 2/3.45/3.0/0.9/{BTR,Btr,Bbr,Btl}} {
    \node[piece, minimum width=1.25cm, minimum height=0.8cm] (Q\q) at (\cx,-2.15) {};
    \node[anchor=north west, inner sep=1.5pt] at (Q\q.north west) {$Q_\q$};
    \begin{scope}[shift={(\cx+0.12,-2.15)}, scale=0.5]
      \begin{scope}[shift={(-\ox,-\oy)}]
        \cubes{q\q}
        \foreach \u in \vs \foreach \w in \vs \draw[me] (q\q\u) -- (q\q\w);
        \foreach \u in \vs \node[mv] at (q\q\u) {};
      \end{scope}
    \end{scope}
    \draw[->, ibmblue60] (P) -- (Q\q);}
  \node[sub, anchor=north west] at (0,-2.75) {\textcolor{ibmpurple60}{$\bullet$} branched vertices $B_P=\{u_1,u_2\}$};
\end{scope}
\end{tikzpicture}
\caption{One node of Edwards' separator tree, step~(1) of Figure~\ref{fig:overview} in detail.
\textbf{(a)} A cubic piece $P$ with a balanced bisection of $C=2$ crossing edges.
\textbf{(b)} Deleting $u_1$, an endpoint of a crossing edge, leaves three vertices of degree two, which the reductions suppress into new edges.
\textbf{(c)} The second deleted vertex $u_2$ lies on the larger side, and afterwards no edge crosses.
No vertex has two crossing edges in this example, so no vertex is moved (Appendix~\ref{app:edwards}).
\textbf{(d)} The components $Q_1$ and $Q_2$ are the children of $P$, and $B_P=\{u_1,u_2\}$.}
\label{fig:plan}
\end{figure*}

\paragraph{Edwards' separator tree.}
In \emph{Edwards' separator tree}, $B_t$ is the set $D$ of Lemma~\ref{lem:edwards} applied to the piece $P_t$ and its bisection.
The leaves are the pieces below a constant size $N_0$, with $B_t=V(P_t)$.
One node lumps the interleaved deletions and reductions, whose result is $\rho(P-D)$~\cite{kneis2009}, as in Edwards' Lemmas~4.3 and~4.6.
Appendix~\ref{app:edwards} explains how we read Edwards' lemma and derives its second statement, and Figure~\ref{fig:plan} builds one node.

Gaspers' bisections have width $(c_3+o(1))n$ with $c_3=\tfrac{3}{4\pi}\arccos\tfrac56\approx0.1398$~\cite[Cor.~1.2]{gaspers2026}.
With them, Lemma~\ref{lem:edwards} gives depth $(\beta+o(1))n$ on cubic graphs, with $\beta=\beta(c_3)=0.1793409\ldots$, hence the classical polynomial-space bound $1.133^n$.
This recursion, of logarithmic height, is the classical algorithm that we quantise.
Its bound matches the one Gaspers obtains by Gaspers and Sorkin's separate, measure and conquer~\cite[Thm.~C.3]{gaspers2026}, which seems to us to follow a separator tree of polynomial height and would then be covered by Theorem~\ref{thm:main}(b) below.

\paragraph{Computing the bisections.}
Gaspers computes his bisections in deterministic time $n^{2+o(1)}$~\cite[Cor.~10.2]{gaspers2026}, a step that his Lean proof does not cover.
Proposition~\ref{prop:lv} computes them instead from lemmas of his Lean proof, recombined and checked in Lean, so our results do not depend on that step.

\begin{proposition}\label{prop:lv}
For every $\alpha>c_3$ there is $N$ such that a randomised algorithm finds, for every graph of maximum degree three on $n\ge N$ vertices, a balanced bisection with at most $\alpha n$ crossing edges.
It runs in independent rounds, each of polynomial time and successful with probability at least $1/2$, so its expected time is polynomial, and the bisection it outputs is always correct.
\end{proposition}

The algorithm labels the vertices with Gaspers' local Gaussian field, checks that every load of the labelling is small, and builds his path decomposition and a bisection from it.
Appendix~\ref{app:lv} proves it.
With at most $n$ rounds per piece, Edwards' separator tree, which has at most $n$ pieces, is built in polynomial time, and its bisections meet Proposition~\ref{prop:lv} except with probability at most $n2^{-n}$, which the bounded error of our algorithms absorbs.

\section{Exact transducers}\label{sec:transducers}

Our algorithm is built from the exact transducers of Belovs, Jeffery and Yolcu~\cite{bjy2024}, which avoid error reduction.
This section recalls the framework and the six facts that we use.
A transducer is a unitary that performs a desired transformation exactly, with the help of an auxiliary state, the \emph{catalyst}, which it returns unchanged.
The squared norm $W$ of the catalyst plays the role of query complexity: a transducer of complexity $W$ and time $T$ yields an algorithm of time about $W\cdot T$.
When one transducer calls another, the complexities multiply along the call path and the times add.
A separator tree with one transducer per node therefore has a complexity that is a sum, over paths, of products of per-node constants.
Each product is $r^{d/2}$ times a polynomial, provided each node costs $C_0r^{|B_t|/2}$ with an absolute constant $C_0$ and the separator tree has height $O(\log n)$.
Section~\ref{sec:anyheight} removes the condition on the height, for $W$ and for the time.

Formally, a unitary $S$ on $\mathcal H\oplus\mathcal L$ \emph{transduces} $\xi\rightsquigarrow\tau$ if $S(\xi\oplus v)=\tau\oplus v$ for some $v\in\mathcal L$, the catalyst.
Its transduction complexity is $W=\|v\|^2$.
Exactness refers to a gate set that contains the rotations our constructions need, such as the reflections of the star walk in Lemma~\ref{lem:detect} and the uniform superposition over affine maps in Lemma~\ref{lem:seeded}.
Over a finite universal gate set each gate is approximated to precision $1/\poly(W\,T)$ at polylogarithmic cost, by the Solovay--Kitaev theorem~\cite{dawson2006}.
This multiplies the gate count of Theorem~\ref{thm:main} by a $\poly(n,b,r)$ factor, and the final error stays bounded.
We use six facts, labelled (T1)--(T6) for later reference.

The first two concern implementation and sequencing.
By (T1)~\cite[Thm.~3.2]{bjy2024}, $O(1+W)$ controlled executions of $S$ approximate $\xi\mapsto\tau$ to constant error.
By (T2)~\cite[Def.~9.8, Prop.~9.9]{bjy2024}, $L$ aligned canonical transducers $S_1,\dots,S_L$ in sequence form a canonical transducer with $W=\sum_iW_i$ and time $O(L)+\sum_iT_C(S_i)$, where $T_C$ is the time of the controlled version \cite[Sec.~4.4]{bjy2024}.

Our third fact is functional composition.
A transducer is canonical if it applies the oracle once, to the query part of the catalyst, and then an oracle-free unitary \cite[Sec.~3.3]{bjy2024}.
By (T3)~\cite[Prop.~3.7]{bjy2024}, if a canonical $S_A$ queries the action of a canonical $S_B$, then $W(S_A\circ S_B)=W(S_A)+W(S_B\text{ on the query state of }S_A)$, and $S_A\circ S_B$ is canonical with controlled times adding, $T(S_A\circ S_B)=T_C(S_A)+T_C(S_B)$ \cite[Prop.~9.11]{bjy2024}.

Three further facts provide the building blocks.
By (T4)~\cite[Thm.~6.1]{bjy2024}, the electric walk on a bipartite graph with marked set $M$ transduces $\xi\rightsquigarrow-\xi$ if $M=\emptyset$ and $\xi\rightsquigarrow\xi$ otherwise, exactly, with $W$ the total weight or the effective resistance.
By linearity (T5)~\cite[Prop.~9.4, eq.~(3.7)]{bjy2024}, if $S$ reads a register $s$ without changing it and transduces $\xi_s\rightsquigarrow\tau_s$ on each basis state, then it transduces $\sum_s\alpha_s|s\rangle\xi_s\rightsquigarrow\sum_s\alpha_s|s\rangle\tau_s$ with $W=\sum_s|\alpha_s|^2W_s$.
Finally, by (T6)~\cite[Prop.~10.4]{bjy2024}, a transducer $S$ with aligned queries has a canonical version with the same action, time $O(T(S))$, and $W=W(S)+L$, where $L$ is the squared norm of what $S$ queries when run on $\xi\oplus v$.
Facts (T2) and (T3) are what make nested composition possible: complexities multiply along a call path, and times add.
The next section exploits this.

\section{Quantum evaluation of separator trees}\label{sec:method}

We now combine Sections~\ref{sec:plans} and~\ref{sec:transducers}.
The idea is to place one maximum-finding transducer at every node of a separator tree.

\subsection{A quantum maximum at every node}\label{sec:why}

Quantum maximum finding~\cite{durr1996} over the $N=r^{|B_P|}$ branches of every node makes $O(\sqrt N)$ recursive calls, and the costs multiply to $r^{d/2}$ along the deepest path, up to a constant factor per level.
Each call errs with constant probability, and majority votes over order $n\log r$ repetitions per level cost $n^{O(\log n)}$ at logarithmic height (Section~\ref{sec:related}).

Exact transducers remove the error, but then $C_0$ must be absolute (Section~\ref{sec:transducers}).
The exact bitwise maximum, one search per bit, has $C_0\approx b'/2$ for the $b'=b+O(\log n)$ bits of a node's values.
With it, the proof of Theorem~\ref{thm:main}(a) gives the factor $(b')^h=n^{O(\log(b+\log n))}$ on Edwards' separator trees, in polynomial space.
Seeded maximum finding removes this factor.

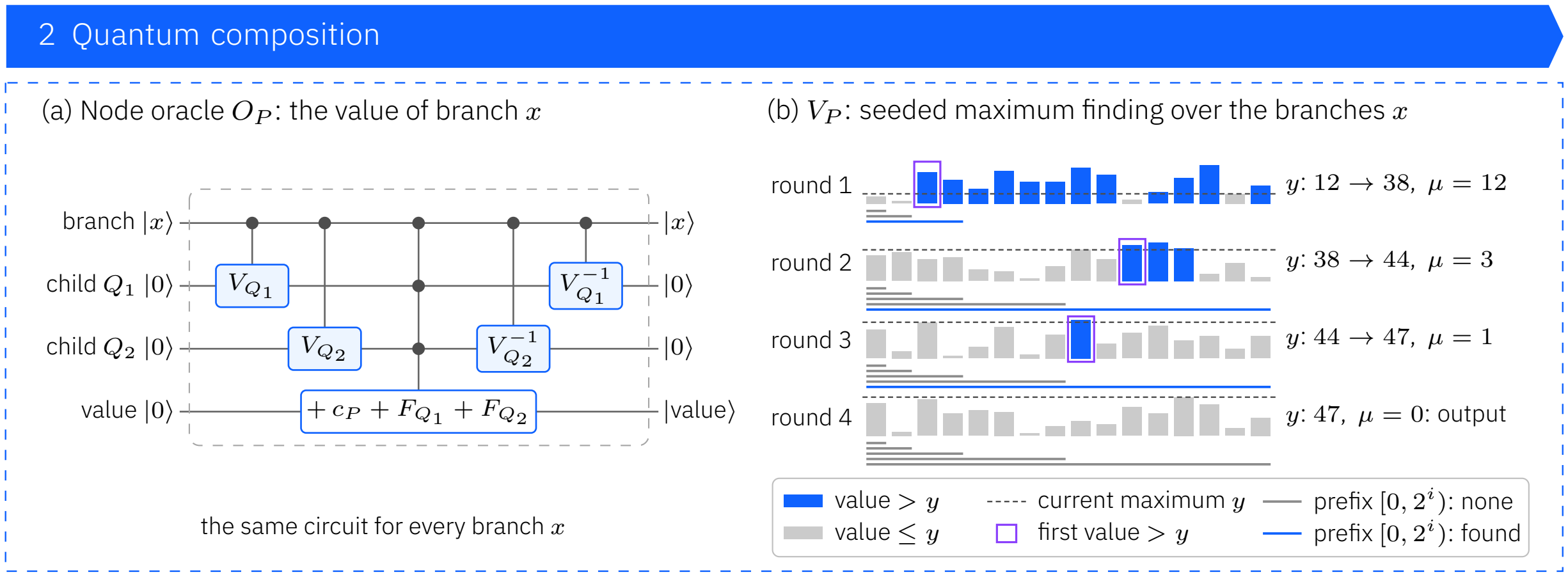
\begin{figure*}[htb]
\centering
\begin{tikzpicture}[
  font=\plexfig\scriptsize,
  >={Stealth[length=3.5pt]},
  hdr/.style={signal, signal to=east, signal pointer angle=130, fill=#1,
    text=white, minimum height=6.5mm, text width=15.3cm, align=left, minimum width=16.1cm, inner xsep=5pt,
    font=\plexfig\small, anchor=west},
  panel/.style={draw=ibmblue60, dashed, line width=0.45pt},
  ttl/.style={anchor=west, font=\plexfig\footnotesize},
  sub/.style={text=black},
  wire/.style={black!60, line width=0.5pt},
  gate/.style={draw=ibmblue60, fill=white, rounded corners=1.5pt, line width=0.5pt,
    minimum height=4.4mm, minimum width=7.5mm, inner sep=1.5pt},
  child/.style={gate, fill=ibmblue10},
  ctl/.style={circle, fill=black!70, inner sep=0pt, minimum size=1.3mm},
  imp/.style={fill=ibmblue60}, non/.style={fill=ibmgray40!60},
  thr/.style={black!70, dash pattern=on 1.5pt off 1pt, line width=0.45pt},
  first/.style={draw=ibmpurple60, line width=0.6pt},
  neg/.style={black!45, line width=0.7pt}, hit/.style={ibmblue60, line width=0.7pt},
]
\def\W{16.1}\def\H{5.05}
\node[hdr=ibmblue60] at (0,0) {2\enspace Quantum composition};
\draw[panel] (0,-0.48) rectangle ++(\W,-\H);

\begin{scope}[shift={(0.25,-0.48)}]
  \node[ttl] at (0,-0.3) {(a) Node oracle $O_P$: the value of branch $x$};
  \begin{scope}[shift={(0,-1.45)}]
    \def\L{1.55}\def\R{6.5}
    \foreach \y/\nm/\inp/\out in {0/branch/{|x\rangle}/{|x\rangle}, -0.65/{child $Q_1$}/{|0\rangle}/{|0\rangle},
        -1.3/{child $Q_2$}/{|0\rangle}/{|0\rangle}, -1.95/value/{|0\rangle}/{|\text{value}\rangle}} {
      \draw[wire] (\L,\y) -- (\R,\y);
      \node[anchor=east, inner sep=1pt] at (\L,\y) {\nm\ $\inp$};
      \node[anchor=west, inner sep=1pt] at (\R,\y) {$\out$};}
    \foreach \x/\y/\lab in {2.3/-0.65/{V_{Q_1}}, 3.05/-1.3/{V_{Q_2}}, 5.0/-1.3/{V_{Q_2}^{-1}}, 5.75/-0.65/{V_{Q_1}^{-1}}} {
      \draw[wire] (\x,0) -- (\x,\y); \node[ctl] at (\x,0) {};
      \node[child] at (\x,\y) {$\lab$};}
    \draw[wire] (4.02,0) -- (4.02,-1.95);
    \foreach \y in {0,-0.65,-1.3} \node[ctl] at (4.02,\y) {};
    \node[gate] at (4.02,-1.95) {$+\,c_P+F_{Q_1}+F_{Q_2}$};
    \draw[black!35, dashed, rounded corners=3pt] (1.65,0.35) rectangle (6.4,-2.3);
  \end{scope}
  \node[sub, anchor=west] at (1.65,-4.6) {the same circuit for every branch $x$};
\end{scope}

\begin{scope}[shift={(7.75,-0.48)}]
  \node[ttl] at (0,-0.3) {(b) $V_P$: seeded maximum finding over the branches $x$};
  \def\bw{0.2}\def\bs{0.265}\def\hs{0.0085}
  \foreach \j/\y/\m/\t/\ni/\nx/\vals in {
      1/12/12/2/2/38/{9,3,38,29,18,40,27,27,44,35,5,14,31,47,12,22},
      2/38/3/10/4/44/{31,35,27,29,14,12,3,18,38,27,44,47,40,9,22,5},
      3/44/1/8/4/47/{35,9,44,3,14,38,5,29,47,18,31,40,22,27,12,27},
      4/47/0/-1/4/47/{40,5,44,27,31,29,3,12,18,14,35,27,47,38,9,22}} {
    \begin{scope}[shift={(1.15,{-0.45-0.8*\j})}]
      \node[anchor=east, inner sep=1pt] at (-0.1,0.2) {round \j};
      \foreach \v [count=\k from 0] in \vals {
        \ifnum\v>\y \fill[imp] (\k*\bs,0) rectangle ++(\bw,\v*\hs);
        \else \fill[non] (\k*\bs,0) rectangle ++(\bw,\v*\hs); \fi}
      \draw[thr] (-0.04,\y*\hs) -- (16*\bs,\y*\hs);
      \foreach \i in {0,...,\ni} {
        \pgfmathtruncatemacro\len{2^\i}
        \ifnum\i=\ni \ifnum\t<0 \def\pc{neg}\else\def\pc{hit}\fi \else \def\pc{neg}\fi
        \draw[\pc] (0,-0.075-0.055*\i) -- (\len*\bs-0.06,-0.075-0.055*\i);}
      \ifnum\t<0
        \node[anchor=west, inner sep=1pt] at (16*\bs+0.05,0.2) {$y$: $47$, \ $\mu=0$: output};
      \else
        \draw[first] (\t*\bs-0.035,-0.035) rectangle ++(\bw+0.07,{0.07+\hs*47});
        \node[anchor=west, inner sep=1pt] at (16*\bs+0.05,0.2) {$y$: $\y\to\nx$, \ $\mu=\m$};
      \fi
    \end{scope}}
  \begin{scope}[shift={(0.3,-4.33)}, every node/.style={anchor=west, inner sep=1pt}]
    \draw[black!25, fill=white, rounded corners=2pt, line width=0.4pt] (-0.12,0.24) rectangle (7.7,-0.57);
    \fill[imp] (0,-0.06) rectangle ++(0.4,0.13);     \node at (0.48,0) {value $>y$};
    \fill[non] (0,-0.39) rectangle ++(0.4,0.13);     \node at (0.48,-0.33) {value $\le y$};
    \draw[thr] (2.1,0) -- ++(0.4,0);                 \node at (2.58,0) {current maximum $y$};
    \draw[first] (2.2,-0.42) rectangle ++(0.2,0.18); \node at (2.58,-0.33) {first value $>y$};
    \draw[neg] (4.95,0) -- ++(0.4,0);                \node at (5.43,0) {prefix $[0,2^i)$: none};
    \draw[hit] (4.95,-0.33) -- ++(0.4,0);            \node at (5.43,-0.33) {prefix $[0,2^i)$: found};
  \end{scope}
\end{scope}
\end{tikzpicture}
\caption{One node of the quantum composition, step~(2) of Figure~\ref{fig:overview} in detail.
\textbf{(a)} The node oracle $O_P$ writes the value $c_P(x)+\sum_jF_{Q_j}$ of branch $x$, calling the children's transducers and their inverses.
The child tables' reversible computation is not drawn.
\textbf{(b)} Seeded maximum finding (Algorithm~\ref{alg:seeded}) on $16$ values for fixed seeds.
Each round reorders the values and detects, on doubling prefixes, the first value above the current maximum $y$.
Here $\mu$ counts the values above $y$, and the round finding none certifies the maximum.}
\label{fig:composition}
\end{figure*}

\subsection{Detection}\label{sec:detect}

\begin{lemma}[detection]\label{lem:detect}
\textup{(a)} For $g:[\ell]\to\mathbb Z$ with $b$-bit values, a threshold $\theta$ and the marked set $M=\{x:g(x)\ge\theta\}$, there is an exact transducer that writes the bit $[M\ne\emptyset]$, with $W\le\sqrt\ell/2$ if $M$ is empty and $W\le\sqrt\ell/(2|M|)$ otherwise, and time $O(\log\ell+b)$ plus $q\le2$ calls to $g$ (computing and uncomputing the marking).
Its canonical form (T6) has the same time up to a constant and at most $3$ times this $W$.
\textup{(b)} If instead the leaf phases of its star walk, $-1$ on marked and $+1$ on unmarked leaves, are given by exact canonical transducers, one per leaf, whose catalysts have squared norm at most $W_c$, the walk is an exact transducer of phase $+1$ if some leaf is marked and $-1$ otherwise, with $W\le\sqrt\ell\,(1+W_c)$.
\end{lemma}
Detection, deciding whether some element exceeds a threshold, is the basic step of our maximum finding.
Part (a) follows from (T4) applied to a star graph (Appendix~\ref{app:detect}), and Section~\ref{sec:seeded} uses it to test prefixes of a random order.
Part (b) is Belovs, Jeffery and Yolcu's bound on functional composition~\cite[eq.~(3.17)]{bjy2024} applied to this walk, and Section~\ref{sec:anyheight} uses it.

\subsection{Seeded maximum finding}\label{sec:seeded}

\begin{lemma}[seeded maximum finding]\label{lem:seeded}
For $N\ge1$ and $g:[N]\to\mathbb Z$ with $b$-bit values, given by a clean value oracle $|x\rangle|0\rangle\mapsto|x\rangle|g(x)\rangle$ and its inverse, there is an exact transducer with canonical stages that writes $\max_xg(x)$, together with work registers in a state that depends on $g$ only, with $W\le C_0\sqrt N$ for an absolute constant $C_0$ independent of $b$ and $g$, and time $\poly(\log N,b)$.
Copying the value and running the transducer backwards gives a clean output with $W\le 2C_0\sqrt N$.
\end{lemma}

The idea is to run Dürr and Høyer's algorithm~\cite{durr1996} with a fresh random order in each round.
Round $j$ looks for the first element, in a pairwise-independent random order, that is larger than the current value.
With constant probability this element lies in the better half of the improving elements, so their number halves.
The expected costs of the rounds then form a geometric series that sums to $O(\sqrt N)$, whatever $b$.
The random orders are never sampled.
Their seeds are held in superposition, and by linearity the whole procedure is an exact transducer whose complexity is the average over the seeds.
Algorithm~\ref{alg:seeded} states it, and Figure~\ref{fig:composition}(b) shows a run.

\begin{figure}[tb]
\begin{algo}[seeded maximum finding]\label{alg:seeded}
Input: an oracle for $g:[N]\to\mathbb Z$ with $b$-bit values.
\begin{enumerate}[itemsep=2pt,topsep=3pt]
\item Pad $[N]$ to the least power of two $K=2^k\ge\max(N,2)$ with elements of value $-\infty$.
Let $R=\lceil32\ln((b+4)K^{3/2})\rceil$.
Prepare seed registers $\pi_0,\dots,\pi_R$, each in uniform superposition over the affine maps of $\mathrm{GF}(2^k)$.
\item Set $y:=g(\pi_0(0))$.
\item For $j=1,\dots,R$:
  \begin{enumerate}[itemsep=1pt,topsep=2pt]
  \item Find the first position $t_j$ at which $\pi_j$ holds an $x$ with $g(x)>y$: test the prefixes $[0,2^i)$, $i=0,1,\dots$, with Lemma~\ref{lem:detect}, then binary-search inside the last doubling.
  \item If there is no such position, output $y$ and stop.
Otherwise set $y:=g(\pi_j(t_j))$.
  \end{enumerate}
\item If $R$ rounds did not suffice, determine the maximum bit by bit, with one detection per bit, and confirm it with one more round of step~3.
\end{enumerate}
\end{algo}
\end{figure}

Appendix~\ref{app:seeded} gives the proof.
Numerically, the sample mean of $W_s/\sqrt N$ over $40$ to $300$ seeds per input lies between $3.5$ and $6.4$ for $N$ up to $2^{20}$, on sorted, random, tied and single-outlier inputs, with the affine family of the proof and with uniformly random and Feistel permutations.
We compute $W_s$ by exact linear algebra for $N\le64$ and from closed-form catalyst norms above.
These are measurements on chosen inputs.
The proven bound is $\mathbb E_sW_s\le B\sqrt K+2$ with $B<726$.
The bitwise maximum costs up to $(b/2)\sqrt N$.

\subsection{Composition along a separator tree}\label{sec:proof}

At node $P$ of a separator tree, the \emph{node oracle} $O_P$ is the clean value oracle $|x\rangle|0\rangle\mapsto|x\rangle|g_P(x)\rangle$ for $g_P(x)=c_P(x)+\sum_jF_{Q_j}(S_{Q_j}(x))$.
It computes the child tables $S_{Q_j}(x)$ reversibly, runs the children's transducers $V_{Q_j}$, adds $c_P(x)$ and their values into a fresh value register, runs the inverses $V_{Q_j}^{-1}$, and uncomputes the tables (Figure~\ref{fig:composition}(a)).
The children are exact, so the inverses return their work registers to blank.
The node's transducer $V_P$ is seeded maximum finding with oracle $O_P$ and its inverse, and the comparisons with thresholds happen inside its detection stages (Lemma~\ref{lem:detect}).
This gives our main theorem.

\begin{theorem}[main]\label{thm:main}
Let $G$ have a separator tree of depth $d$ and height $h$ (Definition~\ref{def:plan}), given classically.
\textup{(a)} Max 2-CSP on $G$ with $b$-bit scores is solved with bounded error by a quantum circuit with $\poly(n,b,r)$ qubits and $r^{d/2}(4c_{\mathrm{node}})^h\poly(n,b,r)$ gates, where $c_{\mathrm{node}}<1{,}028$ is the absolute constant of the proof of Lemma~\ref{lem:seeded} before canonical forms (Appendix~\ref{app:seeded}).
\textup{(b)} For every height, Max 2-CSP on $G$ is solved with bounded error by a quantum circuit with $\poly(n,b,r)$ qubits and $r^{d/2}\poly(n,b,r)$ gates, where the degree of the polynomial is an absolute constant.
Edwards' separator trees have $h=O(\log n)$, so for them the factor $(4c_{\mathrm{node}})^h$ of \textup{(a)} is polynomial.
\end{theorem}

Appendix~\ref{app:main} proves part (a) in three steps.
First, every node's transducer is exact, by induction from the leaves.
Second, the complexity is a product of per-node factors along a path, $W\le n(4c_{\mathrm{node}})^hr^{d/2}$.
Third, composed from the root down, the time adds up over the nodes, $T\le2n(h+1)\poly(n,b,r)$.
The third step is where the separator tree must be static: in the circuit model every tree node must be a single fixed circuit for the times to add, which holds because the separator tree does not depend on the scores.
In the corollaries of Sections~\ref{sec:cubic}--\ref{sec:ext}, the factor $\poly(n,r)$, and $(4c_{\mathrm{node}})^h$ for height $O(\log n)$, are absorbed in the $o(1)$ of the exponent, which leaves $\poly(b)$.
Section~\ref{sec:anyheight} and Appendix~\ref{app:anyheight} prove part (b).

\subsection{Size of the overhead}\label{sec:overhead}

For Edwards' separator trees the factor $(4c_{\mathrm{node}})^h$ is polynomial, but of large degree.
On cubic graphs with Gaspers' bisections, Lemma~\ref{lem:edwards} with $\lambda=3$ leaves every child at most $(1/2+c_3+o(1))|P|+1$ vertices.
Hence $h\le(1.553+o(1))\log_2n$ and $(4c_{\mathrm{node}})^h\le n^{1.553\log_2(4c_{\mathrm{node}})+o(1)}$.
Our proof bounds $W/\sqrt N$ of seeded maximum finding by $c_{\mathrm{node}}<1{,}028$, and canonical forms only add a term $2k_P$ for a node's calls of its children (Appendix~\ref{app:main}).
So $(4c_{\mathrm{node}})^h$ is about $n^{18.6}$, while the measured ratio $\mathbb E_sW_s/\sqrt N$ of at most $6.4$ would give about $n^{7.3}$.
The remaining $\poly(n,b,r)$ comprises a factor $n$ from the paths in $W$, $2n(h+1)$ from the nodes in $T$, and the time of a node's reversible arithmetic, of degree a few in $n$ since $\log N=|B_P|\log r$ can be linear in $n$.

These statements are asymptotic.
The $o(1)$ in the height hides the piece size from which Gaspers' bisections are effective.
Our proof of Proposition~\ref{prop:lv} needs pieces of more than $10^{67}$ vertices already for $\alpha=c_3+0.04$, with labels of radius $83$, and this $\alpha$ is still above the $1/6$ of Monien and Preis, so the piece size from which Gaspers' bisections are better is larger still.
The tree builder of Section~\ref{sec:cubic} tries radii up to $\frac1{20}\log_2|P|$, so it reaches radius $83$ only on pieces of at least $2^{1660}$ vertices.
On smaller pieces, Monien and Preis' bisections give the coefficient $1.71$ in place of $1.553$.
At realistic $n$ the overhead thus need not be smaller than the $n^{O(\log n)}$ of~\cite{senge2026}, although every bound of Sections~\ref{sec:cubic}--\ref{sec:ext} absorbs it in $r^{o(n)}$.

\subsection{Separator trees of any height}\label{sec:anyheight}

The factor $(4c_{\mathrm{node}})^h$ is exponential for separator trees of large height.
For those of Proposition~\ref{prop:td}, with $h\le t$, it can reach $(4c_{\mathrm{node}})^{t}$, far more than the speedup $r^{t/2}$ for every $r<(4c_{\mathrm{node}})^2$, and merging nodes still leaves a superpolynomial factor (Section~\ref{sec:tdres}).
Three observations remove it from the transduction complexity.
First, at every node at most one child has more than half of the node's vertices.
Call a child of largest piece \emph{heavy} and the others \emph{light}, as in heavy-path decompositions~\cite{sleator1983}.
A root-to-leaf path then has at most $\log_2n$ light edges, and only light children need an exact value in every test, while the heavy child's exact value is read only $O(\log N)$ times per node in expectation.
Second, along a maximal path of heavy children, a \emph{chain}, detection needs no constant per level.
By Lemma~\ref{lem:detect}(b), a star walk is again a leaf phase after a sign change, so a walk whose leaves are walks has the factor $1$ per level, as for iterated functions~\cite[Thm.~3.12]{bjy2024} and composed span programs~\cite[Thm.~4.3]{reichardt2009}.
With a computation of a value between levels, it is the transducer form of the switch-case composition of~\cite[Lemma~2]{childs2022}.
Third, seeded maximum finding along a chain needs the exact value of only one branch per round, and it runs $O(\log N)$ rounds in expectation, which is small against $\sqrt N$ once consecutive nodes of the chain with few branches are merged into one node.

Appendix~\ref{app:anyheight} turns these observations into the proof of Theorem~\ref{thm:main}(b).
It merges the nodes of a chain with fewer than $\Lambda=2^{32}$ branches with their heavy children, which raises the depth by less than $2\log_r\Lambda$ per light edge of a path, and composes canonical pieces from the root down, as in Theorem~\ref{thm:main}(a).
The constants are crude.
The transduction complexity is at most $(2\Gamma\Lambda)^{\lfloor\log_2n\rfloor+1}$ times the number of nodes times $r^{d/2}$, with $\Gamma<2^{20}$, so the degree is below $55$.
For Edwards' separator trees, the factor $(4c_{\mathrm{node}})^h$ of Theorem~\ref{thm:main}(a) has the smaller degree, about $18.6$.
\section{Results}\label{sec:results}

We now apply Theorem~\ref{thm:main}, and Table~\ref{tab:results} summarises the results on sparse graphs.
Their headline exponents use Gaspers' bisections, with at most $c_3n+o(n)$ crossing edges for every graph of maximum degree three~\cite[Cor.~1.2]{gaspers2026}, and Proposition~\ref{prop:lv} computes bisections with at most $\alpha n$ crossing edges for every fixed $\alpha>c_3$ in expected polynomial time.
We give the exponents without his theorem alongside.

\subsection{Elimination forests and pseudo-trees}\label{sec:tdres}

Proposition~\ref{prop:td} turns an elimination forest into a separator tree of no larger depth, and Theorem~\ref{thm:main}(b) evaluates it whatever its height.
By Corollary~\ref{cor:kcsp} below, both hold for constraints of any fixed arity, with separator trees of the primal graph.

\begin{corollary}\label{cor:td}
Let a Max $k$-CSP instance, with $k$ fixed, $n$ variables, $r$ values per variable and integer scores of $b$ bits, be given with an elimination forest of depth $t$ of its primal graph.
It is solved with bounded error by a quantum circuit with $\poly(n,b,r)$ qubits and $r^{t/2}\poly(n,b,r)$ gates.
\end{corollary}
The separator tree of Proposition~\ref{prop:td} has depth at most $t$ and at most $n$ nodes, so Theorem~\ref{thm:main}(b) and Corollary~\ref{cor:kcsp} give the bound.
Most probable explanation (MPE) inference in a graphical model is the case of scores that are the logarithms of the factors, here integers of $b$ bits, and a pseudo-tree is an elimination forest of the primal graph~\cite{dechter2007}.
Classically, \textsc{and}/\textsc{or} search over the same pseudo-tree takes time $r^t\poly(n)$ in polynomial space~\cite{dechter2007}, and Corollary~\ref{cor:td} is its square root up to a polynomial factor.
Tropical (max-plus) formulas, which compute only with $\max$ and $+$ and use every intermediate value once, need $2^{\Omega(t/\Delta)}$ gates for maximum weight independent set, a Max 2-CSP, on graphs of tree-depth $t$ and maximum degree $\Delta$~\cite{korhonen2021}.
Dynamic programming over a tree decomposition of width $\mathrm{tw}$ takes time $r^{\mathrm{tw}+1}\poly(n)$, but exponential space, and the exponent of Corollary~\ref{cor:td} is smaller whenever $t\le2\,\mathrm{tw}+1$.
Since the polynomial factor of the transduction complexity has degree below $55$, the bound matters when $t$ is large compared with $\log n$, for instance for $t=n^{\varepsilon}$.

Merging nodes alone already helps every composition that pays a constant factor per node.
With Theorem~\ref{thm:main}(a), it gives time $r^{d/2}2^{O(\sqrt{d\log r\log n})}\poly(n,b,r)$ for a separator tree of depth $d$, which is $r^{d/2+o(d)}\poly(b)$ for $d=\omega(\log n)$ (Appendix~\ref{app:tdmore}).
Theorem~\ref{thm:main}(b) replaces this superpolynomial factor by a polynomial whose degree is an absolute constant.

\begin{table*}[t]
\begin{minipage}[c]{0.705\textwidth}\centering\small
\renewcommand{\arraystretch}{1.12}
\setlength{\tabcolsep}{5pt}
\begin{tabular}{@{}lllll@{}}
\toprule
 & \multicolumn{2}{c}{Classical time $r^{x}$} & \multicolumn{2}{c}{Quantum, poly space (this work)}\\
\cmidrule(lr){2-3}\cmidrule(l){4-5}
Instances & poly space & exp.\ space & time $r^{x}$ & overhead\\
\midrule
elimination forest, depth $t$ & $t$ & $\mathrm{tw}+1$ & $\boldsymbol{t/2}$ & $n^{O(1)}$\\
\midrule
max.\ degree $3$ & $0.1794n$ & $0.1399n$ & $\boldsymbol{0.0897n}$ & $n^{O(1)}$\\
max.\ degree $4$ & $0.1699m$ & $0.1243m$ & $\boldsymbol{0.08492m}$ & $n^{O(1)}$\\
$m$ edges & $0.1759m$ & $0.1459m$ & $\boldsymbol{0.08794m}$ & $n^{O(1)}$\\
average degree $10$ & $0.6881n$\,\textsuperscript{\dag} & $0.6397n$ & $\boldsymbol{0.3441n}$ & $n^{O(1)}$\\
one cardinality constraint & $0.1759m$ & $0.1459m$ & $\boldsymbol{0.08794m}$ & $n^{O(\log n)}$\\
Max 3-CSP, $3$ occurrences & $0.5164n$\,\textsuperscript{\ddag} & $7n/16$ & $\boldsymbol{0.2582n}$ & $n^{O(1)}$\\
\bottomrule
\end{tabular}
\end{minipage}\hfill
\begin{minipage}[c]{0.27\textwidth}\centering\begin{tikzpicture}[font=\plexfig\scriptsize]
\begin{axis}[
  scale only axis, width=100pt, height=84pt,
  xmin=3, xmax=20, ymin=0, ymax=0.9,
  axis lines=left, axis line style={-, black, line width=0.5pt},
  tick style={black, line width=0.5pt}, tick align=outside, major tick length=2pt,
  xtick={3,5,10,15,20}, xticklabels={3,5,10,15,20},
  ytick={0,0.2,0.4,0.6,0.8}, yticklabels={0,0.2,0.4,0.6,0.8},
  tick label style={font=\plexfig\scriptsize}, label style={font=\plexfig\scriptsize},
  xlabel={average degree $\bar d$}, ylabel={exponent $c$ in $r^{cn}$},
  xlabel style={yshift=2pt}, ylabel style={yshift=-3pt},
  grid=major, major grid style={black!15, line width=0.3pt, dash pattern=on 1pt off 1.5pt},
]
\addplot[ibmmagenta70, line width=0.9pt, dash pattern=on 3pt off 1.5pt, line join=round] coordinates {
  (3,0.17934) (4,0.33967) (5,0.43967) (6,0.51639) (7,0.57452) (8,0.62044) (9,0.65751) (10,0.68805)
  (11,0.71363) (12,0.73537) (13,0.75405) (14,0.77028) (15,0.78452) (16,0.79709) (17,0.80829)
  (18,0.81832) (19,0.82735) (20,0.83553)};
\addplot[ibmblue60, line width=0.9pt, line join=round] coordinates {
  (3,0.08967) (4,0.16984) (5,0.21984) (6,0.25820) (7,0.28726) (8,0.31022) (9,0.32875) (10,0.34403)
  (11,0.35682) (12,0.36768) (13,0.37703) (14,0.38514) (15,0.39226) (16,0.39855) (17,0.40414)
  (18,0.40916) (19,0.41368) (20,0.41777)};
\addplot[only marks, mark=o, mark size=1.8pt, mark options={ibmmagenta70, line width=0.8pt, fill=white}]
  coordinates {(6,0.4375) (10,0.6397)};
\node[fill=white, anchor=south west, align=left, inner sep=1pt] at (axis cs:3.25,0.68) {classical,\\poly space};
\node[fill=white, anchor=north west, align=left, inner sep=1pt] at (axis cs:10.5,0.655) {classical,\\exp.\ space};
\node[anchor=north east, inner sep=1pt] at (axis cs:20,0.37) {this work};
\end{axis}
\end{tikzpicture}\end{minipage}
\caption{Results at a glance.
The first row is Corollary~\ref{cor:td} for Max $k$-CSP, against \textsc{and}/\textsc{or} search over the elimination forest~\cite{dechter2007} and dynamic programming over a tree decomposition of width $\mathrm{tw}$ (Section~\ref{sec:tdres}).
The other rows use Gaspers' bisections, against the best classical polynomial-space bounds we know that are polynomial in $b$.
Their exponents, rounded up, carry an $o(1)$ term.
Exponential-space entries use Gaspers' path decompositions~\cite[Thm.~11.3]{gaspers2026}, or his $a_6=7/16$~\cite[Thm.~1.3]{gaspers2026} for Max 3-CSP with at most $3$ occurrences per variable.
\textsuperscript{\dag}Derived here from Edwards' recursion with Gaspers' bisections.
\textsuperscript{\ddag}Enumeration of the same separator tree; unweighted Max 3-SAT is solved faster (Section~\ref{sec:ext}).
Right: classical and quantum polynomial-space exponents $g_\beta(\bar d)$ and $g_\beta(\bar d)/2$ against the average degree $\bar d$ (connected graphs, or $\bar d\ge5$), with Gaspers' exponential-space bounds at $\bar d=6$ and $10$.}
\label{tab:results}
\end{table*}

\subsection{Cubic graphs}\label{sec:cubic}

By Lemma~\ref{lem:edwards} with $\alpha=c_3$, Edwards' separator trees with Gaspers' bisections have depth $(\beta+o(1))n$ and height $O(\log n)$.
Theorem~\ref{thm:main} then gives Corollary~\ref{cor:worst} below, $1.0642^n$ for Max-Cut, which Table~\ref{tab:bounds} places among the known algorithms.
Among classical algorithms whose time is polynomial in the bit length of the weights, it is the square root of the best known polynomial-space bound and below Gaspers' exponential-space $1.102^n$.
It is below Senge's concurrent $1.072^n$ only through Gaspers' bisections, since with the $n/6$ bisections behind Senge's bound our method also gives $1.072^n$.

\begin{corollary}\label{cor:worst}
With Gaspers' bisections (Proposition~\ref{prop:lv}) and in polynomial space, Max 2-CSP is solved in quantum time $r^{(0.08968+o(1))n}\poly(b)$ on graphs of maximum degree three.
This is the square root of the classical polynomial-space bound of Gaspers~\cite{gaspers2026}.
Without Gaspers' theorem, Monien and Preis' bisections give $r^{(0.1+o(1))n}\poly(b)$.
\end{corollary}
On a graph of maximum degree three, the reductions leave $\rho(G)$, whose components are cubic, and Lemma~\ref{lem:edwards} builds a separator tree for each of them.
The tree builder needs neither $\alpha$ nor the $N$ of Proposition~\ref{prop:lv}, nor the radius $R$ of its proof.
On each piece $P$ it runs $n$ rounds for every radius $2\le R\le\frac1{20}\log_2|P|$, builds the bisection of Appendix~\ref{app:lv} from every injective labelling, and keeps the balanced bisection with the fewest crossing edges among these and Monien and Preis', in polynomial time.
For every fixed $\alpha>c_3$, on large enough pieces the rounds at the radius of the proof give at most $\alpha|P|$ crossing edges except with probability $2^{-n}$, so the bisections have $(c_3+o(1))|P|$ crossing edges.

\begin{table*}[t]
\centering\small
\renewcommand{\arraystretch}{1.12}
\setlength{\tabcolsep}{5pt}
\begin{tabular}{@{}llrrc@{}}
\toprule
Algorithm & Ingredient & $c$ & $2^{c}$ & Space\\
\midrule
\grouprow{5}{Classical}
Scott--Sorkin~\cite{scott2007} & local branching & $0.2500$ & $1.190$ & poly\\
Gaspers--Sorkin~\cite{gaspers2017}; Edwards~\cite{edwards2016} & separators; bisections $n/6$ & $0.2000$ & $1.149$ & poly\\
Gaspers~\cite{gaspers2026} & separators $c_3n$ & $0.1794$ & $1.133$ & poly\\
Fomin--H\o ie~\cite{fomin2006} & pathwidth $n/6$ & $0.1667$ & $1.123$ & exp.\\
Gaspers~\cite{gaspers2026} & pathwidth $c_3n$ & $0.1399$ & $1.102$ & exp.\\
\addlinespace[4pt]
\grouprow{5}{Quantum}
Maximum finding~\cite{grover1996,durr1996} & Scott--Sorkin branch set & $0.1250$ & $1.091$ & poly\\
Senge~\cite{senge2026} & halving theorem & $0.1000$ & $1.072$ & poly\\
This work & bisections $n/6$ & $0.1000$ & $1.072$ & poly\\
\bfseries\boldmath This work & \bfseries\boldmath bisections $c_3n$ & \bfseries\boldmath $0.0897$ & \bfseries\boldmath $1.0642$ & \bfseries poly\\
\bottomrule
\end{tabular}
\caption{Exact algorithms for Max 2-CSP on graphs of maximum degree three, polynomial in the bit length of the scores, with time $2^{cn}$ for $r=2$ and exponents and bases rounded up.
Subexponential algorithms based on 3-SAT preprints are not listed (Section~\ref{sec:scope}).
Quantum entries have bounded error, and Senge's concurrent bound is not refereed.
Scott and Sorkin's branch set, searched by the maximum-finding baseline, has at most $n/4+o(n)$ vertices, and $c_3$ is Gaspers' constant for bisections and pathwidth.}
\label{tab:bounds}
\end{table*}

\subsection{General graphs}\label{sec:general}

For general graphs we follow Edwards~\cite{edwards2016} and replace his cubic constant $1/5$ by Gaspers'.
Gaspers lifts his cubic bound to all instances with a theorem of Scott and Sorkin instead~\cite[App.~C.4]{gaspers2026}.
Edwards' bound uses the function $g_\alpha$ of Edwards and McDermid~\cite{edwards2015}, defined by
\begin{gather*}
g_\alpha(2)=0,\qquad g_\alpha(3)=\alpha,\\
j\,g_\alpha(j)=(j-2)\,g_\alpha(j-1)+g_\alpha(j-2)+1\quad(j\ge4),
\end{gather*}
and extended to real arguments $\ge2$ by linear interpolation, with $\alpha=1/5$, the cubic constant.
Write $g'_\alpha(j)=g_\alpha(j)-g_\alpha(j-1)$.
For a graph $H$ of minimum degree at least three with components $H_i$, let $f_\alpha(H)=\sum_vg_\alpha(d_H(v))$ and $f^-_\alpha(H)=f_\alpha(H)-\sum_ig'_\alpha(\delta(H_i))$, where $\delta$ is the minimum degree.
A connected graph of minimum degree at least three is \emph{basic} if it is cubic or becomes empty after deleting one vertex and reducing, and a graph is basic if all its components are.

Edwards' proof uses $\alpha$ in two places.
First, cubic components need $\drd(C)\le\alpha|C|+o(n)$.
Second, the reduction theorem of Edwards and McDermid~\cite[Thm.~3.2]{edwards2015}, quoted as~\cite[Thm.~2.1]{edwards2016}, states: for every graph $G$ of minimum degree at least three there is a set $X_G$ such that $\rho(G-X_G)$ is non-empty and basic and $|X_G|+f^-_\alpha(\rho(G-X_G))\le f^-_\alpha(G)$, for every $\alpha\in[1/6,3/10]$.
Its proof deletes the vertices of $X_G$ one at a time, chosen by degrees, in polynomial time (Algorithm~X after~\cite[Thm.~3.2]{edwards2015}).

\paragraph{Gaspers' constant.}
With Gaspers' bisections the first condition holds for $\alpha=\beta$, which lies in the range $[1/6,3/10]$.
The properties of $g_\alpha$ used below hold on the same range~\cite[Lemmas~8.3--8.5]{edwards2015}: $g_\alpha$ is non-decreasing, $g'_\alpha$ is non-increasing, and $g_\alpha(j)/j$ decreases strictly for $j\ge5$.
The separator tree's depth is $|X_G|$ plus the largest depth of a basic component $C$ of $\rho(G-X_G)$, which is at most $f^-_\beta(C)+1+o(n)$.
So
\[
\drd(G)\le f_\beta(G)+o(n)=\sum_vg_\beta(d(v))+o(n).
\]

\paragraph{The bound per edge.}
In this range of $\alpha$, $g_\alpha(j)/j$ decreases for $j\ge5$.
So $2g_\beta(j)/j$ is largest at $j=5$, and its values at $j=5$ and $j=4$ give $\drd(G)\le(0.175869+o(1))m$ in general and $(0.169836+o(1))m$ for maximum degree four.
These are exactly Gaspers' polynomial-space exponents~\cite[Thm.~C.3]{gaspers2026}, as formulas in $\beta$ and not only numerically, with his constant $\alpha_{\mathrm G}=2\beta/3$.

\paragraph{The separator tree.}
It has one root node branching on $X_G$, above basic children.
Each child is cubic or reduces to the empty graph after one deletion.
So the height is $O(\log n)$ and Theorem~\ref{thm:main} applies.

\begin{corollary}\label{cor:general}
With Gaspers' bisections (Proposition~\ref{prop:lv}) and in polynomial space, Max 2-CSP is solved in quantum time $r^{(0.08492+o(1))m}\poly(b)$ on graphs of maximum degree four, and $r^{(0.08794+o(1))m}\poly(b)$ on graphs with $m$ edges, both without isolated vertices.
Each is the square root of the corresponding classical polynomial-space bound of Gaspers~\cite{gaspers2026}.
Without Gaspers' theorem, Edwards' $\alpha=1/5$ gives $r^{(0.0875+o(1))m}\poly(b)$ and $r^{(0.09+o(1))m}\poly(b)$.
\end{corollary}

\paragraph{Average degree.}
Edwards' Theorem~3.8~\cite{edwards2016} gives $\drd(G)\le(g_{1/5}(\bar d)+o(1))n$ for connected graphs of average degree $\bar d\ge2$ and for all graphs with $\bar d\ge5$, and with Gaspers' bisections the same holds with $g_\beta$.
Since $g_\beta(\bar d)=1-(4-3\beta)/(\bar d+1)+O(\bar d^{-3})$~\cite[Lemma~8.2]{edwards2015}, the quantum time is
\[
r^{\frac12\left(1-\frac{3.4619}{\bar d+1}+O(\bar d^{-3})+o(1)\right)n}\poly(b),
\]
with $4-3\beta=3.46197\ldots$ rounded down.
The exact values $g_\beta(\bar d)/2$, rounded up, give $r^{0.2199n}$, $r^{0.3441n}$ and $r^{0.4178n}$ at $\bar d=5,10,20$.
The classical exponent $g_\beta(\bar d)$ is itself a polynomial-space bound, slightly below $g_{1/5}(\bar d)$ and below the per-edge bound $0.17587m$ for every $\bar d\neq5$.
Edwards' Theorem~3.8 rests on a property G4 of $g_\alpha$, which Appendix~\ref{app:g4} proves for $\alpha\in[1/6,3/10]$, $\beta$ included, also in Lean.
The square-root comparison holds for moderate $\bar d$ only, since for very large $\bar d$ Golovnev and Kutzkov's polynomial-space bound $(1-\Omega(\ln\bar d/\bar d))n$ for Boolean domains~\cite{golovnev2014} is smaller than $g_\beta(\bar d)n$.
For polynomially bounded integer scores, Williams' exponential-space $r^{\omega n/3}$~\cite{williams2005,koivisto2006} beats $r^{g_\beta(\bar d)n}$ for $\bar d>15.5$ and Gaspers' bounds for $\bar d>18.1$, with $\omega<2.371339$~\cite{alman2025}.
At $\bar d=20$, for instance, it gives $r^{0.7905n}$ against Gaspers' $r^{0.8096n}$.
With the constructive $\omega\le9/4$ claimed in~\cite{pass2026}, which Gaspers uses, the thresholds are $12.8$ and $15$.

\subsection{Random cubic graphs}\label{sec:randomres}

Our cubic bound relies on Gaspers' bisection theorem.
For random cubic graphs we give a second route, through the method of Lichev and Mitsche~\cite{lichev2023}, re-proved here in a hereditary, finite-radius form.
Lichev and Mitsche bound the bisection width of the random graph itself, whereas Edwards' recursion needs bisections of every piece.
Appendix~\ref{sec:random} shows that the pieces remain locally tree-like, in the sense that all but a small fraction of their radius-$R$ balls are trees (Lemma~\ref{lem:hered}), and that a finite-radius version of their construction bisects every locally tree-like cubic graph (Lemma~\ref{lem:transfer}).
So this route does not depend on Gaspers' theorem.

\begin{theorem}\label{thm:random}
Let $G$ be a uniformly random cubic graph on $n$ vertices.
Asymptotically almost surely, $G$ has a separator tree of depth $(\beta+o(1))n$ and height $O(\log n)$, where $\beta=2c_3/(1+4c_3)=0.1793409\ldots$, and a randomised algorithm that sees $G$ only, and not the scores, finds such a separator tree in polynomial time with probability $1-o(1)$ over its coins.
Hence, a.a.s., Max 2-CSP on $G$ is solved in polynomial space and quantum time $r^{(0.08968+o(1))n}\poly(b)$, without Gaspers' theorem.
\end{theorem}

\subsection{Size constraints and Max \texorpdfstring{$k$}{k}-CSP}\label{sec:ext}

The proof of Theorem~\ref{thm:main} uses only that separator trees are static and that components combine by addition, and both extensions below keep these two properties.

\begin{corollary}\label{cor:card}
Max 2-CSP with one cardinality constraint $|\{v:x_v=1\}|=\kappa$, which includes Max and Min Bisection and densest $\kappa$-subgraph, is solved with bounded error and in polynomial space in quantum time $r^{d/2}\,n^{O(h)}\poly(n,b,r)$ for any separator tree of depth $d$ and height $h$, which is $r^{d/2}\,n^{O(\log n)}\poly(b,r)$ for height $O(\log n)$.
Hence, with Gaspers' bisections (Proposition~\ref{prop:lv}), it is solved in time $r^{(0.08968+o(1))n}\poly(b)$ on graphs of maximum degree three and $r^{(0.08794+o(1))m}\poly(b)$ on graphs without isolated vertices.
\end{corollary}
The proof is in Appendix~\ref{app:card}.
Classically, Max Bisection with polynomially bounded weights inherits $r^{19m/100}$~\cite{scott2009} and $r^{0.17587m}$ in polynomial space, by~\cite[Thm.~C.3]{gaspers2026} for polynomially bounded polynomial CSPs, and $r^{7m/48}$ in exponential space~\cite[Thm.~11.3]{gaspers2026}.
For weights of any bit length, the classical recursion of Appendix~\ref{app:card} over the same separator trees takes time $r^d\poly(n,b,r)$, hence $r^{0.17587m}$ too, and Corollary~\ref{cor:card} is again its square root.
For weights of $o(n)$ bits the algorithm of~\cite{claude2026eth} would be faster asymptotically (Appendix~\ref{app:sat}).
The overhead $n^{O(\log n)}$ of Corollary~\ref{cor:card} is quasi-polynomial, as is that of Senge's bound with one cardinality constraint~\cite{senge2026}.

\begin{corollary}\label{cor:kcsp}
Let $G$ be the primal graph of a Max $k$-CSP instance, with $k$ fixed.
Given a separator tree of $G$ of depth $d$ and height $h$, the instance is solved with bounded error, in polynomial space and quantum time $r^{d/2}(4c_{\mathrm{node}})^h\poly(n,b,r)$, and, for every height, in polynomial space and quantum time $r^{d/2}\poly(n,b,r)$, as in Theorem~\ref{thm:main}(b).
With Gaspers' bisections (Proposition~\ref{prop:lv}), Edwards' separator trees give $r^{\sum_vg_\beta(d_G(v))/2+o(n)}\poly(b)$, with $g_\beta(0)=g_\beta(1)=0$.
\end{corollary}
The proof is in Appendix~\ref{app:kcsp}.
For Max 3-CSP with each variable in at most three constraints, the primal graph has maximum degree six, so the bound is $r^{(g_\beta(6)/2+o(1))n}=r^{(0.2582+o(1))n}$ for every such instance.
Separator trees measured with METIS separators give quantum time $r^{0.184n}$, and classically $r^{0.367n}$, on random instances with every variable in three constraints at $n=3{,}000$, against a min-fill upper bound of about $0.42n$ on the primal treewidth.
The classical bounds we found are weaker than for $k=2$ and not based on separator trees.
In polynomial space, \cite{chen2015} gives $2^{n(1-\mu)}$ for $cn$ constraints, with unspecified $\mu=\Omega(1/(ck^2))$, and Xiao's $1.2886^m$ for Max-SAT counts unweighted clauses~\cite{xiao2022}, of which a weighted 3-ary constraint needs up to eight, so it is not comparable.
So for weighted Max 3-CSP with at most three occurrences the quantum bound is the square root of the best polynomial-space bound we know that is polynomial in $b$, the classical enumeration of the same separator tree, $r^{0.5164n}$, while dynamic programming over a path decomposition takes $r^{7n/16}$ in exponential space~\cite[Thm.~1.3]{gaspers2026}.
Unweighted Max 3-SAT with three occurrences is an exception, since Brilliantov, Alferov and Bliznets solve this case of $(n,3)$-MAXSAT by branching in time $1.1749^n=2^{0.2326n}$ up to polynomial factors~\cite{brilliantov2023}, below the quantum $2^{0.2582n}$.

\subsection{A lower bound for black-box evaluation of separator trees}\label{sec:lower}

In the \emph{black-box separator-tree model} the leaves of the evaluation tree of a separator tree, pairs (leaf of the separator tree, assignment of every branched variable on its path), carry oracle values $v$, the internal constants are zero, and the task is to compute $F_{\mathrm{root}}$ by the recursion of Lemma~\ref{lem:eval}.
The evaluation tree of a separator tree of depth $d$ has at least $r^d$ leaves.

\begin{theorem}\label{thm:lower}
In the black-box separator-tree model, computing the optimum over a separator tree of depth $d\ge1$ needs $\Omega(r^{d/2})$ quantum queries.
\end{theorem}
Appendix~\ref{app:lower} reduces it to the lower bound of Barnum and Saks for read-once formulas.
So in this model the exponent of Theorem~\ref{thm:main}(b) is optimal, for separator trees of every height.
The model excludes reuse, and polynomial space alone does not confine an algorithm to it.
In an actual separator tree a child's sub-problem depends only on the assignment of its boundary, so many leaves are identical instances, which exponential-space dynamic programming and the QRAM hybrid of Section~\ref{sec:scope} exploit.
In a model with this locality the input has polynomial size, so no exponential query lower bound can hold.
Since $\drd\ge\mathrm{bw}-O(\log n)$ for connected cubic graphs~\cite[Lemma~4.3 and Cor.~4.13]{edwards2016} and random cubic graphs have bisection width at least $0.103295n$~\cite{lichev2023}, no algorithm in the black-box model beats $r^{(0.0516-o(1))n}$ on them.
Within the model, a worst-case quantum $r^{n/12}$ is equivalent to a classical polynomial-space $r^{n/6}$, which Edwards' recursion would reach only with bisections of width at most $n/8$ on every piece, below $c_3n$.
Gaspers conjectures a pathwidth constant of about $0.13225$ for cubic graphs~\cite{gaspers2026}, which for bisections would give quantum $r^{n/11.56}$.
\section{Discussion and conclusion}\label{sec:scope}

In this work, we showed that \textsc{and}/\textsc{or} search whose branching depends only on the graph has a quantum square root in polynomial space, up to a polynomial factor, for recursions of every depth and height and for scores of every bit length.
Given a pseudo-tree of depth $t$ and fixed $k$, it solves weighted Max $k$-CSP and MPE inference in time $r^{t/2}\poly(n,b,r)$ (Corollary~\ref{cor:td}), where a constant factor per level would cost an exponential factor.
On Edwards' separator trees with Gaspers' bisections it solves Max-Cut on cubic graphs in time $1.0642^n\poly(b)$, below the best known classical polynomial-space bound that is polynomial in $b$.
Nested maximum finding reaches this exponent too, with quasi-polynomial overhead (Section~\ref{sec:related}), so there our contribution is a proof that the overhead is polynomial, uniformly in $b$.
No algorithm that treats every sub-problem on every branch as an independent black box does better on the same separator trees (Theorem~\ref{thm:lower}).

\paragraph{Other problems and quantum memory.}
The proof uses only that separator trees are static, that components are independent and combine by addition, and that nodes maximise, so it applies to every separator tree of the primal graph.
It gives a new best known quantum bound wherever separator trees give the best classical method among polynomial-space algorithms polynomial in the bit length, for instance $1.0642^n$ for weighted independent set on graphs of maximum degree three.
A hybrid that answers small pieces from classical tables through QRAM~\cite{ambainis2019} is not covered by Theorem~\ref{thm:lower}, but on random cubic graphs it improves the exponent by only about $5\%$ with exponentially large passive QRAM, and not at all with gate-based QRAM (Appendix~\ref{app:other}).

\paragraph{Limitations.}
Our results are asymptotic.
The overhead is polynomial but of large degree, about $18.6$ for the factor $(4c_{\mathrm{node}})^h$ on Edwards' separator trees, and Gaspers' bisections are effective only on astronomically large pieces (Section~\ref{sec:overhead}).
Evaluations in an explicit gate model on random cubic graphs with up to $2{,}000$ vertices put the crossover with classical branching and memoised search at $n\approx660$ to $1{,}370$, depending on the assumptions, and with the proven constants of Lemma~\ref{lem:seeded} at $n\approx1{,}850$ to $1{,}940$, with no crossover up to $2{,}000$ against memoised search on $10^4$ cores.
At every crossover all methods need more than $10^{15}$ years (Appendix~\ref{app:cost}).
As for quadratic speedups in general~\cite{babbush2021}, constant factors cannot bring the crossover to practical sizes.
If a quantum query takes time $\tau_q$ and a classical leaf $\tau_c$, the quantum algorithm wins only once the classical time exceeds about $\tau_q^2/\tau_c$, here about $3{,}000$ years.
The lower bound of Theorem~\ref{thm:lower} does not cover algorithms that reuse identical sub-problems.

\paragraph{Dependencies.}
The exponents for sparse graphs rely on Gaspers' preprint~\cite{gaspers2026}, but only on his Lean proof of the pathwidth bound, from which our bisections follow in Lean.
Theorem~\ref{thm:main} and Corollary~\ref{cor:td} do not rely on it, and without it the Monien--Preis bisections give $1.0718^n$ on cubic graphs and $r^{(0.09+o(1))m}$ in general (Corollaries~\ref{cor:worst} and~\ref{cor:general}).
Appendix~\ref{sec:random} gives a second route for random cubic graphs, through new lemmas.

\paragraph{Subexponential algorithms for 3-SAT.}
Two October 2026 preprints with Lean~4 formalisations, by OpenAI~\cite{openai2026eth} and by Anthropic~\cite{claude2026eth}, claim subexponential-time algorithms for counting the satisfying assignments of 3-CNF formulas, which would refute the exponential time hypothesis.
The algorithm of~\cite{claude2026eth} would then be faster than ours, asymptotically, for unweighted Max-Cut and for integer scores of $o(n)$ bits on graphs with $m=O(n)$ edges, and with a December 2026 preprint~\cite{jabal2026} for any bit length, by an algorithm not known to run in polynomial space (Appendix~\ref{app:sat}).
All our claims of a best known classical bound are therefore among polynomial-space algorithms whose time is polynomial in the bit length $b$, as ours is.

\paragraph{Open problems.}
A bisection bound below $c_3n$ for cubic graphs would improve both the classical and the quantum exponent.
A much smaller degree of the overhead seems to need maximum finding with a constant close to that of the adversary bound and a time-efficient way to compose it.
For one cardinality constraint we do not know whether the overhead can be made polynomial, and recursions whose choice of variables depends on the values fixed by branching are not covered (Appendix~\ref{app:open}).

\section{Formal verification}\label{sec:code}
We checked the results listed in Tables~\ref{tab:lean}--\ref{tab:lean3} of Appendix~\ref{app:lean} in Lean~4 v4.36.0 with Mathlib revision \texttt{fc4f59e}, with no axioms beyond the standard ones.
The development is not public but is available from the authors upon request, subject to internal approval.
Lean checks the constructions, their outputs, their complexity $W$ and their space at the level of transducers, and for most results their time under Belovs, Jeffery and Yolcu's rules, with the nodes' gate counts as parameters.
It does not check the circuit level below transducers or the running times of the tree builders other than that of Proposition~\ref{prop:td}, several cited theorems enter as hypotheses, and several results are checked for a variant of the construction (Appendix~\ref{app:leandetail}).

\section{Code and data availability}\label{sec:data}
The code that builds the separator trees and runs the numerical checks of Lemmas~\ref{lem:detect}, \ref{lem:seeded}, \ref{lem:hered} and~\ref{lem:transfer} and the cost estimates, its output, and the Lean development of Section~\ref{sec:code} are available from the authors upon request, subject to internal approval.

\begin{acknowledgments}
\emph{Use of AI tools.}
This work was carried out with substantial assistance from an AI system (Claude, Anthropic), used for literature search, drafting proofs and text, writing the numerical code, and the Lean formalisation.
The authors directed the work, checked the arguments, and take full responsibility for the content.
\end{acknowledgments}

\bibliography{refs}
\appendix
\section{Notation}\label{app:notation}
Table~\ref{tab:notation} lists the main symbols and where they are defined.

\begin{table*}[t]
\centering
\small
\renewcommand{\arraystretch}{1.1}
\begin{tabular}{@{}lll@{}}
\toprule
Symbol & Meaning & Defined in\\
\midrule
$n$, $m$ & number of variables (vertices) and of constraints (edges) & Section~\ref{sec:plans}\\
$r$, $b$ & domain size; bit length of the scores & Section~\ref{sec:plans}\\
$\rho(G)$ & $G$ reduced to minimum degree three & Section~\ref{sec:plans}\\
$P_t$, $B_t$ & piece at tree node $t$; vertices branched on at $t$ & Definition~\ref{def:plan}\\
$d$, $h$ & depth and height of a separator tree & Definition~\ref{def:plan}\\
$t$, $\mathrm{td}(G)$ & depth of an elimination forest; tree-depth & Definition~\ref{def:forest}\\
$\drd(G)$ & deletion-reduction depth, the least depth of a separator tree & Definition~\ref{def:plan}\\
$F_P$, $c_P(x)$, $B_P$ & optimum of piece $P$; constant of branch $x$; vertices branched on & Lemma~\ref{lem:eval}\\
$c_3$, $\beta$ & Gaspers' bisection constant; $\beta=\beta(c_3)$, $\beta(\alpha)=2\alpha/(1+4\alpha)$ & Section~\ref{sec:plans}; Lemma~\ref{lem:edwards}\\
$\mathrm{bw}(G)$ & bisection width, the least number of crossing edges of a bisection & Section~\ref{sec:plans}\\
$W$, $T$, $T_C$ & transduction complexity; time; time of the controlled version & Section~\ref{sec:transducers}\\
$N$ & number of values of a maximum, $N=r^{|B_P|}$ at node $P$ & Section~\ref{sec:why}\\
$C_0$ & constant of seeded maximum finding with canonical stages, $W\le C_0\sqrt N$ & Lemma~\ref{lem:seeded}\\
$c_{\mathrm{node}}$ & the same before canonical forms, $<1{,}028$, used in Theorem~\ref{thm:main}(a) & Appendix~\ref{app:seeded}\\
$V_P$, $O_P$ & transducer of node $P$; its node oracle & Section~\ref{sec:proof}\\
$\Lambda$, $\Gamma$ & merge threshold for chain nodes, $\Lambda=2^{32}$; factor per chain, $\Gamma<2^{20}$ & Section~\ref{sec:anyheight}\\
$g_\alpha$, $\bar d$ & Edwards and McDermid's degree function; average degree & Section~\ref{sec:general}\\
\bottomrule
\end{tabular}
\caption{Notation.}
\label{tab:notation}
\end{table*}

\section{Proofs}\label{app:proofs}
This appendix proves Lemmas~\ref{lem:eval}--\ref{lem:seeded}, Theorems~\ref{thm:main} and~\ref{thm:lower}, Corollaries~\ref{cor:card} and~\ref{cor:kcsp}, Propositions~\ref{prop:td} and~\ref{prop:lv}, and property G4.
Appendix~\ref{sec:random} proves the results on random cubic graphs.

\subsection{Proof of Lemma~\ref{lem:eval}}\label{app:eval}
Fixing $x_v$ removes $v$ and changes only scores, so branching and reductions act on the graph independently of values.
Reductions preserve the maximum; after the split no score term spans two components, so their maxima add.
For a forest, $\OPT$ is the constant of the reductions plus the sum of the optima of its trees, and if $\rho(G)$ is empty the reductions alone give it.
Appendices~\ref{app:main} and~\ref{app:anyheight} treat one tree, since a root with $B=\emptyset$, one branch and the trees as its children joins a forest into one tree of the same depth, with one more node and one more level.
This root is the only exception to Definition~\ref{def:plan}, so the joined tree has at most $n+1$ nodes, and its extra level costs at most a constant factor $4c_{\mathrm{node}}$ in Theorem~\ref{thm:main}(a).

\subsection{Proof of Lemma~\ref{lem:edwards}}\label{app:edwards}
Edwards states his Lemma~3.3 for a minimum bisection, but the proof uses only that the starting bisection is balanced.
We give the argument in the form used here.
Start from the bisection $(A,B)$ of $P$ and $D=\emptyset$, and repeat while some edge crosses:
\begin{enumerate}
\item[(i)] if some vertex has at least two crossing edges, move it to the other side;
\item[(ii)] otherwise take a crossing edge $uw$ with $u$ on a side at least as large as the other, add $u$ to $D$, delete it, and reduce.
\end{enumerate}
Let $\widetilde{\max}(a,b)=(a+b)/2+\max(|a-b|/2,1)$, so that $\max(a,b)\le\widetilde{\max}(a,b)\le\max(a,b)+1$, and let
\[
\Phi=\lambda|D|+\widetilde{\max}(|A|,|B|)+(\lambda-2)\cdot\mathrm{cut},
\]
where $|A|,|B|$ count the remaining vertices on each side.
Removing a vertex from either side never increases $\widetilde{\max}$, and moving one changes it by at most $1$.

\emph{Step (i).}
In a cubic graph the moved vertex has at least two crossing edges and at most one other edge, so the cut drops by at least $1$.
Hence $\Delta\Phi\le1-(\lambda-2)\le0$ for $\lambda\ge3$.

\emph{Step (ii).}
Every vertex has at most one crossing edge, so $u$'s two other neighbours $a,b$ lie on $u$'s side and $w$'s two other edges are not crossing.
Deleting $u$ removes the crossing edge $uw$.
Then $a$, $b$ and $w$ have degree two and are reduced.
Suppressing a vertex replaces its two edges by one, which crosses only if one of them crossed, so reductions never increase the cut.
Further reductions only remove vertices and edges.
So $|D|$ grows by $1$, the cut drops by at least $1$, and $u$'s side loses at least three vertices and the other side at least one.
With $x=|A|-|B|\ge0$ for $u$'s side $A$, the first four removals change $\widetilde{\max}$ by $-2+\max(|x-2|/2,1)-\max(x/2,1)\le-2$, and later removals do not increase it.
Hence $\Delta\Phi\le\lambda-(\lambda-2)-2=0$.

The process does not depend on $\lambda$, so one sequence serves every $\lambda\ge3$.
It ends with no crossing edge, so every component lies on one side and $c_{\max}\le\widetilde{\max}$.
A balanced start has $\widetilde{\max}=|P|/2+1$.
So $\lambda|D|+c_{\max}\le\Phi_{\mathrm{end}}\le\Phi_{\mathrm{start}}=|P|/2+(\lambda-2)C+1$.
With $\lambda=3$ this gives $c_{\max}\le(1/2+\alpha)|P|+1$ when $C\le\alpha|P|$ (Edwards notes $c\le11|P|/12$), which bounds the height.
Every step is polynomial-time and the bisections are constructive.

Edwards' remark after his Lemma~3.4 is the second statement.
Take $\lambda=1/\beta(\alpha)$.
Then $|P|/2+(\lambda-2)\alpha|P|=\lambda\beta(\alpha)|P|$, so a bisection with $C\le(\alpha+\varepsilon(|P|))|P|$ gives $|D|+\beta(\alpha)c_{\max}\le\beta(\alpha)|P|+\beta(\alpha)+\varepsilon(|P|)|P|$, where $\varepsilon(x)\to0$ and we may take $\varepsilon$ non-increasing.
By induction on $|P|$, the depth is at most $\beta(\alpha)n$ plus the largest sum of $\beta(\alpha)+\varepsilon(|P_t|)|P_t|$ along a root-to-leaf path $P_0,P_1,\dots$, plus the size of its leaf.
Pieces below the size from which $1/2+\alpha+\varepsilon(|P|)+1/|P|\le q$ for a fixed $q<1$ are leaves, of constant size.
Above it, $|P_{t+1}|\le q|P_t|$ by the case $\lambda=3$, so a path has $O(\log n)$ nodes and $\sum_t|P_t|\le n/(1-q)$.
The terms with $|P_t|\ge\sqrt n$ then sum to at most $\varepsilon(\sqrt n)\,n/(1-q)$, and the others to $O(\sqrt n\log n)$.
So the additive terms are $o(n)$.

\subsection{Proof of Lemma~\ref{lem:detect}}\label{app:detect}
Apply (T4) to a star with a public root edge and $\ell$ leaves of weight $\ell^{-1/2}$.
The catalysts are $v=\sum_x\ell^{-1/4}|e_x\rangle$ (no mark) and $v=-\sum_{x\in M}\ell^{1/4}|M|^{-1}|e_x\rangle$, so $W=\|v\|^2$ is $\sqrt\ell$ and $\sqrt\ell/|M|$.
They can also be checked directly.
The walk reflects about $\psi=|e_0\rangle+\ell^{-1/4}\sum_x|e_x\rangle$, where $e_0$ is the root edge, then negates $e_0$ and applies the phase $(-1)^{[x\in M]}$ to each $e_x$.
If $M=\emptyset$, then $|e_0\rangle+v=\psi$ is fixed by the reflection and becomes $-|e_0\rangle+v$.
If $M\neq\emptyset$, then $|e_0\rangle+v$ is orthogonal to $\psi$, so the reflection negates it, and the sign change on $e_0$ and the phase on the support of $v\subseteq M$ restore it.
Running the walk controlled on an ancilla in $|+\rangle$, with the catalyst on the controlled branch only, turns the sign into a bit and halves $W$.
The walk queries the marking once, on the leaf edges, which hold the whole catalyst.
Since $\xi$ and $\tau$ live on the root edge, the leaf part of the state at the query is exactly $\pm v$, so the squared norm of what is queried is at most $q\,W$.
By (T6) the canonical form therefore has time $O(\log\ell+b)$ and at most $1+q$ times this $W$, $q\le2$ being the calls to $g$ per marking.

\subsection{Proof of Lemma~\ref{lem:seeded}}\label{app:seeded}

\emph{Seeds.}
Padding elements have value $-\infty$ and are never marked; if $\pi_0(0)$ is padding, $y$ starts at $-\infty$.
A $b$-bit value is one of $2^b$ consecutive integers, stored in offset binary, and $-\infty$ is marked by one more bit, so the fallback's $b$ bit tests determine any value.
Let $\Pi$ be the affine maps $t\mapsto at+c$ of $\mathrm{GF}(2^k)$ with $a\neq0$.
For $x\ne x'$, the pair of their positions under a uniform $\pi\in\Pi$ is uniform over ordered pairs of distinct positions.

\emph{Rounds.}
We analyse Algorithm~\ref{alg:seeded}, with $R=\lceil32\ln((b+4)K^{3/2})\rceil=O(\log N+\log b)$ rounds.
The seed $\pi_0$ is used only for the initial value, so every round's seed is fresh.
In round $j$ write $M=\{x:g(x)>y\}$ for the improving elements; the round stops the algorithm when the whole prefix $[0,K)$ contains no improving element.

\emph{Exactness.}
For a fixed seed every stage's public input is a basis state, so the run is a sequential composition of exact stages (T2).
By (T5) the seeded transducer is exact with $W=\mathbb E_sW_s$.
The seeds are read but not changed, and the per-round thresholds and positions are left in work registers.
For each seed they are a function of $g$ and the seed, and every seed gives the output $\max g$.
So the final state is $|\max g\rangle\otimes|\gamma(g)\rangle$, where $\gamma(g)$ is a fixed state of the seed and work registers, entangled between them, that depends on $g$ alone.
Copying the value and applying the inverse transducer \cite[Prop.~9.1]{bjy2024} clears $\gamma(g)$ and doubles $W$.
Inside a separator tree the parent's oracle $O_P$ does this for every call (Section~\ref{sec:proof}).

\emph{Circuit structure.}
The run is a fixed sequence of $R\cdot O(k)+b$ slots, the same for every seed and every $g$.
Each slot is one uniform circuit, controlled by classical-basis work registers (round, prefix length or binary-search interval, offset, threshold, and a done flag), that performs a detection, a direct read, the fallback bit test, or nothing.
It computes $\pi_j(t)$ by $\mathrm{GF}(2^k)$ arithmetic, so it takes time $\poly(k,b)$, and its query is aligned with those of the other slots.
For a fixed seed the selected branch of each slot is determined, and its $W$ is that of the selected stage.
At the end the final value $y$ is copied from its round register into a fixed output register.
This is what lets (T2) and (T5) apply in the circuit model, without QRAG.

\emph{Cost of a round.}
A detection on an interval of length $\ell$ costs at most $\sqrt\ell/2$.
The doubling tests the prefixes of length $2^i$ for $i\le i^*$, where $i^*$ is the least $i$ with $2^i>t_j$, so that $2^{i^*}<2(t_j+1)$.
The binary search inside $[2^{i^*-1},2^{i^*})$ then tests intervals of lengths $2^{i^*-2},2^{i^*-3},\dots,1$.
Summing the two geometric series gives less than $\frac32(1+\sqrt2)\sqrt{t_j+1}<4\sqrt{t_j+1}$, and the direct read adds $1$.
So round $j$ costs at most $4\sqrt{t_j+1}+1$.
The certifying round tests the prefixes of length $2^i$ for $i\le k$, at cost at most $\sum_{i\le k}2^{i/2}/2\le\frac{2+\sqrt2}{2}\sqrt K\le2\sqrt K$.
These are the bounds \texttt{roundCost\_le} and \texttt{certCost\_le} of the Lean development.

\emph{Position of the first improvement.}
Condition on the history and let $\mu=|M|\ge1$.
Let $X_q$ count elements of $M$ at positions $<q$.
Then $\mathbb EX_q=\mu q/K$, and pairwise independence makes the indicators negatively correlated, so $\mathrm{Var}\,X_q\le\mathbb EX_q$.
By Chebyshev $\Pr[t_j\ge q]\le K/(\mu q)$.
Write $\mathbb E\sqrt{t_j+1}=1+\sum_{q\ge1}(\sqrt{q+1}-\sqrt q)\Pr[t_j\ge q]$ and bound $\Pr[t_j\ge q]$ by $1$ for $q<q_0=\lceil K/\mu\rceil$ and by $K/(\mu q)$ otherwise.
Since $\sqrt{q+1}-\sqrt q\le1/(2\sqrt q)$ and, by convexity, $\sum_{q\ge q_0}q^{-3/2}\le2/\sqrt{q_0-1/2}$, this gives $\mathbb E\sqrt{t_j+1}\le\sqrt{q_0}+(K/\mu)/\sqrt{q_0-1/2}\le(1+\sqrt2)\sqrt{K/\mu}\le3\sqrt{K/\mu}$, because $1\le K/\mu\le q_0<K/\mu+1$.

\emph{Halving.}
Let $H\subseteq M$ be the $\lceil\mu/2\rceil$ elements of largest value.
If the first element of $M$ in $\pi_j$-order lies in $H$, the next marked set has at most $\mu/2$ elements.
For $\mu\le K/4$ take $q=\lfloor K/(2\mu)\rfloor$ and $p=q/K\in[1/(4\mu),1/(2\mu)]$.
By Bonferroni and pairwise independence, the probability that some element of $H$ sits before $q$ and no element of $M\setminus H$ does is at least $|H|p(1-\mu p)$.
Since $|H|p\ge1/8$ and $\mu p\le1/2$, this is at least $1/16$.
For $\mu>K/4$, position $0$ holds an element of $H$ with probability $\ge1/8$.
Seeds are fresh, so each round halves $\mu$ with probability $\ge1/16$ given the past.

\emph{Summing.}
By the cost and position bounds above there is an absolute $c$ such that, given the history, a round that starts with $\mu\ge1$ marked elements costs at most $c\varphi(\mu)$ in expectation, where $\varphi(\mu)=\sqrt{K/\mu}$, and the certifying round costs at most $c'\sqrt K$.
Put $\varphi(0)=\sqrt{2K}$, and let $T(\mu)$ be the largest expected remaining cost, over all $g$ and histories, when $\mu$ elements are marked.

A round always lowers $\mu$, so $\varphi$ never decreases.
With probability $\ge1/16$ it halves $\mu$, which multiplies $\varphi$ by at least $\sqrt2$.
So the next value $\mu'$ has
\[
\mathbb E\,\varphi(\mu')\ge\Big(1+\frac{\sqrt2-1}{16}\Big)\varphi(\mu).
\]
Set $D=16c/(\sqrt2-1)$ and $B=c'+\sqrt2D$.
Induction on $\mu$ gives $T(\mu)\le B\sqrt K-D\varphi(\mu)$.
The case $\mu=0$ is the certifying round.
For $\mu\ge1$,
\[
T(\mu)\le c\varphi(\mu)+B\sqrt K-D\,\mathbb E\,\varphi(\mu')\le B\sqrt K-D\varphi(\mu).
\]

For the bitwise fallback, of cost $F$, the bound becomes $B\sqrt K-D\varphi(\mu)+F\,2^{\ell(\mu)}(31/32)^\nu$, where $\ell(\mu)=\lceil\log_2(\mu+1)\rceil$ and $\nu$ is the number of rounds left, and the induction is one joint induction on $(\nu,\mu)$.
A round never raises $\ell(\mu)$ and lowers it whenever it halves $\mu$.
So $\mathbb E\,2^{\ell(\mu')}\le(31/32)\,2^{\ell(\mu)}$, and the step goes through for the new term as well.
Hence
\[
\mathbb E_sW_s\le B\sqrt K+1+F\,2^{k+1}(31/32)^R,
\]
where the $1$ is the initial read.
The fallback makes $b$ detections on all $K$ positions.
With a final certifying round, as in the Lean development, its cost is $F\le b\sqrt K/2+2\sqrt K=(b+4)\sqrt K/2$.
Since $\ln(32/31)>1/32$, the last term is $\le1$ once $R\ge32\ln(2^{k+1}F)$, and $2^{k+1}F\le(b+4)K^{3/2}$, so the $R$ of Algorithm~\ref{alg:seeded} suffices.
For the constants, a round costs at most $4\sqrt{t_j+1}+1$, and $\mathbb E\sqrt{t_j+1}\le3\varphi(\mu)$ with $\varphi\ge1$, so $c=13$.
The certifying round costs at most $2\sqrt K$; we use $c'=15$, which is valid but loose and is the value checked in Lean ($c'=2$ would give $B\approx712$).
So $B=431+208\sqrt2<726$, counting each test at its cost in Lemma~\ref{lem:detect}.
Since $K<2N$ and $N\ge1$, this gives $\mathbb E_sW_s\le B\sqrt K+2\le(B\sqrt2+2)\sqrt N$.
The canonical forms of (T6) multiply $W$ by at most $3$, so Lemma~\ref{lem:seeded} holds with $C_0=3(B\sqrt2+2)<3(726\sqrt2+2)<3{,}087$.
In a separator tree, Appendix~\ref{app:main} needs no such factor and uses $c_{\mathrm{node}}=B\sqrt2+2<1{,}028$.

\subsection{Proof of Theorem~\ref{thm:main}(a)}\label{app:main}
\paragraph{Step 1: exactness.}
At node $P$ the node oracle $O_P$ of Section~\ref{sec:proof}, for $g_P(x)=c_P(x)+\sum_jF_{Q_j}(S_{Q_j}(x))$, computes the child tables reversibly, applies each child's transducer $V_{Q_j}$, adds $c_P(x)$ and the children's values into a fresh value register, applies the inverses $V_{Q_j}^{-1}$, and uncomputes the tables.
Since $|g_P(x)|\le(m+n+1)2^b$, these values have $b'=b+O(\log n)$ bits, and Lemma~\ref{lem:seeded} is applied with $b'$ in place of $b$, which changes only $R$ and the time.
Then $V_P$ is Lemma~\ref{lem:seeded} with $O_P$ and $O_P^{-1}$ as its clean value oracle, and the comparisons with thresholds happen inside the detection stages, which call the oracle and its inverse ($q\le2$).
Every query of $V_P$ is admissible in the sense of~\cite[Sec.~3.3, eq.~(3.8)]{bjy2024}: the oracle is applied to a target register in state $|0\rangle$, and its inverse to a target holding $g_P(x)$.
So the transduction action of the composed oracle is $g_P$.
By induction from the leaves every $V_P$ is exact: each child transduces $|x\rangle|0\rangle\rightsquigarrow|x\rangle|F(x)\rangle|\gamma_x\rangle$ for every $x$, with a work state $\gamma_x$ that depends on $x$ only, so by linearity on the parent's superposition.
The oracle $O_P$ reads $F(x)$ only to add it into its value register, and inverses are exact with the same complexity \cite[Prop.~9.1]{bjy2024}, so the $V_{Q_j}^{-1}$ in $O_P$ clear $\gamma_x$.
The uncompute needs the exactness of the child, so that its output lies exactly where the inverse acts as intended.
That $\gamma_x$ depends on $x$ only is not used further.
The tables $S_P$ of node $P$ are carried in the query register of its oracle, and $V_P$ is block-diagonal in them \cite[Rem.~9.5]{bjy2024}.
This is why the child complexities enter below through a maximum over the tables.

\paragraph{Step 2: complexity.}
Inline the oracle-free part of $O_P$, the tables and the addition, into the stages of Lemma~\ref{lem:seeded}, so that the node's program calls only its children.
Each test leaf and each read computes the children once forwards, compares or copies, and uncomputes them by one backward call.
By~\cite[Thm.~10.3, Prop.~10.4]{bjy2024} the canonical form of this program adds the squared norm of its queries to its complexity, and (T3) adds the children's complexities on the query states, so
\begin{align*}
W(V_P)&\le a_P\Big(1+2k_P+2\sum_j\overline W_{Q_j}\Big)\\
&\le a_P\Big(1+4\sum_j\overline W_{Q_j}\Big)=:\overline W_P,
\end{align*}
with $a_P=c_{\mathrm{node}}r^{|B_P|/2}$ the bound of Lemma~\ref{lem:seeded} on seeded maximum finding before canonical forms, and $\overline W_Q\ge\max_xW(V_Q)$ the bound obtained in the same way for a child $Q$, by induction from the leaves.
Here $k_P$ is the number of children, each child is queried in each direction on a state of squared norm at most the stage's price, in total at most $a_P$, which gives the term $2k_P$, and $\overline W_Q\ge a_Q>1$.
No canonical form of Lemma~\ref{lem:seeded} with respect to $O_P$ is needed, so the factor $3$ of $C_0$ does not enter.
Unrolling, $\overline W_{\mathrm{root}}$ is a sum over the at most $n+1$ nodes, one term for the path from the root to each, of $4^{\text{length}-1}\prod_ta_t$, so $W(V_{\mathrm{root}})\le\overline W_{\mathrm{root}}\le(n+1)(4c_{\mathrm{node}})^hr^{d/2}$.

\paragraph{Step 3: time in the circuit model.}
Belovs, Jeffery and Yolcu compose general trees in the QRAG model~\cite[Thm.~3.11]{bjy2024}, where quantum random access gates have unit cost.
That model gives each program a transducer of time $O(T_{\mathrm R})$ \cite[Thm.~10.5]{bjy2024} and runs the direct sum of a level's different transducers in time $O(T_{\mathrm R})$ \cite[Prop.~10.6]{bjy2024}.
The circuit model has no such shortcut.
There $\bigoplus_iS_i$ costs up to $\sum_iT_C(S_i)$, so the composed time is the total over all distinct transducers.
That total is exponential if each branch $x$ calls its own sub-transducers.

A separator tree has one transducer per node, and at most $n$ per level since siblings are vertex-disjoint.
The program of node $P$ of Step~2 is one fixed circuit, with the children's transducers left as queries.
Each of its slots computes the tables $S_{Q_j}(x)$, calls each $V_{Q_j}$, compares or copies the sum of the values, calls each $V_{Q_j}^{-1}$, and uncomputes the tables.
Only the tables depend on $x$.
It has $\poly(\log N,b)$ slots of time $\poly(n,b,r)$ each, so its canonical form~\cite[Thm.~10.3, Prop.~10.4]{bjy2024} is a transducer $U_P$ of controlled time $t_P=\poly(n,b,r)$, which queries the transducers of its children and their inverses.
We compose these transducers from the root down, as in the proof of~\cite[Thm.~11.2]{bjy2024}.
Let $A_i$ be the composition of the $U_P$ of the top $i$ levels.
It queries the transducers of level $i+1$ in both directions, so $A_{i+1}$ composes $A_i$ with the direct sum of $U_Q$ and $U_Q^{-1}$ over the nodes $Q$ of level $i+1$, of time $2\sum_Qt_Q$ \cite[Prop.~9.4, Rem.~9.5]{bjy2024}.
By (T3), and since the constant of $T_C=O(T)$ is paid once per block \cite[Sec.~4.4]{bjy2024},
\[
T_C(A_{i+1})\le T_C(A_i)+2\sum_{Q\text{ at level }i+1}t_Q+O(n\log n),
\]
where $O(n\log n)$ selects among the at most $2n$ blocks of a level, so, since a level has at most $n$ nodes,
\[
T(V_{\mathrm{root}})\le2\sum_Pt_P+O(hn\log n)\le2n(h+1)\poly(n,b,r).
\]
By (T3) and~\cite[Prop.~9.1]{bjy2024}, applied in either order, the composition has the same action and the same $W$, so Steps~1 and~2 apply to it.
Formed from the leaves up instead, every node would call the composed transducers of its children in both directions, and the time would double per level.
The tree has at most $n+1$ nodes (Appendix~\ref{app:eval}), so $T(V_{\mathrm{root}})=\poly(n,b,r)$ for every separator tree.
No step uses QRAG.

\paragraph{Conclusion.} By (T1) the total time is
\begin{align*}
W\cdot T&\le(n+1)(4c_{\mathrm{node}})^hr^{d/2}\cdot\poly(n,b,r)\\
&=(4c_{\mathrm{node}})^hr^{d/2}\poly(n,b,r).
\end{align*}
(T1) needs a known upper bound on $W$, which Step 2 provides.
Space holds the tables, values, seeds, one star per node, and the counter of (T1).
Functional composition tensors each query register with the inner transducer's space.
Since every slot uncomputes the children, their registers are blank again after each slot, so one copy of them, tensored with the query index of the node~\cite[Cor.~9.7]{bjy2024}, serves all calls of the node, which keeps the space polynomial.
So the qubits add over the $O(n)$ nodes of the separator tree and stay $\poly(n,b,r)$.

An optimal assignment follows by self-reduction.
Fix the variables one at a time, halving the remaining domain of the current variable by a large unary penalty on the excluded values.
This takes $n\lceil\log_2r\rceil+1$ runs, each amplified to error $O(1/(n\log r))$ by $O(\log(n\log r))$ repetitions, and the penalties add $O(b+\log(n+m))$ bits to the scores.

\subsection{Proof of Theorem~\ref{thm:main}(b)}\label{app:anyheight}
\paragraph{Nested detection.}
Lemma~\ref{lem:detect}(b) is the composition of the star walk of Appendix~\ref{app:detect} with one inner transducer per leaf (T3), in the form~\cite[eq.~(3.17)]{bjy2024}.
The walk applies its oracle only to the leaf edges, and the state it queries is $\pm v$, where $v$ is its catalyst, of squared norm at most $\sqrt\ell$ in both cases.
So the inner transducers add at most $W_c\|v\|^2$, and $W\le\sqrt\ell\,(1+W_c)$.
Negating the output gives a transducer with the leaf-phase convention and the same catalyst.

\paragraph{Heavy children and chains.}
Since the pieces of the children of a node $t$ are disjoint subsets of $P_t$, every child other than one of largest piece, the heavy child, has at most $|P_t|/2$ vertices.
A light edge therefore at least halves the piece, and a root-to-leaf path has at most $\lambda\le\lfloor\log_2n\rfloor$ light edges.
A chain $t_1,t_2,\dots$ is a maximal path of heavy children.
Its head $t_1$ is the root or a light child, and its last node is a leaf.

\paragraph{Merging.}
Merging a node $t$ with its heavy child $u$ gives the node with piece $P_t$, branch set $B_t\cup B_u$, and as children the light children of $t$ and all children of $u$.
By~\cite{kneis2009}, $\rho(P_t-(B_t\cup B_u))$ consists of the light children of $t$ and the components of $\rho(P_u-B_u)$, so the result is a separator tree.
We keep the labels.
The heavy child of $u$ continues the chain, and every other child of the merged node has at most half of its piece, so the light depth does not grow.
On each chain, a node with $N_t=r^{|B_t|}\ge\Lambda$ forms its own group, and the other nodes are merged greedily from the head, a group being closed when its number of branches reaches $\Lambda$, when the next node has $N_t\ge\Lambda$, or before the leaf that ends the chain.
A closed group of nodes with fewer than $\Lambda$ branches each has fewer than $\Lambda^2$ branches.
A group with fewer than $\Lambda$ branches, a small group, is followed by a node with at least $\Lambda$ branches or by the leaf that ends the chain, which is never merged.
In a group $t_i,\dots,t_j$, a light child of $t_\ell$ with $\ell<j$ now also lies below $B_{t_{\ell+1}}\cup\dots\cup B_{t_j}$, and these sets have fewer than $\Lambda^2$ assignments.
So merging multiplies $r^{\mathrm{depth}/2}$ along a path by less than $\Lambda$ per light edge of the path, by less than $\Lambda^{\lambda}$ in all.

\paragraph{A chain.}
Number the groups of a merged chain $g=1,\dots,J$, with $N_g$ branches and local value $a_g$, the sum of the scores of the group's nodes and of the values of its light children, all functions of the branches chosen above.
Every piece below other than the walks is a program that leaves its calls as queries, controlled by a register as in~\cite[eq.~(4.1)]{bjy2024}, so that idle slots query nothing, with each oracle on registers of its own~\cite[Def.~9.2]{bjy2024}.
By~\cite[Thm.~10.3]{bjy2024} such a program is a canonical transducer whose complexity, without its oracles, is the expected number of calls it makes, and (T3) composes the pieces.
Let $A_g$ be the clean oracle for $a_g$.
It runs the clean transducers $V_Q$ of the light children $Q$ of group $g$, defined below, adds, and runs them backwards, so it has $W\le c_g:=4\sum_QW(V_Q)$.
A test at group $g$ asks whether some branch among $\ell$ positions has a completion below it whose total exceeds a threshold $\theta$.
It is a star walk over the $\ell$ branches whose leaf phase at branch $x$ computes $a_g(x)$, runs the nested walk of group $g+1$, on exactly $N_{g+1}$ leaves, with threshold $\theta-a_g(x)$, and uncomputes $a_g(x)$.
At the last group $J$ there is no nested walk, and the leaf phase compares $a_J(x)$ with $\theta$ directly.
The walk queries its leaf phases after its reflection.
Reordered cyclically as in the proof of~\cite[Prop.~9.1]{bjy2024}, it is canonical with a catalyst of the same norm.
By Lemma~\ref{lem:detect}(b), with the $3$ calls of a leaf phase, and induction from the last group, the test has $W\le\frac{\sqrt\ell}2E_g$, where
\[
E_J=4+2c_J,\qquad E_g=4+2c_g+\sqrt{N_{g+1}}\,E_{g+1}.
\]
Let $\mathrm{CM}_g$ be seeded maximum finding over the branches of group $g$, in which a test costs $\frac{\sqrt\ell}2E_g$ as above, and a read of branch $x$ computes $a_g(x)$ with $A_g$, runs $\mathrm{CM}_{g+1}$ on $x$, adds the two values into its target, and runs $\mathrm{CM}_{g+1}$ and $A_g$ backwards, at cost $4+2c_g+2W(\mathrm{CM}_{g+1})$, where $W(\mathrm{CM}_{J+1})=0$ and the read at $g=J$ uses $A_J$ alone.
For a fixed seed every stage's public input is a basis state, so $\mathrm{CM}_g$ is exact as in Appendix~\ref{app:seeded}, with a work state that depends on its input only, and the read is a clean value oracle.
Its complexity $W=\mathbb E_sW_s$ is the expected total price of its calls.
The analysis of Appendix~\ref{app:seeded}, with the read removed from the cost of a round, bounds the expected price of the tests by $B'\sqrt K\,E_g$ with $B'<671$, plus a fallback term of at most $E_g$, with $R$ computed from the bit length of the values $a_g$ summed along the chain.
The number of reads is $1$ plus the number of rounds that start with $\mu\ge1$ improving positions.
Each such round halves $\mu$ with probability at least $1/16$ and never raises it, so the expected number of reads is $\rho_g\le1+16(k+1)$ for $K=2^k$, and also $\rho_g\le N_g+1$, since every read after the first raises the threshold.
A round makes at most $2(k+1)$ tests, so $\mathrm{CM}_g$ makes at most $(\rho_g+2)\,2(k+1)+\rho_g+1\le330\sqrt{N_g}$ calls in expectation, where the fallback contributes at most $1$.
For $N\ge\Lambda$ the ratio $\rho/\sqrt N$ is at most $\varepsilon_0<0.0084$, and for every $N$ it is at most $A_s=13$, so $4A_s\varepsilon_0<1/2$.
With $K\le2N_g$, $\zeta=\sqrt2(B'+1)<950$, $E_g\ge4$ and $\zeta'=\zeta+83+A_s<1{,}046$,
\[
W(\mathrm{CM}_g)\le\zeta'\sqrt{N_g}\,E_g+2\rho_g\,W(\mathrm{CM}_{g+1}),
\]
where $83$ covers the calls and $A_s$ the term $\rho_g(4+2c_g)\le\rho_gE_g$.
Since $\sqrt{N_g}E_g\le E_{g-1}$, induction from the last group gives, with $\Gamma_0=2\zeta'(1+2A_s)$,
\[
W(\mathrm{CM}_1)\le\Gamma_0\sqrt{N_1}\,E_1=\Gamma_0\sum_{g=1}^J\sqrt{N_1\cdots N_g}\,(4+2c_g).
\]
For a group with at least $\Lambda$ branches the step closes because $2\varepsilon_0\le1/2$.
A small group is followed either by such a group, and the two steps together close because $4A_s\varepsilon_0\le1/2$, or by the leaf that ends the chain, whose step costs at most $\zeta'\sqrt{N}E$.

\paragraph{The separator tree.}
The clean transducer $V_t$ of the chain headed by $t$ runs $\mathrm{CM}_1$, copies its value and runs $\mathrm{CM}_1$ backwards, so with $\Gamma=10\Gamma_0<2^{20}$
\begin{align*}
W(V_t)&\le2+2W(\mathrm{CM}_1)\\
&\le\Gamma\sum_g\sqrt{N_1\cdots N_g}\,\Big(1+2\sum_QW(V_Q)\Big).
\end{align*}
For a light child $Q$ of group $g$, a path through $Q$ has depth at least $\sum_{i\le g}|B_i|+\mathrm{depth}(Q)$ in the merged separator tree, so $\sqrt{N_1\cdots N_g}\,r^{\mathrm{depth}(Q)/2}\le r^{\mathrm{depth}(t)/2}$.
Induction on the light depth $\lambda(t)$, with $s(t)$ the number of nodes of the subtree of $t$, gives
\[
W(V_t)\le(2\Gamma)^{\lambda(t)+1}s(t)\,r^{\mathrm{depth}(t)/2},
\]
since the groups of the chain and the light subtrees have at most $s(t)$ nodes together.
With the depth bound for merging, the original separator tree has $W\le(2\Gamma\Lambda)^{\lfloor\log_2n\rfloor+1}s\,r^{d/2}$.
Every node except a joining root branches on a nonempty set (Definition~\ref{def:plan}), so $s\le n+1$.

\paragraph{Time and space.}
Every piece, $\mathrm{CM}_g$, the walks of its tests and their leaf phases, its reads, $A_g$ and the clean transducers $V_t$, has time $\poly(n,b,r)$, since $\log_2N_g\le n\log_2r$ (Lemma~\ref{lem:seeded}, \cite[Thm.~10.3]{bjy2024}).
We compose the pieces from the root down, as in Step~3 of Appendix~\ref{app:main} and in the proof of~\cite[Thm.~3.11]{bjy2024}.
At each depth of the call graph, the oracle is the direct sum of the distinct pieces called at that depth, each with its inverse, and a piece called from several places at the same depth enters once~\cite[Cor.~9.7]{bjy2024}.
A group adds a bounded number of levels to the call graph and a separator tree has $O(n)$ nodes, so the call graph has depth $D=O(n)$.
Every piece therefore enters at most $D$ times, the constants of~\cite[Thm.~10.3]{bjy2024} and of the control~\cite[Sec.~4.4]{bjy2024} are paid once per entry, and $T\le2D\sum_{\text{pieces}}t_{\text{piece}}+O(D\log n)\cdot\#\text{pieces}=\poly(n,b,r)$.
Since every read runs $\mathrm{CM}_{g+1}$ backwards and every oracle has registers of its own, one copy of the registers of a piece per depth at which it enters, tensored with the query index of its callers, serves all its calls, and each direct sum adds the logarithm of its number of blocks, so the space is $\poly(n,b,r)$ qubits.
By (T1) the gate count is $W\cdot T=r^{d/2}\poly(n,b,r)$.

\subsection{Proof of Corollary~\ref{cor:card}}\label{app:card}
Let each tree node return $F_P(t)$, the optimum of its sub-problem with exactly $t$ ones.
This is Scott and Sorkin's polynomial CSP~\cite{scott2009} with a single max-plus coordinate.
The branch maximum is taken at the residual target.

Reductions and the node constant carry the count too.
An eliminated vertex's table and $c_P(x)$ become vectors indexed by the number of ones they absorb.
They are computed classically in polynomial time, and $c_P(x)$ enters the convolution below as one more operand.
So every child sub-problem is again a polynomial CSP, with count-indexed tables, and the transducer of a child $Q$ takes its tables $S_Q(x)$ and a target $t$ as input and writes $F_Q(t)$.

The sum over components becomes a max-plus convolution of these vectors, computed classically inside the node's oracle.
At the branch $x$ and the residual target $t$, the oracle $O_P$ computes the child tables, calls each child's transducer $V_{Q_j}$ at every target $t_j\in\{0,\dots,n\}$ in turn, copies its value into a value register of its own and runs $V_{Q_j}^{-1}$, so that one copy of the child's registers serves all $n+1$ targets.
It then computes
\[
H(t)=\max_{t_0+t_1+\dots+t_{k_P}=t}\Big[c_P(x)(t_0)+\sum_jF_{Q_j}(t_j)\Big]
\]
from these $k_P(n+1)$ values, adds it into its value register, and erases the values by the same calls in reverse order, as in Step~1 of Appendix~\ref{app:main}.
Infeasible targets have value $-\infty$, encoded as $-M$ with $M$ larger than the sum of the absolute values of all scores.
The oracle reads $-M$ as $-2M$ before adding and clamps the sum to $[-M,M]$, so a sum with an infeasible operand is again $-M$, at the cost of $O(\log n)$ more bits for the sums.
The oracle calls each child and its inverse $2(n+1)$ times instead of once.
Here $O_P$ stays an oracle of the stages of Lemma~\ref{lem:seeded}, made canonical by (T6), so $a_P=C_0r^{|B_P|/2}$, and (T3) gives, as in Step~2 of Appendix~\ref{app:main},
\[
W(V_P)\le a_P\Big(1+8(n+1)\sum_j\max W(V_{Q_j})\Big),
\]
and unrolling as there, $W(V_{\mathrm{root}})\le n\,(8(n+1)C_0)^hr^{d/2}$.
The stages query $O_P$ and $O_P^{-1}$, of time $\poly(n,b,r)$, and the calls cost only the query gates of $O_P$, so every child still enters the composition once in each direction, and $T(V_{\mathrm{root}})\le2n(h+1)\poly(n,b,r)$ as in Step~3.
By (T1) the total time is $(8(n+1)C_0)^hr^{d/2}\poly(n,b,r)=r^{d/2}n^{O(h)}\poly(n,b,r)$.
A node holds one copy of each child's registers and $k_P(n+1)$ values, so the space is polynomial.

\subsection{Proof of Corollary~\ref{cor:kcsp}}\label{app:kcsp}
Each scope is a clique of $G$, so after any deletions it lies in one component and components remain independent.
A vertex of primal degree at most two has all its constraints inside $\{v,a,b\}$; maximising it out gives one constraint on $\{a,b\}$, which is Edwards' reduction on $G$.
Branching on $v$ deletes $v$ from $G$ (adding zero constraints keeps the primal graph equal to $G-v$).
So every deletion-reduction recursion of $G$ is guided by a separator tree, merging keeps a separator tree of the primal graph a separator tree, and the proofs of Theorem~\ref{thm:main}(a) and~(b) apply unchanged.

\subsection{Proof of Proposition~\ref{prop:td}}\label{app:td}
We work with forests that are valid on a set $S$ of vertices of a graph: every edge inside $S$ joins a vertex and one of its ancestors.
The depth on $S$ counts only ancestors in $S$, so it is the largest number of vertices of $S$ on a root-to-leaf path.
An elimination forest of $G$ is valid on $V$, and validity and depth pass to subsets.

\emph{The top vertex.}
Let a forest be valid on a connected piece $P$, with depth $t$ on $P$, and let $z$ be a vertex of $P$ with the fewest ancestors.
Then $z$ is an ancestor of every vertex of $P$.
Indeed, let $z$ be an ancestor of $u$ and let $uw$ be an edge of $P$.
If $w$ is a descendant of $u$, it is one of $z$.
If $w$ is an ancestor of $u$, then $w$ and $z$ are both ancestors of $u$, so one is an ancestor of the other, and $w$ is not a proper ancestor of $z$ by the choice of $z$.
Along paths from $z$ the claim reaches all of $P$.
So every vertex of $P-z$ has $z$ among its ancestors in $P$, and the forest has depth $t-1$ on $P-z$.

\emph{Reductions.}
Dropping a vertex of degree at most one keeps the forest valid on what remains.
Suppressing $v$ with neighbours $x$ and $y$ removes $v$ and adds the edge $xy$.
If $x$ and $y$ are comparable, the forest stays valid.
Otherwise both are proper descendants of $v$, since an ancestor of $v$ among them would be comparable with the other.
We then exchange $v$ and $x$, so that $x$ takes the place of $v$ in the forest and $v$ that of $x$.
An edge $xw$ with $w\neq v$ stays valid, since an ancestor of $x$ is comparable with $v$ and a descendant of $x$ is one of $v$, and the new edge $xy$ is valid, since $y$ is a descendant of $v$.
No other edge moves.
The vertices of $S-v$ now occupy the places of $S-x$, so the depth on what remains is at most the depth on $S$.
Along a complete reduction we thus keep a forest that is valid on the reduced graph, with no larger depth.

\emph{The separator tree.}
Reduce $G$ completely, carrying the forest, and build a separator tree for each component of $\rho(G)$.
A component $P$ with a valid forest of depth $t$ on it branches on its top vertex $z$, which leaves a forest of depth $t-1$ on $P-z$.
Reduce $P-z$ completely, carrying the forest, and build a separator tree of depth $t-1$ for each component of what remains.
A nonempty piece has depth at least one on itself, so the recursion stops after at most $t$ levels, and the separator tree has depth and height at most $t$.
Every node branches on a vertex that leaves all pieces below it, so there are at most $n$ nodes.
The components, the top vertices and the exchanges take polynomial time, and so does the whole construction.

A separator tree of depth at most $t$ also follows from the recursive characterisation of tree-depth~\cite{nesetril2006}, by which $\mathrm{td}(G)\le t+1$ if every component $C$ of $G$ has a vertex $v$ with $\mathrm{td}(C-v)\le t$, and from its monotonicity under deletions and contractions.
Lean checks both routes (Table~\ref{tab:lean3}).

\subsection{Proof of property G4}\label{app:g4}
Edwards~\cite{edwards2016} states property G4 for $\alpha\in[1/6,3/10]$, saying that the proof of Edwards and Farr for $\alpha=1/4$~\cite{edwards2012} carries over.
We give a direct proof, which is also checked in Lean (Section~\ref{sec:code}).
Write $g=g_\alpha$, extended to real arguments $y\ge2$ by linear interpolation, and $g'=g'_\alpha$.

\emph{Concavity.}
The recursion gives $(j+1)g'(j+1)=(j-2)g'(j)+g'(j-1)$ for $j\ge4$, with $g'(3)=\alpha$, $g'(4)=(1-2\alpha)/4$ and $g'(5)=1/10$.
For $\alpha\in[1/6,3/10]$ we have $0\le g'(4)\le g'(3)\le3g'(4)$ and $g'(5)\le g'(4)$, and the invariant $0\le g'(j)\le g'(j-1)\le3g'(j)$ propagates by induction.
So $g$ is concave and non-decreasing on $[2,\infty)$.
The interval $[1/6,3/10]$ is exactly where $g'(4)\le g'(3)$ and $g'(5)\le g'(4)$ hold.

\emph{Supporting lines.}
For $y\ge2$ let $s\ge0$ be the slope of the linear piece of $g$ that contains $y$, the right one if $y$ is an integer.
By concavity, $g(k)\le g(y)+s(k-y)$ for every integer $k\ge2$, and $k=2$ gives $g(y)\ge s(y-2)$.
For $y\ge5$ also $g(y)\ge sy$: on $[j,j+1]$ with $j\ge5$ this is $g(j+1)/(j+1)\le g(j)/j$~\cite[Lemma~8.5]{edwards2015}.

\emph{The bound.}
Let $G$ have $n$ vertices and $m=\bar dn/2$ edges, and let $\rho(G)$ have $n'$ vertices and $m'$ edges.
Every degree in $\rho(G)$ is at least $3$, so the supporting line at $y=\bar d$ gives $\sum_{v\in V(\rho(G))}g(d(v))\le n'c+2sm'$ with $c=g(\bar d)-s\bar d$.
Reductions do not increase the numbers of vertices and edges, so $n'\le n$ and $m'\le m$.
If $c\ge0$, which holds for $\bar d\ge5$, the sum is at most $nc+2sm=g(\bar d)n$.
If $c<0$ and $G$ is connected with $\bar d\ge2$, we may assume that $\rho(G)$ is non-empty.
Reductions keep the graph connected and do not increase $m-n$, since a vertex of degree $0$ is removed only when it is the last vertex, so $n'\ge n-m+m'$.
The sum is then at most $(n-m+m')c+2sm'=g(\bar d)n-(c+2s)(m-m')\le g(\bar d)n$, because $c+2s=g(\bar d)-s(\bar d-2)\ge0$.

\subsection{Proof of Theorem~\ref{thm:lower}}\label{app:lower}
Restrict $v$ to $\{0,1\}$ and let $V_t$ be $F_t$ when all inputs are one.
Since $F_u\le V_u$ for every node, and all branches of a node have the same value when all inputs are one (their children are copies of the same nodes of the separator tree, and the constants are zero), $F_t=V_t$ if and only if some branch $x$ has $F_u=V_u$ for every child $u$.
By induction, $F_{\mathrm{root}}=V_{\mathrm{root}}$ is a read-once formula with \textsc{or} gates over the branches and \textsc{and} gates over the children; no gate is empty, since every node has a branch and every internal node a child, so the formula depends on all $L\ge r^d$ leaves.
Read-once functions on $L$ inputs need $\Omega(\sqrt L)$ quantum queries~\cite{barnum2004}.

\subsection{Proof of Proposition~\ref{prop:lv}}\label{app:lv}
Let $G$ have maximum degree three and $n$ vertices, and fix $\alpha>c_3$.
Gaspers' Lean proof of his pathwidth bound~\cite{gaspers2026,gaspers2026code} labels the vertices by a Gaussian field.
For a radius $R\ge2$ and a standard Gaussian vector $x\in\mathbb R^n$, one coordinate per vertex, the label of a vertex $v$ is
\[
y_v=m_v^{-1/2}\sum_{d(v,w)\le R}2^{-d(v,w)/2}x_w,
\]
where $m_v=\sum_{d(v,w)\le R}2^{-d(v,w)}$, so $y_v$ is the inner product of $x$ with a unit vector supported on the radius-$R$ ball around $v$.
For a threshold $t$, the inner frontier is the set of vertices $u$ with $y_u\le t$ and a neighbour $w$ with $y_w>t$, and the outer frontier is the set of these neighbours $w$.
The loads of a labelling are the sizes of the inner frontiers for $t<0$ and of the outer frontiers for $t>0$, and at $t=0$ the two counts $|U|+|D\cap\{y>0\}|$ and $|U'|+|D\cap\{y\le0\}|$.
Here $U$ and $U'$ are the inner and outer frontiers of $0$, and $D$ is the set of vertices of degree three whose neighbours all lie on the other side of $0$.
His proof bounds the expectation of a total deviation $\mathrm{dev}(x)$ of finitely many local counts by $M\sqrt{nD_R}$, with $M$ and $D_R$ depending only on $R$ and a precision $\varepsilon>0$.
Its lemmas show that labels with $\mathrm{dev}(x)\le\varepsilon n/8$ have every load at most $(\kappa(r_R)+\varepsilon)n$, where $\kappa(r)=\frac{3}{4\pi}\arccos\frac{3r^2-1}{2}$ and $r_R=\frac{2\sqrt2}{3}(1-1/R)$, and that his switched layout turns every injective labelling with loads at most $w$ into a path decomposition with bags of at most $w+2$ vertices.
Let $\delta=\alpha-c_3$.
Choose $R$ with $\kappa(r_R)<c_3+\delta/3$, which exists since $\kappa(r_R)\to\kappa(2\sqrt2/3)=c_3$, a limit that his Lean proof also checks, and let $\varepsilon=\delta/3$ and $w=\alpha n-11$.
For $n\ge33/\delta$ this is at least $(\kappa(r_R)+\varepsilon)n$, since $\kappa(r_R)+\varepsilon<\alpha-\delta/3$.
By Markov's inequality, $\mathrm{dev}(x)\le2\,\mathbb E\,\mathrm{dev}(x)\le\varepsilon n/8$, and hence every load is at most $w$, with probability at least $1/2$ once $16M\sqrt{nD_R}\le\varepsilon n$, and the labels are pairwise distinct with probability one.

A round samples $x$, computes the labels, and checks that they are pairwise distinct and that every load is at most $w$.
Since a frontier depends only on the set of vertices with label at most $t$, it suffices to check inner frontiers at negative labels and outer frontiers at positive labels.
If the check fails, the algorithm starts a new round, and otherwise it builds the switched layout with a connector order that follows the recursion of Gaspers' proof with every choice fixed.
It splits off the part that the items of his switched layout connect to the least vertex, puts the part of smaller excess, the number of vertices minus the items inside, first and recurses, and orders a connected part greedily, each new vertex the least one that an item joins to those already placed.
It then turns the bags into a bisection.
Order the vertices by the first bag that contains them, and by index within a bag.
For a prefix $P$ of this order, the vertices of $P$ with a neighbour after $P$ lie in the bag in which the last vertex of $P$ first appears.
Removing from $P$ the set $T$ of its vertices with at least two neighbours after $P$ leaves a set whose cut has at most as many edges as that bag has vertices, since every vertex has degree at most three.
Adding one vertex to the prefix adds at most four vertices to $P\setminus T$ and removes none, so the first prefix with $|P\setminus T|\ge\lfloor n/2\rfloor-3$ has $|P\setminus T|\le\lfloor n/2\rfloor$.
Adding to $P\setminus T$ the first vertices of the order that it misses, at most three, balances it and costs at most nine edges.
So the bisection has at most $w+11=\alpha n$ crossing edges.
Every step takes polynomial time, since the labels are sums over balls of constant size, the check and the layout sort them, the connector order needs at most $2n$ graph searches, and the bisection scans one order.

Lean checks the success probability of a round and, for every injective labelling that passes the check, the connector order, the bags and the bisection (Table~\ref{tab:lean}), but not the running time or the sampling of $x$, which a computer does to finite precision.
The check and the layout depend on the labels only through the order of the $n+1$ numbers $y_v$ and $0$.
Every $y_v$ is a standard Gaussian, and every difference $y_u-y_v$ with $u\ne v$ is Gaussian with standard deviation at least a constant $c_R>0$ independent of $n$ and $G$.
This deviation is $\sqrt2$ if the balls of $u$ and $v$ are disjoint, and otherwise depends only on the subgraph induced by the union of the two balls with $u$ and $v$ marked, which has finitely many isomorphism types, and it is positive since the labels are pairwise distinct with probability one.
Sampling every coordinate of $x$ to within $n^{-4}2^{-R}$ and computing the unit vectors to the same precision, with $O(\log n+R)$ bits, changes every label by at most $n^{-3}$ with probability $1-o(1)$, since every coefficient is at most $1$, a ball has fewer than $3\cdot2^R$ vertices, and $\max_w|x_w|=O(\sqrt{\log n})$ with probability $1-o(1)$.
Such labels have the same order as the exact ones unless two of the $n+1$ exact numbers lie within $2n^{-3}$ of each other, which by a union bound over the pairs has probability $O(1/(c_Rn))$.
Markov's inequality also bounds the failure probability of an exact round by $O(n^{-1/2})$, so a round of finite precision still succeeds with probability at least $1/2$ for large $n$.
The output is correct in every case, since Lean's statement covers every injective labelling that passes the check.

\section{Random cubic graphs: a second derivation}\label{sec:random}
This appendix gives the details of Section~\ref{sec:randomres}, a route that reaches Gaspers' constant $c_3$~\cite{gaspers2026} on random cubic graphs by a different proof, through the Lichev--Mitsche method.
Lemma~\ref{lem:hered} concerns deletions and holds for any tree builder, as every piece of every separator tree is a component of a derived graph, defined as follows.

\begin{definition}
A \emph{derived graph} of $G$ is obtained by any sequence of: deleting a vertex or an edge; dropping a vertex of degree $\le1$; suppressing a vertex of degree two with distinct neighbours $u,w$ into an edge $uw$, deleting a parallel copy if one arises.
\end{definition}

\begin{lemma}[structure]\label{lem:struct}
In a derived graph $P$ of $G$, each edge $e=uw$ has a set $I_e\subseteq V(G)\setminus V(P)$ such that $G$ has a $u$--$w$ path with internal vertices exactly $I_e$, and the sets $I_e$ are pairwise disjoint.
\end{lemma}
\begin{proof}
By induction, starting with $I_e=\emptyset$.
Deletions and drops only remove edges and their sets.
Suppressing $v$ gives $uw$ the set $I_{vu}\cup I_{vw}\cup\{v\}$; the two paths concatenate, the two sets were disjoint from each other and from all others, and $v$ was a vertex of $P$, hence in no set.
\end{proof}

\begin{lemma}[hereditary tree-likeness]\label{lem:hered}
With probability $1-o(1)$ over a uniform random cubic graph $G$ on $n$ vertices, the following holds simultaneously for all derived graphs $P$ of $G$ and all integers $R\ge1$ with $2R+1\le\tfrac1{16}\log_2n$: at most $n^{1/3}+C_Rn/\log_2n$ vertices of $P$ have a radius-$R$ ball that is not a tree, where $C_R=96(2R+1)2^R$.
Here the radius-$R$ ball of $v$ is the subgraph of $P$ induced by the vertices within distance $R$ of $v$.
\end{lemma}
\begin{proof}
Let $D=\tfrac1{16}\log_2n$.
In a uniformly random cubic graph the expected number of $k$-cycles is $(2^k/2k)(1+o(1))$, uniformly for $k\le\tfrac18\log_2n$~\cite[eq.~(2.2)]{mckay2004}.
A $k$-cycle has $k$ vertices, and a ball of radius $2D$ in a cubic graph has at most $3\cdot4^D$ vertices.
So the expected number of vertices within distance $2D$ of a cycle of length $\le2D$ is at most $\sum_{k\le2D}(2^k/2k)(1+o(1))\,3k\,4^D\le(3+o(1))16^D=O(n^{1/4})$, so by Markov at most $n^{1/3}$ such vertices exist with probability $1-o(1)$.
This event, (F1), depends on $G$ only, so the rest of the argument holds on (F1) for all $P$ and admissible $R$ at once.

Consider a vertex $v$ of $P$ whose radius-$R$ ball is not a tree.
Take a breadth-first tree of depth $R$ from $v$ and an edge $xy$ of the ball outside it.
The tree paths from $v$ to $x$ and to $y$, together with $xy$, form a connected subgraph $U\ni v$ with at most $2R+1$ edges and a cycle, all of whose vertices are within distance $R$ of $v$.
By Lemma~\ref{lem:struct}, $U$ lifts to a connected subgraph $\tilde U$ of $G$ containing $v$ and a cycle, with $|E(U)|+\sum_{e\in U}|I_e|$ edges.

If $\sum_{e\in U}|I_e|\le D$, then $\tilde U$ has at most $2R+1+D\le2D$ edges, so $v$ lies within $G$-distance $2D$ of a cycle of length $\le2D$, and (F1) bounds such $v$ by $n^{1/3}$.
Otherwise some edge $e\in U$ is long, that is, $|I_e|>D/(2R+1)$.
The $I_e$ are disjoint, so $P$ has at most $(2R+1)n/D$ long edges, and $v$ is within distance $R$ of an endpoint of one.
A graph of maximum degree three has at most $3\cdot2^R$ vertices within distance $R$ of a vertex, which gives the second term.
\end{proof}

\begin{lemma}[bisection transfer]\label{lem:transfer}
For every $\delta>0$ there are $R,N,\eta>0$ such that every cubic graph $P$ with $|P|\ge N$ and at most $\eta|P|$ vertices whose radius-$R$ ball is not a tree has a bisection with at most $(c_3+\delta)|P|$ crossing edges, found by a randomised polynomial-time algorithm.
\end{lemma}

\begin{proof}
Call a vertex \emph{good} if its radius-$R$ ball is a tree, which, as $P$ is cubic, is then isomorphic to the radius-$R$ ball of the 3-regular tree $T_3$.
\emph{Factor.}
Fix $L$ and let $R=L+3$.
Let $J_L$ be the $(L+1)\times(L+1)$ tridiagonal matrix with zero diagonal and off-diagonal $(\sqrt3,\sqrt2,\dots,\sqrt2)$, $\lambda_L$ its top eigenvalue and $\psi$ its unit eigenvector with $\psi_0>0$.
Put $f_k=\psi_k/\sqrt{\sigma_k}$, where $\sigma_0=1$ and $\sigma_k=3\cdot2^{k-1}$ are the sphere sizes of $T_3$, draw independent standard Gaussians $Z_u$, and set $X_v=\sum_{d(u,v)\le L}f_{d(u,v)}Z_u$.

\emph{Local law.}
For good $v$ with neighbours $a,b,c$, the variables $X_v,X_a,X_b,X_c$ depend only on $Z$ inside $B_{L+1}(v)$, a tree, so their joint law is the one on $T_3$.
There $f$ is radial with $(Af)(x)=\lambda_Lf(x)$ for $d(x,\mathrm{root})\le L$ (at depth $L$, $(Af)(x)=f_{L-1}=\lambda_Lf_L$), which gives $\mathrm{Var}\,X_v=\sum_k\sigma_kf_k^2=1$, $\rho_1=\mathrm{Cov}(X_v,X_a)=\lambda_L/3$, and $\rho_2=\mathrm{Cov}(X_a,X_b)=(\lambda_L^2+2\psi_L^2-3)/6$.
As $L\to\infty$, $\lambda_L\to2\sqrt2$ and $\psi_L\to0$, so $(\rho_1,\rho_2)\to(2\sqrt2/3,5/6)$, the correlations of the Gaussian wave~\cite{csoka2015} in Lyons' proof~\cite{lyons2017}.

\emph{Counts.}
Let $V_1=\{X\ge0\}$.
A good vertex's edge crosses with probability $p_1=\arccos(\rho_1)/\pi$.
Call $v$ a \emph{single border centre} if exactly two of its neighbours lie on the other side.
For good $v$, $\Pr[v\in V_1\text{ is one}]=3(q_3-q_4)$ with $q_3=\tfrac18+\tfrac1{4\pi}(2\arcsin(-\rho_1)+\arcsin\rho_2)$ and $q_4=\Pr[X_v\ge0,X_a,X_b,X_c<0]$.
Each bad vertex shifts each count by at most three.
Every count is a sum of indicators depending on $Z$ in radius-$(L+1)$ balls, and two are dependent only within distance $2L+2$, so the variances are $O(4^L|P|)$, and by Chebyshev all counts lie within $|P|^{3/4}$ of their means with probability $\ge1/2$ for $|P|\ge N(L)$.

\emph{Switch.}
The crossing edges between single border centres form a bipartite graph of maximum degree two.
Lichev and Mitsche's Lemma~5.6~\cite{lichev2023} is deterministic: every bipartite graph of maximum degree two with parts $H_1,H_2$ has an independent set with at least $\lceil|H_1|/2\rceil-1$ vertices in $H_1$ and $\lceil|H_2|/2\rceil-1$ in $H_2$.
So this graph has an independent set with $k\ge3(q_3-q_4)|P|/2-O((\eta+|P|^{-1/4})|P|)$ vertices on each side.
Moving these $2k$ vertices across keeps the balance and lowers the cut by at least $2k$: each moved vertex trades two crossing edges for one, no two moved vertices share a crossing edge, and an edge between two moved vertices on the same side stays uncut.
Finally rebalance by moving at most $\eta|P|+|P|^{3/4}$ vertices, each adding at most three crossing edges.

\emph{Constant.}
The final cut is at most $b_L|P|+c(\eta+|P|^{-1/4})|P|$ with $b_L=\tfrac32p_1-3(q_3-q_4)$ and $c$ absolute.
As $L\to\infty$, $q_4\to0$ because on the wave a vertex opposite to all three neighbours violates the eigenvector equation~\cite[Obs.~6.5]{lichev2023}.
Precisely, the law of $(X_v,X_a,X_b,X_c)$ converges weakly, since its covariance converges, to a singular law under which $X_a+X_b+X_c=2\sqrt2X_v$.
Under it the closed event $\{X_v\ge0,\ X_a,X_b,X_c\le0\}$ forces $X_v=0$ and so has probability $0$, and the Portmanteau theorem gives $\limsup q_4\le0$.
So $b_L$ tends to Lichev--Mitsche's constant, $\tfrac32\cdot0.108173\ldots-3\cdot0.0074793\ldots$ with values derived from~\cite[Sec.~6]{lichev2023}.
In closed form, with $\rho_1=2\sqrt2/3$, $\rho_2=5/6$ and $\arccos\rho_1+\arcsin\rho_1=\pi/2$, the limit is $\tfrac3{2\pi}\arccos\rho_1-\tfrac38+\tfrac3{4\pi}(2\arcsin\rho_1-\arcsin\tfrac56)=\tfrac38-\tfrac3{4\pi}\arcsin\tfrac56=\tfrac3{4\pi}\arccos\tfrac56=c_3$, as Gaspers notes~\cite{gaspers2026}, which is expected since both constants come from the same Gaussian wave.
Choosing $L$, then $\eta$ and $N$, gives the bound.
The local law needs only $R=L+1$, and $R=L+3$ is conservative.
\end{proof}

Lemma~\ref{lem:transfer} makes a known kind of transfer explicit at $c_3$, with a finite-radius factor: Lyons' proof of~\cite[Thm.~4.1]{lyons2017} gives a bisection bound of $0.16226n$ for cubic sequences that converge locally to $T_3$, Hoppen and Wormald~\cite{hoppen2016} transfer local-algorithm bounds to large girth, and Cs\'oka et al.~\cite{csoka2025} note that their factor-of-iid bounds for degree $d>4$ hold under large essential girth.
Computed values, rounded up, are $b_6=0.1910$, $b_{10}=0.16656$, $b_{20}=0.14927$, $b_{100}=0.1404$ and $b_{1000}=0.13983$.
On five random cubic graphs with $4\times10^5$ vertices and $L=3$, the empirical neighbour correlation, $0.81698\pm0.00015$ (standard error), and density of single border centres in $V_1$, $0.04958\pm0.00017$, differ from $0.81650$ and $3(q_3-q_4)=0.05002$ only statistically, as $40$ further draws on one graph give $0.81646\pm0.00008$ and $0.05006\pm0.00006$.

We also ran Lemma~\ref{lem:transfer}'s algorithm, with a greedy rebalancing, as the bisection step of Edwards' recursion, building the separator trees of Theorem~\ref{thm:random} on three random cubic graphs with $n=10^5$.
Every piece with at least $2{,}000$ vertices was cubic, with fractions of non-tree balls of radius $3$, $4$ and $5$ close to those of a fresh random cubic graph of its size, for example $0.009$, $0.038$ and $0.147$ against $0.012$, $0.042$ and $0.167$ for pieces of about $18{,}000$ vertices at depth $1$.
With $L=6$, the level means of the sign cut, the density of single border centres and the switch size $k/|P|$ agree with $\tfrac32p_1=0.2252$, $3(q_3-q_4)=0.0343$ and $\tfrac32(q_3-q_4)=0.0171$ to within $4\%$ at depths $0$ and $1$, and the independent set met Lichev and Mitsche's bound on every piece.
The final cut per vertex, $0.175$ to $0.183$ at depths $0$ and $1$ and $0.178$ to $0.200$ at depth $2$, can fall below $b_6=0.1910$ because the rebalancing moves the vertices with most crossing edges first, whereas the proof only bounds its increase, and on one graph it lowered the cut from $0.1905$ after the switch to $0.1758$.
The pieces at depth $2$, of about $3{,}400$ vertices, are outside the lemma's regime of few non-tree balls of radius $L+1=7$, as $18\%$ and $58\%$ of their balls of radius $4$ and $5$ are not trees.
With $L=10$ the final cut was $0.160$ to $0.166$ on the whole graph, against $b_{10}=0.16656$, but $0.160$ to $0.182$ on pieces of about $21{,}000$ vertices and up to $0.217$ on pieces of about $4{,}300$.
On these pieces radius-$10$ balls of up to $3{,}070$ vertices make the factor far from local, so the sign split is unbalanced and rebalancing adds crossing edges, the effect of the size threshold $N(L)$ of Lemma~\ref{lem:transfer}, which grows with the radius.

\begin{table}[tb]
\centering
\small
\setlength{\tabcolsep}{3.5pt}
\begin{tabular}{@{}lccc@{}}
\toprule
sweeps & $n=4{,}000$ & $n=16{,}000$ & $n=64{,}000$\\
\midrule
$8{,}000$ & $0.0827$--$0.0832$ & $0.0811$--$0.0814$ & $0.0810$--$0.0812$\\
$32{,}000$ & $0.0819$--$0.0826$ & $0.0803$--$0.0807$ & $0.0800$--$0.0802$\\
$128{,}000$ & $0.0814$--$0.0818$ & $0.0801$--$0.0802$ & $0.0796$\\
\bottomrule
\end{tabular}
\caption{Measured quantum exponent $\log_2(\text{cost})/n$ of Edwards' separator trees on random cubic graphs, by number of annealing sweeps of the bisection heuristic (rows) and $n$ (columns), range over three seeds.
The cost is $\sum_\ell2^{d_\ell/2}$ over the separator tree's leaves $\ell$, where $d_\ell$ counts the vertices branched on the path to $\ell$, each charged to the component in which it is branched.
It excludes the factor $(4c_{\mathrm{node}})^h$ and polynomial factors.}
\label{tab:measured}
\end{table}

\begin{proof}[Proof of Theorem~\ref{thm:random}]
Fix $\delta>0$ and let $s=n/\sqrt{\log_2n}$.
By Lemma~\ref{lem:hered}, a.a.s.\ every piece with $|P|\ge s$ has a fraction at most $n^{1/3}/s+C_R/\sqrt{\log_2n}=o(1)$ of vertices with non-tree radius-$R$ balls, so by Lemma~\ref{lem:transfer} it has a bisection of at most $(c_3+\delta)|P|$ edges.
Run Edwards' recursion (Lemma~\ref{lem:edwards} with $\lambda=1/\beta(c_3+\delta)$) on pieces of size $\ge s$, and Lemma~\ref{lem:edwards}'s $1/5$ bound on smaller ones.
By Lemma~\ref{lem:edwards} with $\lambda=3$, a child has at most $(1/2+\alpha)|P|+1$ vertices, where $\alpha\le1/6+o(1)$ is the bisection constant used, so pieces shrink geometrically along every path and the height is $O(\log n)$.
A root-to-leaf path enters the small regime once, at a piece of fewer than $s$ vertices, whose subtree has depth at most $(1/5+o(1))s=o(n)$.
Above it, the induction of Appendix~\ref{app:edwards} bounds the depth by $\beta(c_3+\delta)n+O(\log n)$.
Hence $\drd(G)\le(\beta(c_3+\delta)+o(1))n$.

Since the proof of Lemma~\ref{lem:transfer} makes $L$, $R$, $\eta$ and $N$ computable functions of $\delta$, there is a computable $\delta(n)\to0$ that decreases slowly enough that $2R+1\le\frac1{16}\log_2n$, $N\le s$ and $n^{1/3}/s+C_R/\sqrt{\log_2n}\le\eta$ hold for $\delta=\delta(n)$.
Lemma~\ref{lem:hered} holds for all such $R$ on one event of probability $1-o(1)$, so the tree builder can use $\delta(n)$, and the depth is $(\beta+o(1))n$ with $\beta=\beta(c_3)=0.1793409\ldots$.
The builder uses only $G$ and its own coins.
Lemma~\ref{lem:transfer}'s algorithm succeeds with probability at least $1/2$ and its output can be checked, so $O(\log n)$ repetitions per piece make all pieces succeed with probability $1-o(1)$.
There are at most $n$ pieces, because the sets $B_t$ are nonempty, as children are smaller than their parents, and pairwise disjoint.
Theorem~\ref{thm:main} then gives $r^{(0.08968+o(1))n}\poly(b)$.
\end{proof}

Without Lemmas~\ref{lem:hered} and~\ref{lem:transfer} and Gaspers' theorem, the bisections of Lichev and Mitsche at the root give only $r^{n/10.87}$.
Measured separator trees, built from annealed bisections of about $0.117n$ to $0.120n$, reach $r^{0.0796n}=r^{n/12.56}$ at $n=64{,}000$, an upper estimate, since this value has converged neither in $n$ nor in the annealing effort (Table~\ref{tab:measured}).
Whether a factor-of-iid bisection near $0.120n$ exists on $T_3$, which would make $n/12.3$ a theorem, is open.

\section{Merging alone for separator trees of large height}\label{app:tdmore}
This appendix derives the bound of Section~\ref{sec:tdres} for merging nodes alone, without the chain construction of Appendix~\ref{app:anyheight}, for separator trees of large height such as those of Proposition~\ref{prop:td}.
Apply Theorem~\ref{thm:main}(a) to a separator tree of depth $d$ merged as in Appendix~\ref{app:anyheight}, with any threshold $\Lambda\ge2$ in place of $2^{32}$.
A root-to-leaf path meets at most $\lfloor\log_2n\rfloor+1$ chains.
On each of them, every group with fewer than $\Lambda$ branches is followed by one with at least $\Lambda$ branches or by the leaf that ends the chain, and every group with at least $\Lambda$ branches that lies entirely on the path adds at least $\log_r\Lambda$ to its depth.
So the merged separator tree has height at most $2d/\log_r\Lambda+2\log_2n+2$, and its depth is at most $d+2\log_2n\log_r\Lambda$, since merging adds less than $2\log_r\Lambda$ to the depth per light edge.
Choosing $\log_2\Lambda$ of order $\sqrt{d\log r/\log n}$ gives time $r^{d/2}2^{O(\sqrt{d\log r\log n})}\poly(n,b,r)$, which is $r^{d/2+o(d)}\poly(b)$ for $d=\omega(\log n)$.
The same holds for any composition with a constant factor per node, such as maximum finding with purified inputs, if it can be made efficient in time (Section~\ref{sec:related}).

\section{Further discussion}\label{app:scope}
This appendix gives the details of Section~\ref{sec:scope}.

\subsection{Other problems and quantum memory}\label{app:other}
For weighted independent set on graphs of maximum degree three, a Max 2-CSP, Gaspers' bound gives $1.1324^n$ in polynomial space, as we observe, below the direct $1.1443^n$~\cite{huang2021}, and Corollary~\ref{cor:worst} gives $1.0642^n$, against his $1.1018^n$ in exponential space~\cite[Thm.~11.4(b)]{gaspers2026}.
We have not checked whether his polynomial-space counting of their independent sets in time $1.1304^n$~\cite[Thm.~C.6]{gaspers2026} carries over to maximum weight.
For unweighted maximum independent set on cubic graphs, $1.0642^n$ is below the branching bound $1.0836^n$~\cite{xiao2013} but would be no quantum advantage, since~\cite[Cor.~7]{claude2026eth} claims to decide the problem classically in time $O(2^{\delta n})$ for every $\delta>0$.
Quantum backtracking or branch-and-bound~\cite{montanaro2018,montanaro2020} on Xiao and Nagamochi's adaptive search tree would plausibly give about $1.041^n$, which we have not checked.
Reductions to Max-Cut do not help, since an apex vertex for the fields destroys bounded degree, gadgets enlarge $\drd$, and polynomial reductions do not preserve exponents.

A hybrid that tabulates small pieces classically and answers them through QRAM, in the spirit of Ambainis et al.~\cite{ambainis2019} and its time-space trade-offs~\cite{caroppo2026,dallant2026}, is not covered by Theorem~\ref{thm:lower}.
On Edwards' separator trees of random cubic graphs it improves the exponent by about $5\%$ (from $0.0830n$ to $0.0789n$ at $n=4{,}000$) with $2^{0.0613n}$ words of passive QRAM, an idealised model, and not at all with gate-based QRAM, whose lookups cost time linear in the table size~\cite{jaques2025}.
Our explanation, a heuristic consistent with these measurements, is that in an expander-like piece the interface with its ancestors is a constant fraction of the piece; the size of the gain depends on how interfaces are counted.

\subsection{Constants and cost estimates}\label{app:cost}
Of the degree $18.6=1.553\log_2(4c_{\mathrm{node}})$ of the overhead for Edwards' separator trees (Section~\ref{sec:overhead}), the constant $B<726$ of the proof of Lemma~\ref{lem:seeded} accounts for about $14.76$, the term $2k_P$ and the uncomputation of the children for $1.55$ each, and the padding to a power of two for $0.78$.
The random-graph route is qualitative.
At the first radius where the constant $b_L$ of Lemma~\ref{lem:transfer} drops below Monien and Preis' $1/6$ ($L=10$, $b_{10}=0.16656$), Lemma~\ref{lem:hered}'s bound on vertices with non-tree balls falls below the fraction $\eta<1$ that Lemma~\ref{lem:transfer} needs only when $\log_2n>C_R/\eta$, and $C_R>2\cdot10^7$ at $R=L+3$.

To estimate practical costs, we evaluate the recursions of Appendix~\ref{app:main} exactly on Edwards' separator trees of random cubic graphs with $n=200$ to $2{,}000$ (three seeds, heights $h=4$ to $6$), with an explicit gate model.
Table entries have $\lceil\log_2(1.5n+1)\rceil+1$ bits and are added by ripple-carry adders.
One reversible evaluation of a separator tree's tables then costs $960n$ to $1{,}280n$ logical Toffoli gates.
Each node is charged its star detections, the arithmetic of $O_P$ in each of its slots, the term $2k_P$ of its canonical form, and the uncomputation counted in $T_C$.
The total is $\chi(1+W)T_C$, where $\chi$ is the constant of (T1).
The classical baselines run on the same separator trees.
One is branching at $100$\,ns per leaf on $10^4$ cores.
The other is branching that memoises each node's value by the assignment of the piece's boundary, at $1$\,ns per node evaluation.
It dominates both branching and tabulation.
The boundary undercounts what a table must be indexed by, which favours the classical side.
These are worst-case evaluations of the same separator trees.
Two restrictions apply to every crossover below.
First, the separator trees come from annealed bisections at these sizes, not from Gaspers' theorem.
Second, every node uses the bitwise maximum, the cheaper choice at these sizes (see below), unless the seeded maximum of Lemma~\ref{lem:seeded} is stated.
Practical exact Max-Cut solvers, such as branch-and-bound with semidefinite relaxations~\cite{rendl2010}, are not governed by these worst-case exponents, can be much faster on such instances, and are not compared.
For the optimum value, with $\chi=1$ and $1\,\mu$s per logical Toffoli, the quantum algorithm overtakes both baselines at $n\approx660$ to $730$, or at $n\approx890$ to $930$ if the memoised search also runs on $10^4$ cores.
Each further factor below moves the crossover by tens to hundreds.
The ranges below are against the stronger, $10^4$-core baseline:
\begin{itemize}
\item $\chi=10$: $n\approx950$ to $960$;
\item $\chi=10$ and an optimal assignment, with $(n+1)\lceil\log_2(n+1)\rceil$ executions: $n\approx1{,}130$ to $1{,}180$;
\item in addition, $170\,\mu$s per Toffoli with controlled versions at twice the cost, since a $1\,\mu$s logical Toffoli is optimistic for surface-code estimates~\cite{babbush2021}: $n\approx1{,}290$ to $1{,}310$;
\item as in the second item, but with the seeded maximum of Lemma~\ref{lem:seeded} at every node, with the measured constant rounded up to $6.4$: $n\approx1{,}350$ to $1{,}370$.
\end{itemize}
With the seeded maximum at its proven constants ($c_{\mathrm{node}}$ rounded up to $1{,}028$, and the proof's number of rounds) and the assumptions of the third item, the quantum algorithm overtakes both baselines only at $n\approx1{,}850$ to $1{,}940$, and the $10^4$-core baseline not up to $n=2{,}000$, the largest size evaluated.
At every crossover all methods need more than $10^{15}$ years.
With a budget of one month, from runs at $n=80$ to $440$, branching solves $n\approx320$ to $340$, the memoised search, on $10^4$ cores and with $10^{16}$ bytes of memory, $n\approx400$ to $420$, flat Grover search $n\approx160$ to $180$, and the nested quantum algorithm only $n\approx100$ to $120$.
At $n=900$ the nested algorithm uses about $3\times10^5$ logical qubits.
In the estimate $\tau_q^2/\tau_c$ of Section~\ref{sec:scope}, a query is about one reversible evaluation of the separator tree's tables, roughly $10^6$ Toffoli gates, so $\tau_q\approx1$\,s at $1\,\mu$s per Toffoli, while $\tau_c\approx10^{-11}$\,s for branching on $10^4$ cores.
So $\tau_q^2/\tau_c\approx10^{11}$\,s, about $3{,}000$ years, even with no further overhead.
At practical sizes the bitwise maximum is the cheaper choice at a node, since for unweighted Max-Cut half the entry length, about $6$, is close to the measured ratios of the seeded maximum, at most $6.4$, both counted before canonical forms.
Each node may use either construction.

\subsection{Subexponential algorithms for 3-SAT}\label{app:sat}
The preprint by Anthropic~\cite{claude2026eth} is stated to be complete and to use only Lean's standard axioms, and what is left to a reader is to check that its Lean statement of the result is faithful~\cite[App.~E]{claude2026eth}.
Its algorithm would be faster than ours, asymptotically, in two settings.
The first is unweighted Max-Cut.
A cut with at least $\theta$ edges exists if and only if a 3-CNF with $O(m)$ variables is satisfiable, one that sets $y_e=x_u\oplus x_v$ for every edge $e=uv$ and checks $\sum_ey_e\ge\theta$ with a counting circuit of $O(m)$ gates, so binary search over $\theta$ takes classical time $2^{o(m)}$.
An adder with $O(mb)$ gates does the same for integer scores of constant bit length.
The second is integer scores of $o(n)$ bits on graphs with $m=O(n)$ edges.
The algorithm evaluates sums of products of arbitrary integer tables, that is, weighted counting CSPs with constraints on two variables, at a cost polynomial in the bit length of the entries~\cite[Secs.~1.2 and~2.3]{claude2026eth}.
Make the scores non-negative, let $s(x)$ be the objective and $L>n\log_2r$, and take the tables $2^{Ls_v}$ and $2^{Ls_{uv}}$.
The sum is then $\sum_x2^{L\,s(x)}$, and the index of its highest non-zero block of $L$ bits is $\max_xs(x)$, which would give classical time $2^{o(n)}\,2^{O(b)}$.
With one more factor $2^{L'[x_v=1]}$ for every variable, where $L'>n\log_2r$ and $L>(n+1)L'$, the same encoding handles one cardinality constraint (Corollary~\ref{cor:card}).
The optimum under $|\{v:x_v=1\}|=\kappa$ is then the largest $s$ whose $L'$-bit window at offset $Ls+L'\kappa$ is non-zero.
This derivation is ours, from the recursion as stated for arbitrary integer tables.
These settings include Max Bisection with polynomially bounded weights, pairwise MPE inference on sparse graphs with integer log-weights of $o(n)$ bits and, by~\cite[Cor.~7]{claude2026eth}, unweighted maximum independent set.

Jabal Ameli, Mohrin, Nederlof and Wang reduce sparse Boolean CSPs with integer weights on the variables to the unweighted case and, with the 3-SAT preprints of Section~\ref{sec:scope}, find a satisfying assignment of minimum weight in randomised time $2^{O(N\log\log N/(\log N)^{1/18})}$ times a polynomial in $N$ and in the bit length of the weights~\cite[Thm.~1.1]{jabal2026}.
As we observe, Max-Cut and Max 2-CSP with $m=O(n)$ take this form, with one weighted variable for each edge or for each pair of values of a constraint, so weighted instances too would be solved in classical time $2^{o(n)}\poly(b)$.
As written, the algorithm stores families of subexponential size, and we do not know whether it runs in polynomial space.
As far as Gaspers knows, the preprints do not affect his bounds for Max $(r,2)$-CSP, whose scores are real numbers~\cite[Sec.~1.2 and the opening of Part~II]{gaspers2026}.

The algorithm of~\cite[Sec.~2]{claude2026eth} rests on cancellation in sums of signed terms and reaches a maximum only through the weights $2^{Ls}$, whose bit length grows with the scores, whereas tropical formulas, which have neither cancellation nor reuse, need $2^{\Omega(t/\Delta)}$ gates (Section~\ref{sec:tdres}).
Its bound is in terms of the size of the instance, $2^{O(\min\{k^2n\log\log n/\sqrt{\log n},\,km/\sqrt{\log m}\})}$ for $k$-CNF formulas with $n$ variables and $m$ clauses~\cite[Thm.~1]{claude2026eth}, whereas classical \textsc{and}/\textsc{or} search and Corollary~\ref{cor:td} depend on the tree-depth, and for fixed $r$ and $k$ both are smaller whenever $t=o(\min\{n\log\log n/\sqrt{\log n},\,m/\sqrt{\log m}\})$, for instance for tree-depth $O(n^{1-\varepsilon})$.
This bound improves on exhaustive search for 3-CNF formulas with $5n$ clauses only for more than $10^{10{,}000}$ variables~\cite[Sec.~1]{claude2026eth}, so it plays no role at the sizes of the estimates of Appendix~\ref{app:cost}, but our comparisons are of exponents.

\subsection{Open problems}\label{app:open}
The degree of the polynomial overhead is about $18.6$ for the factor $(4c_{\mathrm{node}})^h$ on Edwards' separator trees, and below $55$ in the bound on $W$ for separator trees of any height.
Most of it comes from the constant $B<726$ of the proof of Lemma~\ref{lem:seeded} (Appendix~\ref{app:cost}), and much of $B$ from the crude bound that a round halves the number of larger elements with probability at least $1/16$, which also fixes $\Lambda=2^{32}$.
For one cardinality constraint, the target would have to be split between the heavy child and the others inside the nested tests along a chain.
For Max 2-CSP we know of no loss from the restriction to static recursions, since fixing a variable changes only the unary scores of its neighbours and the fastest algorithms are guided by separator trees.
Polynomial overhead for adaptive recursions would need walks weighted by bounds on the sizes of subtrees, exact maximum finding over branches of unequal cost, as variable-time search does for detection~\cite{jeffery2026}, and a time bound in the circuit model with one solver per size class.
In the QRAG model the last obstacle disappears.

\section{Details of the formal verification}\label{app:leandetail}
Section~\ref{sec:code} summarises the formal verification, and this appendix gives the details.
Quantum statements are checked at the level of transducers, where a transducer is a unitary on $\mathcal H\oplus\mathcal L$ with an explicit catalyst and every oracle is a fixed unitary inside the construction.
For Theorem~\ref{thm:main}(a), Lean builds the transducer that the algorithm runs.
Every node's program, with its children's calls as queries, is proved equal to a canonical transducer, and the separator tree is composed from the root down.
Lean checks that this transducer outputs $\OPT$ with $W\le\max(1,n)(4c_{\mathrm{node}})^hr^{d/2}/3$, the canonical forms included, whose only cost is the term $2k_P$, and that its qubits are polynomial.
Its time is the cost of the construction under Belovs, Jeffery and Yolcu's rules~\cite[Thm.~10.3, Props.~9.1, 9.4, 9.11, 10.4, Cor.~9.7, Sec.~4.4]{bjy2024}, one rule per step, and Lean checks that it is at most $2\sum_Pt_P+O(hn\log n)$, with the gate counts of the nodes' oracle-free parts, over all their contexts, as parameters, and with the numbers of child calls per node written down from the construction.

For Proposition~\ref{prop:td} and Corollary~\ref{cor:td}, Lean checks every step from the elimination forest to the bound on $W$, at the level of transducers as above.
It defines elimination forests by parent maps and tree-depth by its recursive characterisation, and proves that an elimination forest of depth $t$ gives tree-depth at most $t$ and that tree-depth does not grow under the reductions of Definition~\ref{def:plan}.
It builds the separator tree of Proposition~\ref{prop:td} from the forest, with the forest carried through every reduction as in Appendix~\ref{app:td}, and checks that every node branches on the top vertex of its piece and that the result is a separator tree with reductions of depth at most $t$.
Lean joins the trees of the separator tree by a root that branches on no vertex, so it states $n+1$ nodes and height $t+1$.
It also checks that the construction takes at most $10(n+1)^5$ steps, where a step reads or writes one entry of the adjacency matrix, of a vertex set or of the forest, or compares two numbers, and every loop over vertices is written out step by step.
For every constraint satisfaction problem whose primal graph is contained in $G$, Lean checks the canonical constructions of Theorem~\ref{thm:main}(a) and~(b) with the same bounds on $W$, time and qubits as for Max 2-CSP.
On the separator tree that the construction of Proposition~\ref{prop:td} computes, that of Theorem~\ref{thm:main}(b) outputs $\OPT$ on every branch with $W\le(2^{51})^{\lfloor\log_2n\rfloor+1}(n+1)\,r^{t/2}$, with the time bound of Theorem~\ref{thm:main}(b) at $s=n+1$ and polynomially many qubits.

Lemma~\ref{lem:transfer} is checked by a different route from Appendix~\ref{sec:random}.
Lean reaches $c_3$ with the flat factor $f_k\propto2^{-k/2}$ in place of the eigenvector, with correlations $\rho_1=2\sqrt2L/(2+3L)$ and $\rho_2=(5L-3)/(2(2+3L))$ that tend to those of the wave.
It bounds $q_4$ at finite $L$ by Sheppard's formula~\cite{sheppard1899}, which it proves, and it uses a weak form of Lichev and Mitsche's Lemma~5.6, with $2k+2\ge\min_i|H_i|$.
The bisection exists with probability $\theta/(2+\theta)-O(4^{2L}/(\theta^2|P|))$ for a slack $\theta|P|$ in the cut, rather than $1/2$.
In Theorem~\ref{thm:random}, Lean makes the pieces below $\delta n/4$ leaves, in place of Lemma~\ref{lem:edwards}'s $1/5$ bound below $n/\sqrt{\log_2n}$.

For Theorem~\ref{thm:main}(b), Lean checks a variant of the construction of Appendix~\ref{app:anyheight}, with tighter constants, at the level of $W$, for separator trees with reductions as in Definition~\ref{def:plan}.
This includes Lemma~\ref{lem:detect}(b) and its nesting along a chain, seeded maximum finding whose tests are nested walks and whose reads run the heavy child, add the local value and run the heavy child backwards, at the expected price of its tests and reads, the constants, the induction along a chain, and the merging, which keeps a separator tree with reductions a separator tree.
For every Max 2-CSP with integer scores the root of the separator tree merged with $\Lambda=2^{32}$ outputs $\OPT$ on every branch, with $W\le(2^{50})^{\lfloor\log_2n\rfloor+1}s\,r^{d/2}$ for a separator tree of $s$ nodes, and there is no hypothesis on oracles or children.
Lean builds the canonical construction too, with the pieces of each group composed from the root down, one level per group.
It outputs $\OPT$ on every branch with $W\le(2^{51})^{\lfloor\log_2n\rfloor+1}s\,r^{d/2}$, the calls of the pieces included, and, under the same rules as for Theorem~\ref{thm:main}(a), it has time at most $2\sum t_{\text{piece}}+O(sn\log n)$ and polynomially many qubits.
It reads each light child by its maximum finding forwards and backwards, not by its clean transducer, which only lowers $W$.

Lean also bounds the space, as the dimension of the public and private spaces of a transducer together.
For every separator tree with $s$ nodes, the composition of Theorem~\ref{thm:main}(a) without canonical forms has dimension at most $2^{sq}$, where $q$ is polynomial in $\log_2K$, the number of rounds and the number of bits of the values, and the same holds for the clean-read construction of Theorem~\ref{thm:main}(b), for every height, and for the construction of Corollary~\ref{cor:card}.
The transducers of Corollaries~\ref{cor:worst}--\ref{cor:kcsp} and of the degree bounds use at most $1000\,n^2\big(n(\lceil\log_2r\rceil+1)+\lceil\log_2(2M+1)\rceil+2\big)^3$ qubits, with $M$ the bound on the values, and $2m^2$ in place of $n^2$ for the bounds in the number $m$ of edges.
Lean does not check the circuit level below transducers, that is (T1) and Belovs, Jeffery and Yolcu's rules for the time of their constructions, the gate counts and ancillas of the reversible arithmetic inside the nodes, the circuit that computes $g$ in the value oracle, and the time of Corollary~\ref{cor:card}.
Nor does it check the running time and the finite-precision sampling of Proposition~\ref{prop:lv}, that the bisections of Lemma~\ref{lem:transfer} and hence the separator trees can be found in polynomial time (it proves that they exist), Edwards and McDermid's asymptotic formula for $g_\beta$ (Section~\ref{sec:general}), or Barnum and Saks' lower bound (for Theorem~\ref{thm:lower}), which are cited.
The theorems of Edwards and McDermid, of Monien and Preis, and of McKay, Wormald and Wysocka enter as hypotheses (Tables~\ref{tab:lean}--\ref{tab:lean3}).
For Corollaries~\ref{cor:worst}--\ref{cor:kcsp} and the bounds by average degree and for Max 3-CSP the bound on $W$ and the number of qubits are checked, with Edwards and McDermid's theorem as a hypothesis wherever the separator trees are Edwards' separator trees for general graphs, and for Corollaries~\ref{cor:worst} and~\ref{cor:general} also with Monien and Preis' bisections in place of Gaspers'.
Except for Corollary~\ref{cor:card}, these results and Theorem~\ref{thm:random} are also checked as time bounds, for the construction and under the rules of Theorem~\ref{thm:main}(a) (Table~\ref{tab:lean3}).

\clearpage
\onecolumngrid
\setlength{\intextsep}{8pt}
\section{Results checked in Lean}\label{app:lean}
Tables~\ref{tab:lean}--\ref{tab:lean3} list the Lean files and main theorems behind each result that Section~\ref{sec:code} and Appendix~\ref{app:leandetail} describe as checked.

\begin{table}[!h]
\centering
\footnotesize
\renewcommand{\arraystretch}{1.1}
\begin{tabular}{@{}lll@{}}
\toprule
Result & Lean file: main theorems & What is checked\\
\midrule
\parbox[t]{2.2cm}{\raggedright Lemma~\ref{lem:eval}} & \parbox[t]{5.5cm}{\raggedright \texttt{Edwards/Lemma1}: \texttt{lemma1\_max2csp}; \texttt{Edwards/Unified}: \texttt{rplan\_F\_root}, \texttt{elimCSP\_value}, \texttt{elim\_run}} & \parbox[t]{9.3cm}{\raggedright The recursion gives $\OPT$ on separator trees with reductions, and the reductions at a node are max-plus eliminations that keep the optimum and leave a CSP on $\rho(P_t-B_t)$.}\\\leanrule
\parbox[t]{2.2cm}{\raggedright Lemma~\ref{lem:edwards}} & \parbox[t]{5.5cm}{\raggedright \texttt{Edwards/Stage}: \texttt{lemma2}, \texttt{run\_phi}; \texttt{Edwards/Confluence}: \texttt{stage\_is\_rho}; \texttt{Edwards/Plans}: \texttt{edwards\_plans}} & \parbox[t]{9.3cm}{\raggedright A run of the stage gives $\lambda|D|+c_{\max}\le|P|/2+(\lambda-2)C+1$ for every $\lambda\ge3$ and order of reductions, and leaves $\rho(P-D)$. Bisections of at most $\alpha|P|$ edges for cubic pieces with $|P|\ge N$ give every cubic graph a separator tree of depth $\beta(\alpha)n+O(\log n)$ and height $O(\log n)$.}\\\leanrule
\parbox[t]{2.2cm}{\raggedright Gaspers' bisections} & \parbox[t]{5.5cm}{\raggedright \texttt{vendor/gaspers}: \texttt{c3MainClaim}; \texttt{Edwards/Gaspers}, \texttt{Edwards/GaspersC3}: \texttt{edwards\_rplans\_c3}} & \parbox[t]{9.3cm}{\raggedright Gaspers' proof of $\mathrm{pw}(G)\le c_3n+o(n)$ for maximum degree three~\cite{gaspers2026,gaspers2026code}, included under its MIT License and ported to our Lean version with changes in six files, none to statements or definitions. Pathwidth $w$ gives a bisection of at most $w+10$ edges, so the previous row's hypothesis holds for every $\alpha>c_3$.}\\\leanrule
\parbox[t]{2.2cm}{\raggedright Proposition~\ref{prop:lv}} & \parbox[t]{5.5cm}{\raggedright \texttt{Edwards/GaspersLV}: \texttt{lasVegas\_bisection}, \texttt{hbis\_lasVegas}, \texttt{loadCheck\_iff}, \texttt{connectorOrder\_connOrder}, \texttt{bisect\_spec}; \texttt{Edwards/Gaspers}: \texttt{keySide\_spec}} & \parbox[t]{9.3cm}{\raggedright For every $\alpha>c_3$ there are $R$ and $N$ such that, on every graph of maximum degree three with $n\ge N$ vertices, the radius-$R$ labels of a standard Gaussian sample are injective and pass the load check at $\alpha n-11$ with probability $\ge1/2$, and $k$ samples all fail with probability $\le2^{-k}$. Every injective labelling that passes the check gives a valid connector order, bags of at most $\alpha n-9$ vertices and a balanced bisection with at most $\alpha n$ crossing edges.}\\\leanrule
\parbox[t]{2.2cm}{\raggedright Lemmas~\ref{lem:detect} and~\ref{lem:seeded}} & \parbox[t]{5.5cm}{\raggedright \texttt{Transducer/Star}: \texttt{lemma3}; \texttt{Transducer/Canonical}: \texttt{lemma3\_canonical}; \texttt{SeededDH/Main}: \texttt{expected\_cost\_le}; \texttt{SeededDH/Exact}: \texttt{lemma4\_exact}} & \parbox[t]{9.3cm}{\raggedright The star walk with the catalysts of Appendix~\ref{app:detect}, without (T4), whose canonical form with $q=2$ has $W'=3W$. The seeded search and its fallback, compiled into fixed slots, always output $\max g$, with $\mathbb E_sW_s\le B\sqrt K+1+F\,2^{k+1}(31/32)^R$ and $B<726$ for every pairwise uniform seed family, the affine maps of $\mathrm{GF}(2^k)$ included.}\\\leanrule
\parbox[t]{2.2cm}{\raggedright (T2), (T3), (T5), (T6)} & \parbox[t]{5.5cm}{\raggedright \texttt{Transducer/Sequential}, \texttt{DirectSum}; \texttt{Compose}: \texttt{T3}; \texttt{Canonical}: \texttt{QProg.T6}} & \parbox[t]{9.3cm}{\raggedright At the level of $W$, with the oracle an arbitrary unitary.}\\\leanrule
\parbox[t]{2.2cm}{\raggedright Theorem~\ref{thm:main}(a), $W$} & \parbox[t]{5.5cm}{\raggedright \texttt{Transducer/PlanTransducer}: \texttt{nodeTr\_spec}, \texttt{theorem1\_W\_plan\_gf}; \texttt{Transducer/RPlanTransducer}: \texttt{theorem1\_W\_rplan\_max2csp}} & \parbox[t]{9.3cm}{\raggedright The transducer is built by recursion over the separator tree, with the reductions' eliminations in each node's oracle. A node has $W\le c_{\mathrm{node}}\sqrt N(1+2\sum_jW_j)$ for $N=r^{|B_P|}$ and child bounds $W_j$, and for every Max 2-CSP with integer scores the root outputs $\OPT$ on every branch with $W\le\max(1,n)(4c_{\mathrm{node}})^hr^{d/2}/3$.}\\\leanrule
\parbox[t]{2.2cm}{\raggedright Theorem~\ref{thm:main}(a), canonical forms, time} & \parbox[t]{5.5cm}{\raggedright \texttt{Canon/NodeCanon}: \texttt{piece\_run}; \texttt{Canon/RootDown}: \texttt{theorem1\_W\_canon}; \texttt{Canon/Cost}: \texttt{rootdown\_cost}; \texttt{Canon/Paper}: \texttt{theorem1\_canon\_paper}} & \parbox[t]{9.3cm}{\raggedright Each node's program with its children's calls equals a canonical transducer, and their root-down composition outputs $\OPT$ on every branch with $W\le\max(1,n)(4c_{\mathrm{node}})^hr^{d/2}/3$, canonical forms included. Under the rules of~\cite{bjy2024} its time is at most $2\sum_Pt_P+O(hn\log n)$, given the nodes' oracle-free gate counts and child calls, with polynomially many qubits.}\\\leanrule
\parbox[t]{2.2cm}{\raggedright Corollary~\ref{cor:worst}, $W$} & \parbox[t]{5.5cm}{\raggedright \texttt{Transducer/Subcubic}: \texttt{headline\_W\_subcubic}, \texttt{headline\_W\_mp\_subcubic}; \texttt{Transducer/HeadlineMP}: \texttt{mp\_base}} & \parbox[t]{9.3cm}{\raggedright For $\delta>0$, $r\ge2$, every graph of maximum degree three with $n\ge n_0(\delta)$ vertices and every Max 2-CSP on it, the whole-tree transducer of the separator tree of Section~\ref{sec:cubic}, with Gaspers' bisections, outputs $\OPT$ with $W\le r^{(0.08968+\delta)n}$. With Monien and Preis' theorem as a hypothesis instead, $W\le r^{(1/10+\delta)n}$, and $2^{1/10}<1.0718$.}\\\leanrule
\parbox[t]{2.2cm}{\raggedright Corollary~\ref{cor:general}, $W$} & \parbox[t]{5.5cm}{\raggedright \texttt{Edwards/General}: \texttt{EdwardsMcDermid}, \texttt{general\_rplans\_edges}; \texttt{Transducer/General}: \texttt{general\_W\_paper}, \texttt{general\_W\_mp}} & \parbox[t]{9.3cm}{\raggedright Given Edwards and McDermid's reduction theorem, for $\delta>0$ and graphs with $m\ge m_0(\delta)$ edges and no isolated vertex, the transducer of the separator tree of Section~\ref{sec:general} outputs $\OPT$ for every Max 2-CSP with $W\le r^{(0.08794+\delta)m}$, or $r^{(0.08492+\delta)m}$ for maximum degree four, and $r^{(0.09+\delta)m}$ and $r^{(0.0875+\delta)m}$ with Monien and Preis' bisections.}\\
\bottomrule
\end{tabular}
\caption{Results checked in Lean~4, continued in Table~\ref{tab:lean2}.
Files are in \texttt{Max2CSP/} or \texttt{vendor/gaspers} (Section~\ref{sec:data}).}
\label{tab:lean}
\end{table}

\begin{table}[!h]
\centering
\footnotesize
\renewcommand{\arraystretch}{1.1}
\begin{tabular}{@{}lll@{}}
\toprule
Result & Lean file: main theorems & What is checked\\
\midrule
\parbox[t]{2.2cm}{\raggedright Corollary~\ref{cor:card}, $W$} & \parbox[t]{5.5cm}{\raggedright \texttt{Edwards/Cardinality}: \texttt{GF\_root\_max2csp}; \texttt{Transducer/CardTable}: \texttt{corollary\_card\_W\_table}, \texttt{corollary\_card\_W\_table\_log}, \texttt{card\_workB}; \texttt{Transducer/CardHeadline}: \texttt{card\_W\_general}; \texttt{Transducer/Subcubic}: \texttt{card\_W\_subcubic}} & \parbox[t]{9.3cm}{\raggedright A recursion on vectors indexed by the number of ones gives the optimum with exactly $\kappa$ ones. With oracles that call every child at every target $0,\dots,n$ in turn and convolve classically (Appendix~\ref{app:card}), every branch outputs it with $W\le\max(1,n)\,(4c_{\mathrm{node}}(n+1))^h\,r^{d/2}/3$, tighter than the $(8(n+1)C_0)^h$ of Appendix~\ref{app:card}, hence $W\le2^{14a(\lceil\log_2(n+1)\rceil+1)^2}r^{d/2}$ for height at most $a(\lceil\log_2(n+1)\rceil+1)$. Edwards' separator trees with Gaspers' bisections give $W\le r^{(0.08968+\delta)n}$ for maximum degree three and, given Edwards and McDermid's theorem, $W\le r^{(0.08794+\delta)m}$ in general.}\\\leanrule
\parbox[t]{2.2cm}{\raggedright Lemma~\ref{lem:struct}} & \parbox[t]{5.5cm}{\raggedright \texttt{Hereditary/Structure}: \texttt{structure\_lemma}} & \parbox[t]{9.3cm}{\raggedright As stated.}\\\leanrule
\parbox[t]{2.2cm}{\raggedright Corollary~\ref{cor:kcsp}, $W$} & \parbox[t]{5.5cm}{\raggedright \texttt{Transducer/RPlanTransducer}: \texttt{theorem1\_W\_rplan}; \texttt{HeightFree/CleanRPlan}: \texttt{theorem1\_W\_clean\_rplan\_of}; \texttt{Transducer/DegreeBounds}: \texttt{csp\_W\_sum}} & \parbox[t]{9.3cm}{\raggedright The bounds on $W$ of Theorem~\ref{thm:main}(a) and~(b) for every CSP with primal graph $G$. Given Edwards and McDermid's theorem, Edwards' separator trees with Gaspers' bisections give $W\le r^{\sum_vg_\beta(d_G(v))/2+\delta n}$ for $n\ge n_0(\delta)$.}\\\leanrule
\parbox[t]{2.2cm}{\raggedright Average degree, Max 3-CSP, $W$} & \parbox[t]{5.5cm}{\raggedright \texttt{Transducer/DegreeBounds}: \texttt{avgdeg\_W\_asymptotic}, \texttt{avgdeg\_constants}, \texttt{csp3\_W\_paper}, \texttt{primal\_deg\_le}} & \parbox[t]{9.3cm}{\raggedright Given Edwards and McDermid's theorem, with Gaspers' bisections and $n\ge n_0(\delta)$, graphs of average degree $\bar d$, connected with $\bar d\ge2$ or with $\bar d\ge5$, give $W\le r^{(g_\beta(\bar d)/2+\delta)n}$, with $g_\beta(\bar d)/2<0.2199$, $0.3441$, $0.4178$ at $\bar d=5,10,20$. Max 3-CSP with each variable in at most three constraints has a primal graph of maximum degree six and $W\le r^{(0.2582+\delta)n}$.}\\\leanrule
\parbox[t]{2.2cm}{\raggedright Lemma~\ref{lem:detect}(b)} & \parbox[t]{5.5cm}{\raggedright \texttt{Transducer/Compose}: \texttt{walkC\_spec}; \texttt{HeightFree/NestedDetect}: \texttt{nwalk\_spec}, \texttt{nest\_spec}, \texttt{nestV\_spec}, \texttt{testV\_chain}} & \parbox[t]{9.3cm}{\raggedright A star walk with transducer leaf phases whose catalysts have squared norm at most $W_c$ has $W\le\sqrt\ell(1+W_c)$ and, sign-flipped, is again a leaf phase. Nested along a tree, each leaf phase conjugated by a computation of the local value, a node with $k$ leaves, local-value costs $c_i$ and nested costs $D_i$ has $W\le\sqrt k\,(1+\max_i(2c_i+D_i))$, and a test at group $g$ has $W\le\frac{\sqrt\ell}2E_g$.}\\\leanrule
\parbox[t]{2.2cm}{\raggedright Theorem~\ref{thm:main}(b): rounds} & \parbox[t]{5.5cm}{\raggedright \texttt{HeightFree/SeededGen}: \texttt{expected\_priceCost\_le'}, \texttt{expected\_readTotal\_le}, \texttt{readTotal\_le\_card\_values}} & \parbox[t]{9.3cm}{\raggedright The process of Lemma~\ref{lem:seeded}, with tests priced $E\sqrt\ell/2$ and reads priced $V$, costs at most $E(B'\sqrt K+F2^{k+1}(31/32)^R)+V(1+16(k+1))$ in expectation, with $B'=399+192\sqrt2<671$, and every run makes at most as many reads as $g$ has values.}\\\leanrule
\parbox[t]{2.2cm}{\raggedright Theorem~\ref{thm:main}(b): chains} & \parbox[t]{5.5cm}{\raggedright \texttt{HeightFree/Chain}: \texttt{rhoBound\_le\_all}, \texttt{chain\_bound}; \texttt{HeightFree/CleanChain}: \texttt{rhoBound\_le\_big32}, \texttt{chainBound\_of\_cleanHyp}} & \parbox[t]{9.3cm}{\raggedright $\min(N+1,33+16\log_2N)$ is at most $(545/2^{16})\sqrt N$ for $N\ge2^{32}$ and $13\sqrt N$ for all $N\ge1$. From the recursion for $W(\mathrm{CM}_g)$ with clean reads along a chain whose small groups are followed by a big group or end it, $W(\mathrm{CM}_1)\le54(\zeta+26)\sqrt{N_1}E_1$, with $\zeta=\sqrt2(B'+1)$.}\\\leanrule
\parbox[t]{2.2cm}{\raggedright Theorem~\ref{thm:main}(b): separator trees} & \parbox[t]{5.5cm}{\raggedright \texttt{HeightFree/Plan}: \texttt{groupPlan\_spec}, \texttt{W\_le\_heightFree}; \texttt{HeightFree/CleanChain}: \texttt{W\_le\_clean\_paper\_card0}} & \parbox[t]{9.3cm}{\raggedright Merging gives a separator tree of $G$ with no more nodes, light depth at most $\lfloor\log_2n\rfloor$ and $r^{d'/2}\le\Lambda^{\lfloor\log_2n\rfloor}r^{d/2}$. If $W$ satisfies the clean-chain recursion at every node of the merged separator tree, then $W\le2\max(1,n)(2^{50})^{\lfloor\log_2n\rfloor+1}r^{d/2}$ when internal nodes branch or split.}\\\leanrule
\parbox[t]{2.2cm}{\raggedright Theorem~\ref{thm:main}(b), $W$} & \parbox[t]{5.5cm}{\raggedright \texttt{HeightFree/CleanRPlan}: \texttt{theorem1\_W\_clean\_rplan\_max2csp}; \texttt{HeightFree/CleanNode}: \texttt{readC\_spec}, \texttt{nodeCMC\_spec}; \texttt{HeightFree/GCompile}: \texttt{gcompile\_spec}} & \parbox[t]{9.3cm}{\raggedright Seeded maximum finding compiled with clean reads, which run the heavy child, add the local value and run it backwards, with $W\le2\sum_jW_j+2W_h$. A node has $W\le\zeta\sqrt N(1+2\sum_jW_j+D_h)+\rho(N)(2\sum_jW_j+2W_h)$, with $W_j$ and $W_h$, $D_h$ the bounds of its light and heavy children. For every separator tree of $G$ with reductions and $s$ nodes and every Max 2-CSP with integer scores, the root of the tree merged with $\Lambda=2^{32}$ outputs $\OPT$ on every branch with $W\le(2^{50})^{\lfloor\log_2n\rfloor+1}s\,r^{d/2}$.}\\\leanrule
\parbox[t]{2.2cm}{\raggedright Theorem~\ref{thm:main}(b), canonical forms, time} & \parbox[t]{5.5cm}{\raggedright \texttt{Canon/BSpec}: \texttt{rootdownB\_spec}; \texttt{Canon/BCost}: \texttt{rootdownB\_cost}; \texttt{Canon/BPaper}: \texttt{theorem1b\_canon\_paper}} & \parbox[t]{9.3cm}{\raggedright Each group's maximum finding and nested walk, with tests, reads and light values inlined, is canonical. Composed from the root down, they output $\OPT$ with $W\le(2^{51})^{\lfloor\log_2n\rfloor+1}s\,r^{d/2}$, time at most $2\sum t_{\text{piece}}+O(sn\log n)$ under the rules of~\cite{bjy2024} given the gate and call counts, and polynomially many qubits.}\\\leanrule
\parbox[t]{2.2cm}{\raggedright Space} & \parbox[t]{5.5cm}{\raggedright \texttt{Space/Plan}: \texttt{rplanT\_qubits\_size}; \texttt{HeightFree/CleanSpace}: \texttt{cleanR\_qubits\_size}, \texttt{theorem1\_clean\_paper}; \texttt{Space/Card}: \texttt{gTT\_qubits\_size}; \texttt{Space/Corollaries}: the \texttt{\_qubits} versions} & \parbox[t]{9.3cm}{\raggedright Public and private spaces together have dimension at most $2^{sq}$ for Theorem~\ref{thm:main}(a) and~(b) on $s$ nodes and for Corollary~\ref{cor:card}, with $q$ polynomial in $\log_2K$, the rounds and the value bits. The transducers of Corollaries~\ref{cor:worst}--\ref{cor:kcsp} and of the degree bounds use at most $1000\,n^2(n(\lceil\log_2r\rceil+1)+\lceil\log_2(2M+1)\rceil+2)^3$ qubits, with $2m^2$ for $n^2$ in the bounds in $m$.}\\
\bottomrule
\end{tabular}
\caption{Results checked in Lean~4, continued from Table~\ref{tab:lean} and in Table~\ref{tab:lean3}.}
\label{tab:lean2}
\end{table}

\begin{table}[!h]
\centering
\footnotesize
\renewcommand{\arraystretch}{1.1}
\begin{tabular}{@{}lll@{}}
\toprule
Result & Lean file: main theorems & What is checked\\
\midrule
\parbox[t]{2.2cm}{\raggedright Corollaries~\ref{cor:worst}, \ref{cor:general}, \ref{cor:kcsp}, Theorem~\ref{thm:random}, average degree, Max 3-CSP, time} & \parbox[t]{5.5cm}{\raggedright \texttt{Canon/Corollaries}: \texttt{headline\_canon\_paper}, \texttt{headline\_canon\_mp}, \texttt{subcubic\_canon}, \texttt{general\_canon\_paper}, \texttt{general\_canon\_mp}, \texttt{avgdeg\_canon}, \texttt{theorem2\_canon\_asymptotic}, \texttt{csp3\_canon\_paper}, \texttt{csp\_canon\_sum}, \texttt{timeB\_le}} & \parbox[t]{9.3cm}{\raggedright With the hypotheses of the rows for $W$, the canonical construction of Theorem~\ref{thm:main}(a) on the same separator trees outputs $\OPT$ with $W\le r^{(c+\delta)x}$, time at most that of Theorem~\ref{thm:main}(a) and $W\cdot T\le r^{(c+\delta)x}\,C(g_0+1)(\lceil\log_2(2M+1)\rceil+1)$ for $\delta>0$ and large $x=n$ (or $m$), where $c$ is the exponent, $g_0$ bounds the nodes' oracle-free gate counts and $C$ depends only on the constants of~\cite{bjy2024}. For Theorem~\ref{thm:random} this holds with probability tending to $1$, given the cycle counts of Lemma~\ref{lem:hered}.}\\\leanrule
\parbox[t]{2.2cm}{\raggedright Section~\ref{sec:general}, constants} & \parbox[t]{5.5cm}{\raggedright \texttt{Edwards/Recursion}: \texttt{g\_rec}, \texttt{c3\_bounds}; \texttt{Edwards/Constants}: \texttt{stated\_constants}} & \parbox[t]{9.3cm}{\raggedright The recursion of $g_\beta$, $c_3$ to seven digits, and the upper bounds $0.179341$, $0.08968$, $0.175869$, $0.08794$, $0.169836$, $0.08492$ and $1.0642$.}\\\leanrule
\parbox[t]{2.2cm}{\raggedright Property G4} & \parbox[t]{5.5cm}{\raggedright \texttt{Edwards/G4}: \texttt{G4}, \texttt{g\_concave}, \texttt{g\_le\_support}} & \parbox[t]{9.3cm}{\raggedright For $\alpha\in[1/6,3/10]$, $g_\alpha$ is concave on $[2,\infty)$, and the bound of Appendix~\ref{app:g4} on the sum over the reduced graph, for connected graphs with $\bar d\ge2$ and for all graphs with $\bar d\ge5$.}\\\leanrule
\parbox[t]{2.2cm}{\raggedright Lemma~\ref{lem:hered}} & \parbox[t]{5.5cm}{\raggedright \texttt{Hereditary/TreeLike}: \texttt{lemma6}} & \parbox[t]{9.3cm}{\raggedright With probability at least $1-3(1+\varepsilon)n^{-1/12}$, given that the expected number of $k$-cycles is at most $(2^k/2k)(1+\varepsilon)$ for $3\le k\le\frac18\log_2n$~\cite{mckay2004}.}\\\leanrule
\parbox[t]{2.2cm}{\raggedright Lemma~\ref{lem:transfer}} & \parbox[t]{5.5cm}{\raggedright \texttt{Random/Transfer}: \texttt{transfer}, \texttt{sheppard}; \texttt{Random/TreeBall}: \texttt{transfer\_paper}} & \parbox[t]{9.3cm}{\raggedright The bisection exists, with $R=L+1$ and no hypotheses, by a different route from Appendix~\ref{sec:random} (see Appendix~\ref{app:leandetail}).}\\\leanrule
\parbox[t]{2.2cm}{\raggedright Theorem~\ref{thm:random}} & \parbox[t]{5.5cm}{\raggedright \texttt{Random/Theorem2Paper}: \texttt{theorem2\_paper}, \texttt{theorem2\_all\_paper}} & \parbox[t]{9.3cm}{\raggedright For $\delta>0$ and $n\ge n_0(\delta)$, with probability at least $1-3(1+\varepsilon)n^{-1/12}$, a separator tree with reductions of depth at most $(\beta+\delta)n$ and height at most $\log_{4/3}n+1$, given the cycle counts of Lemma~\ref{lem:hered}. One event serves every $\delta$. The tree builder is not checked.}\\\leanrule
\parbox[t]{2.2cm}{\raggedright Theorem~\ref{thm:lower}} & \parbox[t]{5.5cm}{\raggedright \texttt{LowerBound/ReadOnce}: \texttt{reduction}; \texttt{Plan/Count}: \texttt{pow\_depth\_le\_evalLeaves}; \texttt{Plan/BlackBox}: \texttt{blackBox\_reduction}} & \parbox[t]{9.3cm}{\raggedright The evaluation tree of a separator tree of depth $d$ has at least $r^d$ leaves, and on leaf values in $\{0,1\}$ its recursion is a read-once \textsc{and}-\textsc{or} formula of them.}\\\leanrule
\parbox[t]{2.2cm}{\raggedright Proposition~\ref{prop:td}, existence} & \parbox[t]{5.5cm}{\raggedright \texttt{AndOr/Defs}: \texttt{TDle}, \texttt{ElimForest}; \texttt{AndOr/TDMono}: \texttt{TDle.contract}, \texttt{TDle.rtg}; \texttt{AndOr/TDPlan}: \texttt{ElimForest.tdle}, \texttt{td\_rplan}; \texttt{AndOr/Main}: \texttt{prop\_td}} & \parbox[t]{9.3cm}{\raggedright An elimination forest of depth $t$ gives tree-depth at most $t$, which grows neither under deleting a vertex nor under suppressing one of degree two (an edge contraction), hence not along reductions. Tree-depth at most $t$ gives a separator tree with reductions of depth at most $t$, height at most $t+1$ and at most $n+1$ nodes, counting a root that branches on no vertex.}\\\leanrule
\parbox[t]{2.2cm}{\raggedright Proposition~\ref{prop:td}, construction} & \parbox[t]{5.5cm}{\raggedright \texttt{AndOr/ForestPlan}: \texttt{Forest.top}, \texttt{anc\_top}, \texttt{Forest.swap}, \texttt{suppress\_valid}, \texttt{exists\_carry}, \texttt{RWFTop}, \texttt{RWFRootTop.rwf}, \texttt{elimForest\_rplan\_top}} & \parbox[t]{9.3cm}{\raggedright The construction of Appendix~\ref{app:td} gives a separator tree with reductions with the same bounds. In a connected piece with a valid forest, the vertex of least level is an ancestor of every vertex. Carried through every reduction, with $v$ and $x$ exchanged when $x$ and $y$ are incomparable, the forest stays valid with no larger depth. Every node but the root branches on the top vertex of its piece.}\\\leanrule
\parbox[t]{2.2cm}{\raggedright Proposition~\ref{prop:td}, running time} & \parbox[t]{5.5cm}{\raggedright \texttt{AndOr/PolyTime}: \texttt{prop\_td\_polytime}, \texttt{buildPlan\_spec}, \texttt{buildComp\_spec}, \texttt{andor\_treedepth\_poly}} & \parbox[t]{9.3cm}{\raggedright Written as a program that counts unit steps (one read or write of an entry of the adjacency matrix, a vertex set or the parent and level arrays, one comparison, one loop iteration, every loop over vertices explicit), the construction computes such a separator tree in at most $10(n+1)^5$ steps, and Corollary~\ref{cor:td} holds for it.}\\\leanrule
\parbox[t]{2.2cm}{\raggedright Theorem~\ref{thm:main}(a), (b) for CSPs} & \parbox[t]{5.5cm}{\raggedright \texttt{Canon/CSPPaper}: \texttt{theorem1\_canon\_csp}, \texttt{theorem1b\_canon\_csp}} & \parbox[t]{9.3cm}{\raggedright The canonical constructions of Theorem~\ref{thm:main}(a) and~(b), with $W$, exactness, time and qubits as in Tables~\ref{tab:lean} and~\ref{tab:lean2}, for every CSP of any arity whose primal graph is contained in $G$.}\\\leanrule
\parbox[t]{2.2cm}{\raggedright Corollary~\ref{cor:td}} & \parbox[t]{5.5cm}{\raggedright \texttt{AndOr/Main}: \texttt{canon\_clean}, \texttt{andor\_treedepth}} & \parbox[t]{9.3cm}{\raggedright For every CSP whose primal graph has an elimination forest of depth $t$, the canonical construction of Theorem~\ref{thm:main}(b) on the separator tree computed from the forest outputs $\OPT$ on every branch with $W\le(2^{51})^{\lfloor\log_2n\rfloor+1}(n+1)\,r^{t/2}$, time at most that of Theorem~\ref{thm:main}(b) with $s=n+1$ and polynomially many qubits. As for Theorem~\ref{thm:main}, the oracle-free gate counts, the rules of~\cite{bjy2024} and (T1) are not checked.}\\
\bottomrule
\end{tabular}
\caption{Results checked in Lean~4, continued from Table~\ref{tab:lean2}.}
\label{tab:lean3}
\end{table}
\end{document}